\documentclass[10pt]{article}

\usepackage[utf8]{inputenc}
\usepackage[T1]{fontenc}
\usepackage[english]{babel}

\usepackage{subcaption}
\usepackage{setspace}
\usepackage{graphicx}
\usepackage{enumitem}
\usepackage{multicol}
\usepackage{mathrsfs}
\usepackage{placeins}
\usepackage{float}

\usepackage{amsmath,amssymb,graphicx,booktabs,caption,microtype}
\usepackage{amsmath, amssymb, amsthm, mathtools}
\usepackage{tikz}
\usepackage{tikz-cd}

\usepackage{bm}
\usepackage{bbm}
\usepackage{dsfont}
\usepackage{esdiff}
\usepackage{braket}
\usepackage{dirtytalk}

\usepackage{color,soul}
\usepackage{xcolor}
\definecolor{Bittersweet}{HTML}{C04F17}

\usepackage[hidelinks,hyperfootnotes=false]{hyperref}
\usepackage{cleveref}
\usepackage{nicefrac, xfrac}
\usepackage[toc,page]{appendix}

\usepackage{titling}
\thanksmarkseries{fnsymbol}

\usepackage{nameref}

\usepackage[
    a4paper,
    top=3cm,
    bottom=3cm,
    left=1in,
    right=1in
]{geometry}

\numberwithin{equation}{section}

\newtheorem{innercustomgeneric}{\customgenericname}
\providecommand{\customgenericname}{}

\newcommand{\newcustomtheorem}[2]{%
  \newenvironment{#1}[1]
  {%
   \renewcommand\customgenericname{#2}%
   \renewcommand\theinnercustomgeneric{##1}%
   \innercustomgeneric
  }
  {\endinnercustomgeneric}
}

\newcustomtheorem{customassumptions}{Assumptions}
\newcustomtheorem{customassumption}{Assumption}

\makeatletter
\newtheorem*{rep@theorem}{\rep@title}

\newcommand{\newreptheorem}[2]{%
\newenvironment{rep#1}[1]{%
 \def\rep@title{#2 \ref{##1}}%
 \begin{rep@theorem}}%
 {\end{rep@theorem}}}
\makeatother

\newreptheorem{theorem}{Theorem}
\newreptheorem{lemma}{Lemma}
\newreptheorem{prop}{Proposition}

\theoremstyle{plain}

\newtheorem{thm}{Theorem}[section]
\newtheorem{lemma}[thm]{Lemma}
\newtheorem{prop}[thm]{Proposition}
\newtheorem{corollary}[thm]{Corollary}

\theoremstyle{definition}

\newtheorem{definition}{Definition}

\newtheorem{remark}{Remark}

\makeatletter

\newcounter{proofcounter}[section]
\renewcommand{\theproofcounter}{\thesection.\arabic{proofcounter}}

\makeatother

\newcommand{\nocontentsline}[3]{}
\newcommand{\tocless}[2]{%
  \bgroup
  \let\addcontentsline=\nocontentsline
  #1{#2}%
  \egroup
}

\newcommand{\R}{\mathbb{R}}

\newcommand{\E}{\mathbb{E}}
\newcommand{\Prob}{\mathbb{P}}

\newcommand{\Var}{\mathbb{V}\mathrm{ar}}
\newcommand{\Cov}{\mathbb{C}\mathrm{ov}}

\newcommand{\F}{\mathcal{F}}

\newcommand{\eps}{\varepsilon}

\title{\textbf{A Kyle-Back mean-field model with a large population of insiders}}

\author{%
  \textsc{Pierpaolo Armilio}\thanks{%
    \textsc{Department of Mathematics and Applications,
    University of Milan-Bicocca,
    Via Roberto Cozzi 55, 20125 Milan, IT.}},
  \quad
  \textsc{Luciano Campi}\thanks{%
    \textsc{Department of Mathematics ``Federigo Enriques'',
    University of Milan,
    Via Saldini 50, 20133 Milan, IT.}},
  \quad
  \textsc{Umut \c{C}et\.{I}n}\thanks{%
    \textsc{Department of Statistics,
    London School of Economics and Political Science,
    10 Houghton Street, London WC2A 2AE, UK.}}%
}

\begin{document}
\maketitle

\begin{abstract}
 \noindent In this paper, we study a continuous-time Kyle-Back model with a large number \(N\) of insiders, who receive correlated private Gaussian signals and face quadratic trading costs. The demand from noise traders includes a common component related to the asset’s fundamental value.  By using Kalman-Bucy filtering techniques, we construct a mean-field equilibrium by reducing the problem to a two-dimensional system of ordinary differential equations. At equilibrium, the optimal trading strategy is linear in both the private signal and the price, whereas the pricing rule takes the form of a linear Volterra functional of the aggregate order flow. Furthermore, at maturity, the mean-field price converges, revealing the limiting fundamental value. Moving to the finite-player game, we show that, for sufficiently large $N$, the induced strategy profile constitutes an $\varepsilon_N$-Nash equilibrium with respect to the identified pricing rule, and that the price induced by the limiting pricing rule is $\delta_N$-rational with $\varepsilon_N + \delta_N \to 0$ as $N \to \infty$. Convergence rates for the pair $(\eps_N,\delta_N)$ have also been derived. When the signals are perfectly correlated, the rate for $\eps_N$ can be improved. Finally, we provide some numerics, focusing especially on market depth, residual uncertainty, trading intensity and insider's profit, and we compare our findings to the Back-Cao-Willard model \cite{Back2000}.
\end{abstract}

\par\smallskip

\par\smallskip

\par\medskip

\section{Introduction}
The model of Kyle~\cite{Kyle1985}, together with its continuous-time formulation by Back~\cite{Back1992}, is the canonical framework for studying how private information is incorporated into prices when an informed trader, noise traders and a competitive market maker interact. A natural question is how the equilibrium changes when private information is dispersed among many traders. Holden and Subrahmanyam~\cite{Holden1992} show that, when several insiders share the same information, competition among them forces the information into prices almost immediately as trading becomes continuous. Foster and Viswanathan~\cite{Foster1996} and Back, Cao and Willard~\cite{Back2000} (henceforth BCW) consider insiders with imperfectly correlated signals. Each insider then also learns about the others' signals from prices, and competition becomes less intense; Foster and Viswanathan describe a phase in which insiders trade cautiously as a \emph{waiting game}. BCW show that a relatively large amount of private information remains near the end of trading, so that the market approaches complete illiquidity. Kyle~\cite{Kyle1989} studies imperfect competition among informed speculators who trade using demand schedules, and compares the resulting equilibrium with the competitive rational expectations equilibrium. The mathematical analysis of continuous-time Kyle-Back equilibria with several or dynamically informed agents has been developed, among others, in \cite{CampiCetinDanilova2011}, \cite{CetinDanilova2016}, \cite{MaSunZhou2018} and \cite{CetinDanilova2021}.

The motivation of the present paper comes from the market for retail order flow. Indeed, most marketable retail orders in the US are routed to a small number of wholesalers who pay for this order flow (see Bryzgalova, Pavlova and Sikorskaya~\cite{Bryzgalova2023} for recent evidence, and Easley, Kiefer and O'Hara~\cite{EasleyKieferOHara1996} and Parlour and Rajan~\cite{ParlourRajan2003} for earlier analyses of payment for order flow). Retail order flow is not purely uninformed either as there is considerable empirical evidence that the order
imbalances of individual investors predict future returns (\cite{Kaniel2008}, \cite{Kelley2013}, \cite{Boehmer2021}). \c{C}et\.{\i}n and Danilova~\cite{CetinDanilova2026} study the impact on market quality of wholesalers acting as liquidity providers for a retail order flow that contains both informed and uninformed trades.

In this paper we consider instead a large number of wholesalers who submit the orders of their clients to the exchange, where a competitive market maker observes only the aggregate order flow. Wholesaler $i$ receives the demand of an informed client, who observes the signal $V^i=\rho B^0_1+\sqrt{1-\rho^2}\,G^i$, as well as an uninformed demand consisting of an idiosyncratic component $\sigma B^i$ and a component $\sigma^0B^0$ common to all wholesalers. Thus, the common component of uninformed demand is correlated with the fundamental value. Note that this correlation is not due to any forecasting ability of the uninformed traders, who are not rational agents. It is due to their common reaction to public news that contains information about the fundamental value. Indeed, retail investors are known to trade in response to news and other attention-grabbing events (see Barber and Odean~\cite{BarberOdean2008}) and, as a result, their aggregate demand partly reflects public information. This is also consistent with the finding of Barber, Lin and Odean~\cite{Barber2024} that the retail order imbalance predicts returns while retail investors lose money on average. Foucault, Hombert and Ro\c{s}u~\cite{FoucaultHombertRosu2016} study a Kyle model in which news about the fundamental value arrives during trading and is observed by the dealer. In our model, on the other hand, the market maker does not observe the news separately and learns it only through the aggregate order flow. Finally, the informed clients pay quadratic costs on their trading rates. These costs represent internal frictions in processing and executing the informed order flow, in the spirit of the quadratic execution costs in Almgren and Chriss~\cite{AlmgrenChriss2001} and G\^arleanu and Pedersen~\cite{GarleanuPedersen2013}. Kyle models with quadratic costs on the insider's trades have been studied by Carr\'e, Collin-Dufresne and Gabriel~\cite{Carre2022} in a one-period setting and by \c{C}et\.{\i}n~\cite{Cetin2025} in continuous time. The resulting $N$-player game is a finite-population version of the BCW model with trading costs and common noise.

Mean-field games were introduced by Lasry and Lions~\cite{LasryLions2007}
and Huang, Malham\'e and Caines~\cite{HuangMalhameCaines2006} to study
Nash equilibria of symmetric games with a large number of players. For the probabilistic theory of mean-field games and, in particular,
mean-field games with common noise, we refer to
\cite{CarmonaDelarueLacker2016,CarmonaDelarue2018,CarmonaDelarue2018v2}.
Mean-field games have been applied, among others, to trading with
price impact \cite{CarmonaLacker2015,CardaliaguetLehalle2018},
optimal liquidation \cite{FuGraeweHorstPopier2021} and trading
under partial information on latent factors
\cite{CasgrainJaimungal2018,CasgrainJaimungal2020}, while partially
observed mean-field games are studied in
\cite{SenCaines2016,SenCaines2019,BensoussanFengHuang2021}.
In the aforementioned trading models the form of the price impact
of trades is exogenously specified. Endogenous price formation in
mean-field games has been studied through market-clearing conditions
\cite{GomesSaude2021,FujiiTakahashi2022a,FujiiTakahashi2022b},
also under partial information \cite{Sekine2025}.
Mean-field games involving a large number of strategic traders
interacting with a liquidity provider are studied in
\cite{BaldacciBergaultPossamai2023,BergaultSanchezBetancourt2025}.
In our model, however, the price is set by a rational market maker
who filters the fundamental value from the aggregate order flow.
Thus, both the pricing rule and the information conveyed to the
players through the price are determined endogenously in equilibrium.

In the mean-field limit each insider is infinitesimal and does not affect the price. That is, her optimisation problem reduces to a pointwise one, and she trades at the rate $(U^*_t-P^*_t)/c$, where $U^*_t$ is her estimate of the fundamental value and $P^*_t$ is the price. 
Note that this rate would be unbounded in the absence of trading costs, which is the continuous-time counterpart of the rat race in Holden and Subrahmanyam~\cite{Holden1992}. Thus, the quadratic costs are essential for the existence of a nontrivial mean-field equilibrium. Theorem~\ref{thm:existence} establishes the existence of a mean-field equilibrium, which is given explicitly up to the solution of a two-dimensional system of ordinary differential equations. In equilibrium the insider's strategy is linear in her signal and in the price, and the pricing rule is a linear Volterra functional of the aggregate order flow whose kernel is determined by the solution of this system. Moreover, the equilibrium is given in closed form when the signals are perfectly correlated (Corollary~\ref{cor:perfect-correlation}). This is in contrast with BCW, who confirm the conjecture of Holden and Subrahmanyam that no linear equilibrium exists in this case. Another feature of the equilibrium is that the prices become fully revealing at the terminal date for every level of trading costs, since the common component of uninformed demand is correlated with the fundamental value. This is different from \c{C}et\.{\i}n~\cite{Cetin2025}, where quadratic costs prevent full revelation.

Theorem~\ref{thm:eps_nash} shows that the mean-field strategies and pricing rule constitute an approximate equilibrium of the $N$-player game. In particular, for $N$ sufficiently large, no insider can improve her payoff by more than $\varepsilon_N=\mathcal O(1/N)$ by deviating, and the price is $\delta_N$-close to the rational price with $\delta_N=\mathcal O(1/\sqrt N)$. Moreover, $\varepsilon_N=\mathcal O(1/N^2)$ when the signals are perfectly correlated. The main difficulty in the proof, which does not arise in the standard $\varepsilon$-Nash arguments for mean-field games, is that a unilateral deviation changes the price and, therefore, the information available to all insiders, including the deviating one. To overcome this difficulty we consider deviations that do not reveal information about the future of the candidate price beyond what is contained in the information of the deviating insider. This is in the spirit of the compatibility condition of Kurtz~\cite{Kurtz2014}.

Section~\ref{sec:numerical} illustrates the equilibrium numerically. Market depth does not depend on the number of insiders, whereas the expected profit per insider decreases with $N$ at rate $1/N$ towards its mean-field limit. Remarkably, the limiting payoff is not monotone in the trading costs. Indeed, higher costs reduce the payoff directly, but they also slow down the revelation of private information, and the latter effect dominates when the costs are small. This persistence effect weakens as the correlation between the signals vanishes, which is in agreement with the single-insider analysis of \c{C}et\.{\i}n~\cite{Cetin2025}, where the insider's profit decreases with the cost rate.

The outline of the paper is as follows. Section~\ref{sec:N-player} introduces the $N$-insider model and the notion of approximate equilibrium. Section~\ref{sec:model} formulates the mean-field equilibrium. Section~\ref{sec:MainResults} states the main results, while Section~\ref{sec:numerical} contains the numerical illustrations. Proofs are collected in Section~\ref{sec:proofmain} and in the Appendix.

\paragraph{Conventions and notations.}
Unless otherwise stated, we use the usual augmentation of each filtration.
For a fixed integrable random variable $\xi$, we use the c\`adl\`ag version of the martingale $(\E[\xi\mid\mathcal F_t])_t$, see, e.g. \cite[Theorem~3.18]{LeGall2016}.

For each filtration \(\mathbb F:=(\mathcal F_t)_{t\in[0,1]}\), we denote by
\(\mathbb H^2(\mathbb F)\) the space of all real-valued \(\mathbb F\)-progressively measurable processes \(X=(X_t)_{t\in[0,1]}\) such that
$\|X\|_{\mathbb H^2}^2:=\E [\int_0^1 |X_t|^2d t ]<\infty .$ Whereas, over a shorter time interval $[0,T]$, the notation $\mathbb H^2(\mathbb F)$ is used in the same way, with the time integral restricted to $[0,T]$.

For random elements \(X\) and \(Y\) taking values in the same measurable
space, we write \(X\stackrel{\mathcal D}{=}Y\) if they have the same
distribution.

\section{The \texorpdfstring{$N$}{N}-insider equilibrium model}
\label{sec:N-player}

Throughout this section, we fix an integer $N\ge2$ and consider a
finite-population version of the Back-Cao-Willard model \cite{Back2000}, henceforth BCW,
with quadratic trading costs and mean-field interaction.

\paragraph{Fundamental value and private signals.}
Let $(\Omega,\F,\Prob)$ be a complete probability space supporting a
sequence $(B^j)_{j\ge0}$ of independent standard Brownian motions on
$[0,1]$ and an i.i.d.\ sequence $(G^j)_{j\ge1}$ of standard Gaussian random
variables, independent of $(B^j)_{j\ge0}$. Fix $\rho\in(0,1]$. At time $0$,
insider $i\in\{1,\ldots,N\}$ observes the signal
\begin{equation*}
    V^i:=\rho B^0_1+\sqrt{1-\rho^2}G^i.
\end{equation*}
Notice that each $V^i$ is standard Gaussian,
$\Cov(V^i,V^j)=\rho^2$ for $i\ne j$, and the family
$(V^i)_{i=1}^N$ is conditionally i.i.d.\ given $\sigma(B^0_1)$ and, thus,
exchangeable.

The risky asset pays at time $1$ the aggregate fundamental value
\begin{equation}\label{eq:Vbar-N}
    \overline V^N
    :=\frac1N\sum_{i=1}^N V^i
    =\rho B^0_1
    +\sqrt{1-\rho^2}\frac1N\sum_{i=1}^N G^i.
\end{equation}
In the Gaussian BCW model the conditional liquidation value is affine in
the insiders' signals. Identifying the normalised contribution of insider
$i$ with $V^i/N$, the centred BCW fundamental value is represented by
$\overline V^N$.

\begin{remark}
Notice that we assume $\rho\in(0,1]$. Negative values of $\rho$ would
correspond to a negative correlation between the common component of the
fundamental and noise-trader demand, so that the rational price would
decrease with aggregate noise demand. This is at odds with the usual
economic interpretation that higher demand leads to higher prices. We also
exclude $\rho=0$, since in this case the limiting fundamental is
identically zero and the mean-field equilibrium is trivial.
\end{remark}

\paragraph{Market participants and aggregate order flow.}
There are three types of agents in the market:
\begin{itemize}[leftmargin=*]
    \item noise traders, whose aggregate demand is driven by the common
    Brownian motion $B^0$, with volatility $\sigma^0>0$, and by the
    idiosyncratic Brownian motions $B^1,\ldots,B^N$, with volatility
    $\sigma>0$;
    \item a competitive risk-neutral market maker, who observes aggregate
    order flow but not its decomposition and quotes the price, denoted by $P^N$;
    \item $N$ risk-neutral insiders, where insider $i$ observes the signal
    $V^i$ and the quoted prices, chooses a trading rate $\alpha^{N,i}$, and pays a quadratic
    trading cost.
\end{itemize}

For a profile of trading rates
$\alpha^N=(\alpha^{N,1},\ldots,\alpha^{N,N})$, set  $\overline\alpha^N_t:=\frac1N\sum_{i=1}^N\alpha^{N,i}_t$.
The aggregate order flow is
\begin{equation}\label{eq:Xbar-N-dyn}
    \overline X^N_t
    =x+\int_0^t\overline\alpha^N_sds
    +\frac{\sigma}{N}\sum_{i=1}^N B^i_t
    +\sigma^0B^0_t,
    \qquad t\in[0,1],
\end{equation}
where $x\in \R$ is a deterministic initial value.  The well-posedness of the closed-loop version of \eqref{eq:Xbar-N-dyn} is included in the definition of admissibility below.

\paragraph{Information structure.}
The market maker's filtration is
$\mathbb F^{\overline X^N}
=(\mathcal F^{\overline X^N}_t)_{t\in[0,1]}$, where
\[
    \mathcal F^{\overline X^N}_t
    :=\sigma(\overline X^N_s:0\le s\le t).
\]
For a continuous price process $P^N$, let
$\mathbb F^{P^N}=(\mathcal F^{P^N}_t)_{t\in[0,1]}$, where
$    \mathcal F^{P^N}_t:=\sigma(P^N_s:0\le s\le t)$.

The information available to insider $i$ is
$\mathbb F^{N,i}[P^N]
=(\mathcal F^{N,i}_t[P^N])_{t\in[0,1]}$, where
\begin{equation*}
    \mathcal F^{N,i}_t[P^N]
    :=\sigma(V^i)\vee\mathcal F^{P^N}_t.
\end{equation*}

\paragraph{Admissible price-strategy pairs.}
Let $C^0([0,1];\mathbb R)$ denote the space of continuous real-valued
functions equipped with the standard sup-norm. We call a measurable map
$    \phi:[0,1]\times C^0([0,1];\mathbb R)\times \mathbb R\rightarrow\mathbb R$
\emph{non-anticipative in its path argument} if, for every $v\in \mathbb R$
and $t\in[0,1]$, one has
$\phi(t,\gamma,v)=\phi(t,\widetilde\gamma,v)$ whenever
$\gamma_s=\widetilde\gamma_s$ for $s\in[0,t]$.

A \emph{pricing rule} is a measurable map
\[
    H^N:[0,1]\times C^0([0,1];\mathbb R)\rightarrow\mathbb R
\]
which is non-anticipative in its path argument, representing the aggregate
order-flow history. A \emph{strategy functional} for insider $i$ is a
measurable map
\[
    a^{N,i}:[0,1]\times C^0([0,1];\mathbb R)\times\mathbb R
    \rightarrow\mathbb R
\]
which is non-anticipative in its path argument, representing the price
history; its last argument is the private signal received by insider $i$.
We write $a^N=(a^{N,1},\ldots,a^{N,N})$.

In order to formulate strong well-posedness, let
$\mathbb G^N=(\mathcal G^N_t)_{t\in[0,1]}$ be the usual augmentation of
\[
    \sigma(B^j_s:0\le s\le t,\ j=0,\ldots,N)
      \vee\sigma(B^0_1,G^1,\ldots,G^N).
\]

\begin{definition}\label{def:AdmissiblePair}
We say that $(H^N,a^N)$ is an \emph{admissible price-strategy pair} if $H^N$ is a pricing rule, $a^N$ is a strategy functional profile, and the SDE
\begin{equation}\label{eq:Xbar-N-admissible}
\begin{aligned}
    \overline X^N_t
    &=x+\frac1N\sum_{i=1}^N\int_0^t
      a^{N,i}(s,P^N,V^i) ds
      +\frac{\sigma}{N}\sum_{i=1}^N B^i_t
      +\sigma^0B^0_t,\\
    P^N_t&=H^N(t,\overline X^N),\qquad t\in[0,1],
   \end{aligned}
\end{equation}
admits a unique $\mathbb G^N$-adapted strong solution, up to
indistinguishability, such that $\overline X^N$ and $P^N$ have continuous
paths and
\[
    P^N\in\mathbb H^2(\mathbb F^{\overline X^N}),
    \qquad
    \alpha^{N,i}\in\mathbb H^2(\mathbb F^{N,i}[P^N]),
    \quad i=1,\ldots,N,
\]
where $ \alpha^{N,i}_t =a^{N,i}(t,P^N,V^i)$. The class of admissible price-strategy pairs is denoted by $\mathcal A^N$.
\end{definition}

Thus the market maker's price depends only on the observed aggregate
order-flow history, whereas the trading rate of insider $i$ depends only on
$V^i$ and the observed price history.

\paragraph{Rational pricing and the insiders' estimates.}
For an admissible pair, insider \(i\)'s estimate of the fundamental
value is
\[
    U_t^{N,i}
    :=
    \E\left[
        \overline V^N
        \mid
        \mathcal F_t^{N,i}[P^N]
    \right].
\]
A rational price would satisfy
\(P_t^N=\E[\overline V^N\mid\mathcal F_t^{\overline X^N}]\).
The finite-\(N\) pairs constructed below satisfy this condition only
approximately, in the sense of Definition~\ref{def:equilibrium}.

\paragraph{The insiders' optimisation problems.}
For $(H^N,a^N)\in\mathcal A^N$, the expected payoff of insider $i$ is
\begin{align*}
    J^{N,i}(H^N,a^N)
    & := \E\left[
        \int_0^1\alpha^{N,i}_t(\overline V^N -P^N_t)dt
        -\frac c2\int_0^1|\alpha^{N,i}_t|^2dt
    \right],\\
    & = \E\left[
        \int_0^1\alpha^{N,i}_t(U^{N,i}_t-P^N_t)dt
        -\frac c2\int_0^1|\alpha^{N,i}_t|^2dt
    \right],
\end{align*}
where $c>0$ is common to all insiders. The second equality follows from the tower property of conditional expectations, since
\(\alpha^{N,i}_t\) and \(P^N_t\) are
\(\mathcal F^{N,i}_t[P^N]\)-measurable.

\paragraph{Admissible closed-loop deviations and equilibrium.}
The admissibility condition in Definition~\ref{def:AdmissiblePair}
ensures well-posedness with respect to the enlarged filtration
\(\mathbb G^N\). It does not, however, restrict the additional information
that may be revealed by a deviated price process.
 
Fix $(H^N,a^N)\in\mathcal A^N$ and denote by $P^N$ the induced price.

\begin{definition}[Admissible deviations]
Fix \((H^N,a^N)\in\mathcal A^N\) and \(i\in\{1,\ldots,N\}\).
A strategy functional \(b^i\) is an \emph{admissible deviation} for
insider \(i\) if:
\begin{enumerate}
    \item
    \(\bigl(H^N,(a^{N,-i},b^i)\bigr)\in\mathcal A^N\), where $(a^{N,-i},b^i)$ denotes the vector $a^N$ where the $i$-th entry has been replaced by $b^i$;

    \item denoting by \(P^{N,b^i}\) the price generated by \(\bigl(H^N,(a^{N,-i},b^i)\bigr)\), for every \(t\in[0,1]\) and every bounded Borel function
    \(h:\mathbb R\times C^0([0,1];\mathbb R)\to\mathbb R\),
    \begin{equation}\label{eq:temporal-compatibility-general}
        \E\left[
            h(V^i,P^N)
            \mid
            \mathcal F_t^{N,i}[P^N]
            \vee
            \mathcal F_t^{P^{N,b^i}}
        \right]
        =
        \E\left[
            h(V^i,P^N)
            \mid
            \mathcal F_t^{N,i}[P^N]
        \right].
    \end{equation}
\end{enumerate}
The class of admissible deviations is denoted by
\(\mathcal D^{N,i}(H^N,a^N)\).
\end{definition}

\begin{remark}
Condition 2 is the temporal compatibility condition of Kurtz~\cite{Kurtz2014}, adapted to the present setting and our convention on filtrations. 
By Brémaud and Yor~\cite[Theorem~3]{BremaudYor1978}, we can see that condition~\eqref{eq:temporal-compatibility-general} is the $(H)$-hypothesis for the immersion of the filtration $\mathbb F^{N,i}[P^N]$ in the enlarged filtration $(\mathcal F_t^{N,i}[P^N]\vee\mathcal F_t^{P^{N,b^i}})_{t\in[0,1]}.$ 
It requires that observing the deviated price up to time \(t\) does not improve the conditional prediction of any bounded measurable functional of \((V^i,P^N)\) beyond the information already contained in \(\mathcal F_t^{N,i}[P^N]\). This requirement is additional to well-posedness. Indeed, \(\mathbb G^N\)-adaptedness alone does not prevent the deviated price from revealing additional information about the future path of \(P^N\).
\end{remark}

\begin{remark}
\label{ex:failure-TC} 
We give an example of a deviation which does not fulfill admissibility condition 2 above. Take $N=2$, $x=0$, $\rho\in(0,1)$, fix $0<t<s<1$, and set $H^2(u,\gamma)=\gamma_u$, $a^1\equiv0$, $a^2(u,p,v)=v(u-t/2)^+(p_{t/2})^+$ and $b^1\equiv1$. Denote by $P^a$ and $P^b$ the prices induced by $(a^1,a^2)$ and $(b^1,a^2)$, respectively, and set $W_u=\sigma^0B_u^0+{\sigma}/{2}(B_u^1+B_u^2)$. Direct computations show that both the price-strategy pairs belong to $\mathcal A^2$. Moreover, on the event $E:=\{-t/4<W_{t/2}\leq0\}$, which has strictly positive probability, we have $P^a=W$. Gaussian regression based on $(V^1,V^2,W_{[0,t]})$ and $(V^1,W_{[0,t]})$ shows that \eqref{eq:temporal-compatibility-general} fails $\Prob$-a.s. on $E$ for $h(v,p)=\mathbbm 1_{\{p_s-p_t>0\}}$.
\end{remark}

\begin{remark}
\label{rem:class-nonempty}
Observe that the class \(\mathcal D^{N,i}(H^N,a^N)\) contains \(a^{N,i}\). More generally, if condition~1 holds and \(P^{N,b^i}\) is \(\mathbb F^{N,i}[P^N]\)-adapted, then \(b^i\in\mathcal D^{N,i}(H^N,a^N)\).
\end{remark}

In the present setting the market maker keeps $H^N$ fixed and every
non-deviating insider keeps the corresponding strategy functional fixed,
whereas all realised processes adjust to the price generated by the
deviation of insider $i$. For $b^i\in\mathcal D^{N,i}(H^N,a^{N})$, denote the induced order flow and price by $\overline X^{N,b^i}$ and $P^{N,b^i}$, the deviating trading rate by $\beta^{N,b^i}$, and the other trading rates by $\alpha^{N,j,b^i}$, $j\ne i$. They satisfy
\begin{align}\label{eq:deviation-system}
    &\beta^{N,b^i}_t=b^i(t,P^{N,b^i},V^i),\qquad
    \alpha^{N,j,b^i}_t= a^{N,j}(t,P^{N,b^i},V^j),\quad j\ne i,
    \\
    \overline X^{N,b^i}_t
    &=x+\frac1N\int_0^t
      \left(\beta^{N,b^i}_s+
      \sum_{j\ne i}\alpha^{N,j,b^i}_s\right)ds
      +\frac{\sigma}{N}\sum_{j=1}^N B^j_t
      +\sigma^0B^0_t,\\
    P^{N,b^i}_t
    &=H^N(t,\overline X^{N,b^i}).
\end{align}
The corresponding payoff is
\begin{equation}\label{eq:payoff_deviato}
\begin{aligned}
    J^{N,i}(H^N;b^i,a^{N,-i})
    :=\E\Bigg[
        \int_0^1\beta^{N,b^i}_t
        (\overline V^N-P^{N,b^i}_t)dt
        -\frac c2\int_0^1|\beta^{N,b^i}_t|^2dt
    \Bigg].
\end{aligned}
\end{equation}

\begin{definition}\label{def:equilibrium}
Let $(\varepsilon,\delta)\in\mathbb R_+^2$. An admissible pair
$(H^{N,*},a^{N,*})\in\mathcal A^N$ is an
\emph{$(\varepsilon,\delta)$-equilibrium} if:
\begin{enumerate}[label=(\arabic*),leftmargin=*]
    \item \textbf{($\varepsilon$-Nash condition.)}
    For every $i=1,\ldots,N$,
    \begin{equation*}
        J^{N,i}(H^{N,*},a^{N,*})
        \ge
        \sup_{b^i\in
        \mathcal D^{N,i}(H^{N,*},a^{N,*})}
        J^{N,i}(H^{N,*};b^i,a^{N,-i,*})
        -\varepsilon.
    \end{equation*}

    \item \textbf{($\delta$-rationality condition.)}
    If $P^{N,*}$ and $\overline X^{N,*}$ are induced by
    $(H^{N,*},a^{N,*})$, then
    \begin{equation*}
        \E\Bigg[
            \int_0^1
            \left|
                P^{N,*}_t
                -\E\left[
                    \overline V^N
                    \mid\mathcal F^{\overline X^{N,*}}_t
                \right]
            \right|^2dt
        \Bigg]
        \le\delta^2.
    \end{equation*}
\end{enumerate}
\end{definition}

The first condition states that no insider can improve their expected
profit by more than $\varepsilon$ through a unilateral admissible change of
strategy functional when the pricing rule is kept fixed. The second states
that the quoted price is within $\delta$ of the market maker's conditional
valuation of the fundamental value.

\section{The mean-field equilibrium model}\label{sec:model}

In this section we consider the formal limit, as $N\to\infty$, of the
finite-population model of Section~\ref{sec:N-player}. This connection will
be made precise in Section~\ref{sec:approximation}. By~\eqref{eq:Vbar-N} and the strong law
of large numbers,
$\overline V^N \to \rho B^0_1$, $\Prob$-a.s. and in $L^2$.
Thus the limiting aggregate fundamental value is $\rho B^0_1$. At time
$0$ the representative insider observes the signal
\begin{equation*}
    V:=V^1
    =
    \rho B^0_1+\sqrt{1-\rho^2}G^1,
\end{equation*}
which is perfectly informative when $\rho=1$.

Let $\mathbb F^0=(\mathcal F^0_t)_{t\in[0,1]}$ denote the usual
augmentation of the filtration generated by $B^0$. The mean-field
aggregate trading rate is a
$\mathcal B([0,1])\otimes\mathcal F^0_1$-measurable process
$\overline\alpha$ satisfying
   $ \E [\int_0^1|\overline\alpha_t|^2dt ]<\infty$.
We then define the aggregate order flow by
\begin{equation}\label{eq:Xbar-dyn}
    \overline X_t
    =
    x+\int_0^t\overline\alpha_sds+\sigma^0B^0_t,
    \qquad t\in[0,1].
\end{equation}
Notice that \eqref{eq:Xbar-dyn} is well posed once
\(\overline\alpha\) is specified.

At equilibrium, $\overline\alpha$ is interpreted as the limit of the
empirical mean of the insiders' trading rates. More precisely,
conditional exchangeability and a conditional law of large numbers suggest
that this limit is $\E[\alpha_t\mid\mathcal F^0_1]$, where $\alpha$ is the
trading rate of the representative insider. We impose this relation in the
mean-field consistency condition below.

The market maker observes $\overline X$, whereas the representative
insider observes $V$ and the quoted prices. For a continuous price
process $P$, their respective filtrations are
\begin{equation*}
    \mathcal F^{\overline X}_t
    :=
    \sigma(\overline X_s:0\le s\le t),\qquad
    \mathcal F^I_t[P]
    :=
    \sigma(V)\vee\sigma(P_s:0\le s\le t),
    \qquad t\in[0,1],
\end{equation*}

As in Section~\ref{sec:N-player}, a \emph{pricing rule} is a measurable
map $H:[0,1]\times C^0([0,1];\mathbb R)\rightarrow\mathbb R$
which is non-anticipative in its path argument.

A triple $(H,\alpha,\overline\alpha)$ is called \emph{admissible} if
$\overline\alpha$ satisfies the measurability and integrability
conditions above, the induced price
\begin{equation*}
    P_t:=H(t,\overline X),
    \qquad t\in[0,1],
\end{equation*}
has continuous paths and satisfies  $P\in\mathbb H^2(\mathbb F^{\overline X})$, and finally $\alpha\in\mathbb H^2(\mathbb F^I[P])$.

For an admissible triple $(H,\alpha,\overline\alpha)$, the representative insider's expected payoff is
\begin{equation*}
    J(\alpha;P)
    :=
    \E\left[
        \int_0^1\alpha_t(\rho B_1 ^0 -P_t)dt
        -\frac c2\int_0^1|\alpha_t|^2dt
    \right],
\end{equation*}
where $c>0$ is the quadratic trading-cost coefficient. Since the
representative insider is infinitesimal, a unilateral deviation does
not affect $\overline\alpha$, $\overline X$, or $P$.

\begin{definition}\label{def:MFG-equilibrium}
An admissible triple $(H^*,\alpha^*,\overline\alpha^*)$ is a \emph{mean-field equilibrium} if the induced processes $(\overline X^*,P^*)$ satisfy the following conditions:
\begin{enumerate}[label=\textup{(\arabic*)}, leftmargin=*]
    \item \emph{Insider optimality:}
     $   J(\alpha^*;P^*) = \sup_{\beta\in\mathbb H^2(\mathbb F^I[P^*])} J(\beta;P^*)$.
    
    \item \emph{Mean-field consistency:}
       $ \overline\alpha^*_t = \E\left[ \alpha^*_t \mid \mathcal F^0_1 \right]$,  $\Prob\otimes dt$-a.e.

    \item \emph{Price rationality:}
       $ P^*_t = \E [ \rho B^0_1 \mid \mathcal F^{\overline X^*}_t ]$, $t\in[0,1]$, $\Prob$-a.s.
\end{enumerate}
\end{definition}

The three conditions correspond, respectively, to the optimality of the
representative insider for a fixed mean-field environment and price, the
consistency between individual and aggregate trading, and the rationality
of the market maker's price.

\section{Main results: existence and finite-\texorpdfstring{$N$}{N} approximation}
\label{sec:MainResults}

We first construct a mean-field equilibrium for the model of
Section~\ref{sec:model}. We will then use the corresponding pricing rule
and strategy functional to construct an approximate equilibrium for the
finite-population model of Section~\ref{sec:N-player}.

Consider the system
\begin{align}
    \dot r(t)
    &=
    -\frac{1}{c\sigma^0}
    \frac{\rho^3q(t)}
         {\rho^2q(t)+1-\rho^2},
    \qquad r(0)=0,
    \label{eq:ODE-r-main}\\
    \dot q(t)
    &=
    -q(t)^2
    \left(
        \frac{1-r(t)}{1-t}-\dot r(t)
    \right)^2,
    \qquad q(0)=1.
    \label{eq:ODE-q-main}
\end{align}
By Proposition~\ref{prop:ODE-existence}, the above system admits a unique
solution $(q,r)\in C^1([0,1);\mathbb R^2)$ satisfying
\[
    r(t)\leq0,\qquad
    q(t)>0,\qquad
    \dot q(t)<0,\qquad
    \lim_{t\uparrow1}q(t)=0.
\]
Set
\begin{equation}\label{eq:Delta-main}
    \Delta(t)
    :=
    q(t)
    \exp\left(
        -\int_0^t
        \dot r(s)\sqrt{-\dot q(s)}ds
    \right)
\end{equation}
and
\begin{equation}\label{eq:k-star}
    k^*(t)
    :=
    \frac{\rho^2q(t)}
         {\rho^2q(t)+1-\rho^2},
    \qquad t\in[0,1), \qquad k^*(1):=\lim_{t\uparrow1}k^*(t)
=
\begin{cases}
    0,&\rho\in(0,1),\\
    1,&\rho=1.
\end{cases}
\end{equation}
Define the deterministic pricing kernel
\begin{equation}\label{eq:H-kernel}
\begin{aligned}
    K(t,s)
    :=
    \frac{\sqrt{-\dot q(s)}}{\sigma^0} +
    \frac{
        1+(r(s)-1)\sqrt{-\dot q(s)}
    }{
        \sigma^0\Delta(s)
    }
    \int_s^t
    \frac{\sqrt{-\dot q(u)}}{1-u}
    \Delta(u)du,
    \qquad
    0\leq s\leq t<1.
\end{aligned}
\end{equation}
By Proposition~\ref{prop:kernel-pricing-rule}, for every $t<1$ the
map $s\mapsto K(t,s)$ belongs to $C^1([0,t])$.

For 
$\gamma\in C([0,1];\R)$, define the pricing rule as
\begin{equation}\label{eq:pathwise-pricing-rule}
\begin{aligned}
    H^*(t,\gamma)
    :=
    \rho\Bigg(
        K(t,t)\gamma_t
        -
        K(t,0)\gamma_0
        -
        \int_0^t
        \partial_sK(t,s)\gamma_sds
    \Bigg), \qquad t<1,
\end{aligned}
\end{equation}
and at the terminal time $t=1$ as
\begin{equation}\label{eq:terminal-pricing-rule}
    H^*(1,\gamma)
:=
\begin{cases}
    \displaystyle\lim_{t\uparrow1}H^*(t,\gamma),
    &\text{if the finite limit exists},\\[2mm]
    0,&\text{otherwise}.
\end{cases} 
\end{equation}
The map $H^*:[0,1]\times C^0([0,1];\R) \to\R$ is measurable and non-anticipative. Moreover, if $X$ is a continuous semimartingale,
integration by parts leads us to
\begin{equation}\label{eq:pricing-rule-stochastic-integral}
    H^*(t,X)
    =
    \rho\int_0^tK(t,s)dX_s,
    \qquad t<1.
\end{equation}

\begin{thm}[Existence of a mean-field equilibrium]
\label{thm:existence}
Let $\rho\in(0,1]$, $c>0$, and $\sigma^0>0$, and let $k^*$ and
$H^*$ be defined by \eqref{eq:k-star} and
\eqref{eq:pathwise-pricing-rule}-\eqref{eq:terminal-pricing-rule}.
The equation
\begin{equation*}
    \overline X_t^*
    =
    x+
    \int_0^t
    \frac{k^*(s)}{c}
    \bigl(\rho B_1^0-P_s^*\bigr)ds
    +\sigma^0B_t^0,\qquad
    P_t^*
    =
    H^*(t,\overline X^*),
    \qquad t\in[0,1),
\end{equation*}
admits a unique continuous strong solution for the filtration $(\mathcal F_t ^0 \vee \sigma(B_1 ^0))_{t\in [0,1)}$. Moreover, both $\overline X^*$ and $P^*$ extend continuously to $[0,1]$, and
\[
    P_1^*
    =
    H^*(1,\overline X^*)
    =
    \rho B_1^0,
    \qquad
    \Prob\text{-a.s.}
\]
Finally, the processes
\begin{equation}\label{eq:mean-field-equilibrium-strategies}
\begin{aligned}
    \alpha_t^*
    &:=
    \frac{k^*(t)}{c}\bigl(V-P_t^*\bigr),&
    \overline\alpha_t^*
    &:=
    \frac{k^*(t)}{c}
    \bigl(\rho B_1^0-P_t^*\bigr),
    \qquad t\in[0,1],
\end{aligned}
\end{equation}
define a mean-field equilibrium
$(H^*,\alpha^*,\overline\alpha^*)$ in the sense of
Definition~\ref{def:MFG-equilibrium}.\end{thm}

For future reference, we record the representative insider's conditional
estimate and the market maker's conditional variance. For $t\in[0,1)$ we have
\begin{equation}\label{eq:equilibrium-filtering-identities}
    \E\left[
        \rho B_1^0
        \mid
        \mathcal F_t^I[P^*]
    \right]
    = P_t^*+k^*(t)(V-P_t^*),\qquad
    q(t) =   \Var\left(
        B_1^0
        \mid
        \mathcal F_t^{\overline X^*}
    \right).
\end{equation}
These identities are proved in the paragraph
``Kernel representation and pricing rule'' of
Subsection~\ref{subsec:proof-existence}.

\begin{prop}\label{prop:equilibrium-payoff}
For the equilibrium constructed in
Theorem~\ref{thm:existence}, the representative insider's expected
profit is
\[
    \overline J^\infty
    :=
    J(\alpha^*;P^*)
    =
    \frac{1}{2c}
    \int_0^1
    \frac{
        \rho^4q(t)^2
    }{
        \rho^2q(t)+1-\rho^2
    }dt.
\]
The integrand is understood by continuous extension at $t=1$.
\end{prop}

\begin{proof}
Let
$    U_t^*
    :=
    \E\left[
        \rho B_1^0
        \mid
        \mathcal F_t^I[P^*]
    \right]$.
By the tower property and
the first identity in \eqref{eq:equilibrium-filtering-identities},
\[
\begin{aligned}
    J(\alpha^*;P^*)
    =
    \E\left[
        \int_0^1
        \alpha_t^*(U_t^*-P_t^*)dt
        -
        \frac c2
        \int_0^1|\alpha_t^*|^2dt
    \right] =
    \frac{1}{2c}
    \int_0^1
    k^*(t)^2
    \E\left[
        (V-P_t^*)^2
    \right]dt.
\end{aligned}
\]
By the definition of $V$ and the equilibrium price rationality, we have
\[
\begin{aligned}
    \E\left[
        (V-P_t^*)^2
    \right]
    &=
    \E\left[
        \left(
            \rho\Bigl(
                B_1^0-
                \E[B_1^0\mid\mathcal F_t^{\overline X^*}]
            \Bigr)
            +
            \sqrt{1-\rho^2}G^1
        \right)^2
    \right] \\
    &=
    \rho^2
    \E\left[
        \left(
            B_1^0-
            \E[B_1^0\mid\mathcal F_t^{\overline X^*}]
        \right)^2
    \right]
    +(1-\rho^2)\E[(G^1)^2] \\
    &=
    \rho^2q(t)+1-\rho^2.
\end{aligned}
\]
Indeed, since $\mathcal F_t^{\overline X^*}\subseteq\mathcal F_1^0$,
the first term inside the square is $\mathcal F_1^0$-measurable and is
independent of the centred random variable $G^1$. The last equality follows
from \eqref{eq:equilibrium-filtering-identities}. Substitution of
\eqref{eq:k-star} yields the result.
\end{proof}

For each $N\geq2$, we use the mean-field equilibrium pricing rule and
strategy functional in the finite-population model and set
\begin{equation*}
    H^{N,*}:=H^*,
    \qquad
    a^{N,i,*}(t,p,v)
    :=
    \frac{k^*(t)}{c}(v-p_t),
    \qquad p\in C^0([0,1];\mathbb R), \quad v \in \mathbb R,  \quad i=1,\ldots,N.
\end{equation*}
Write   $ a^{N,*} :=
    \bigl(a^{N,1,*},\ldots,a^{N,N,*}\bigr)$.
The processes induced by the pair $(H^{N,*},a^{N,*})$ satisfy
\[
\begin{aligned}
    P_t^{N,*}
    &=
    H^{N,*}(t,\overline X^{N,*}), \qquad \alpha_t^{N,i,*} =
    \frac{k^*(t)}{c}
    \bigl(V^i-P_t^{N,*}\bigr),
    \qquad i=1,\ldots,N,\\
    \overline X_t^{N,*}
    &=
    x+
    \frac1N\sum_{i=1}^N
    \int_0^t\alpha_s^{N,i,*}ds
    +
    \frac{\sigma}{N}\sum_{i=1}^NB_t^i
    +
    \sigma^0B_t^0, \qquad t\in [0,1].
\end{aligned}
\]
For $t<1$, \eqref{eq:pricing-rule-stochastic-integral} yields
\begin{equation}\label{eq:PN*}
    P_t^{N,*}
    =
    \rho\int_0^t
    K(t,s)d\overline X_s^{N,*}.
\end{equation}
By Proposition~\ref{prop:well-posedness-candidate}, the pair
$(H^{N,*},a^{N,*})$ is admissible in the sense of
Definition~\ref{def:AdmissiblePair}. 

\begin{thm}[Finite-\texorpdfstring{$N$}{N} approximation]
\label{thm:eps_nash}
There exists $N_0 \geq 2$ such that for all $N \geq N_0$, the pair $(H^{N,*},a^{N,*})$ is a $(\varepsilon_N,\delta_N)$-equilibrium in the sense of Definition~\ref{def:equilibrium}, with
\[
    \varepsilon_N
    =
    \mathcal O\left(\frac1N\right),
    \qquad
    \delta_N
    =
    \mathcal O\left(\frac1{\sqrt N}\right).
\]
If $\rho=1$, then $\varepsilon_N
    =
    \mathcal O\left(\frac{1}{N^2}\right)$.
\end{thm}

\begin{corollary}[Perfectly correlated signals]
\label{cor:perfect-correlation}
Assume $\rho=1$ and set  $\chi:=1+\frac{1}{c\sigma^0}$.
Then the pricing kernel is
\begin{equation}\label{eq:perfect-correlation-kernel}
    K(t,s)
    =
    \frac{\chi}{\sigma^0}
    \bigl(1+(\chi^2-1)s\bigr)^{-\frac{\chi}{\chi+1}}
    \bigl(1+(\chi^2-1)t\bigr)^{-\frac{1}{\chi+1}},
    \qquad
    0\le s\le t\le1.
\end{equation}
The corresponding pricing rule is defined by
\eqref{eq:pathwise-pricing-rule} for $t<1$ and by
\eqref{eq:terminal-pricing-rule} at $t=1$, and the equilibrium trading
rates and price satisfy
\begin{equation}\label{eq:perfect-correlation-strategies}
    \alpha_t^*
    =
    \overline\alpha_t^*
    =
    \frac{1}{c}\bigl(B_1^0-P_t^*\bigr),
    \qquad
    P_t^*=H^*(t,\overline X^*),
    \qquad t\in[0,1].
\end{equation}
\end{corollary}

\begin{proof}
When $\rho=1$, the ODE for $r$ reduces to  $\dot r(t)=-({c\sigma^0})^{-1}$, $r(0)=0$,
and hence  $r(t)=-{t}/({c\sigma^0})$.
Direct substitution into the equation for $q$ leads to
\[
    q(t)
    =
    \frac{1-t}{1+(\chi^2-1)t},
    \qquad t\in[0,1).
\]
Moreover,   $ k^*(t)  =
    {q(t)}/{q(t)}  =1$, $t<1$,
and therefore $k^*(1)=1$ by continuous extension.
Substituting these expressions into
\eqref{eq:Delta-main} and \eqref{eq:H-kernel} yields
\eqref{eq:perfect-correlation-kernel}. Since $\rho=1$ also implies
$V=B_1^0$, the equilibrium strategies in
\eqref{eq:mean-field-equilibrium-strategies} reduce to
\eqref{eq:perfect-correlation-strategies}. 
\end{proof}

\begin{remark}
Notice that the previous result differs from the classical model of
Back, Cao and Willard~\cite{Back2000}, where no symmetric linear equilibrium
exists when several insiders have perfectly correlated signals. There is
no contradiction, since in the present model the quadratic trading costs
regularise the insiders' trading rates.
\end{remark}

\section{Numerical illustrations and economic interpretation}
\label{sec:numerical}

In this section we use numerical illustrations to study the dependence of
the quantities associated with the finite-population candidate on the number of insiders and on the model parameters. We consider four quantities. Market depth measures the inverse of the sensitivity of prices to order flow; residual uncertainty measures the
information on the fundamental which has not yet been revealed; trading
intensity measures the response of the insiders to their informational
advantage; and expected profit measures the value of private information
net of trading costs.

\begin{figure}[H]
    \centering
    \includegraphics[width=\linewidth]{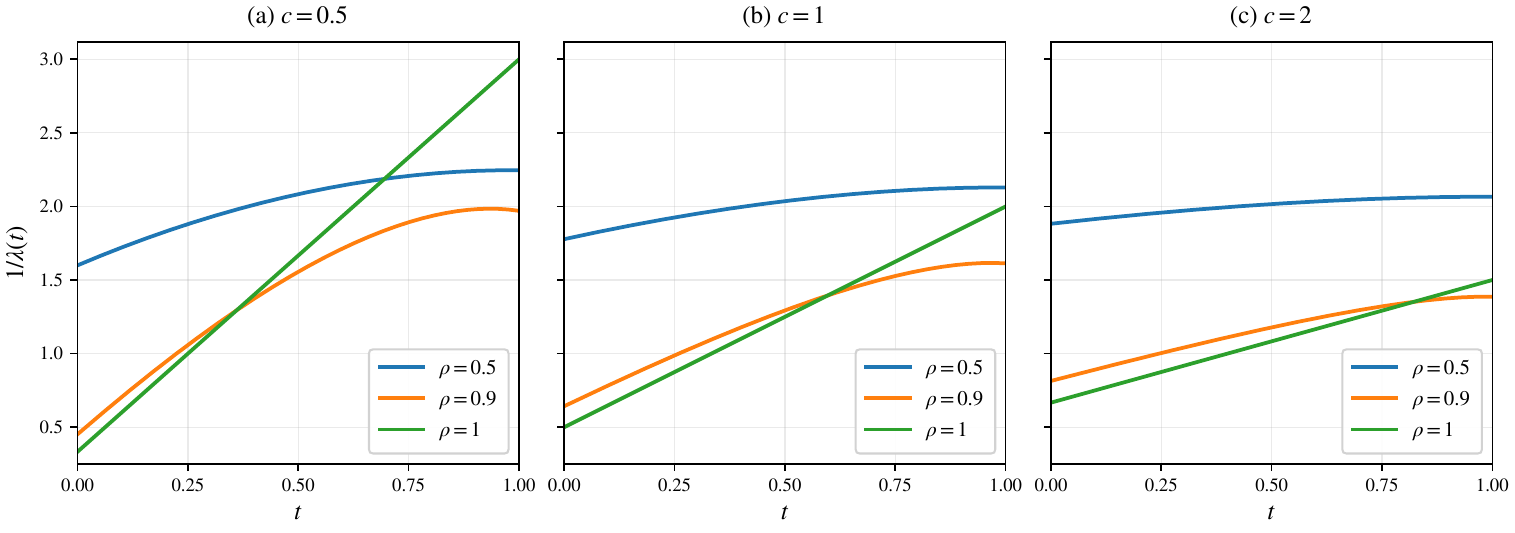}
    \caption{Market depth, \(1/\lambda(t)=1/(\rho K(t,t))\),
    across different values of \(\rho\) and \(c\).}
    \label{fig:market-depth}
\end{figure}

We compare the finite-population quantities with their mean-field limits
as \(N\) increases and study the effects of the correlation parameter
\(\rho\) and the trading cost \(c\). Throughout this section we set
\(\sigma^0=\sigma=1\) and \(x=0\).
Market depth associated with the candidate pricing rule is independent of \(N\), so Figure~\ref{fig:market-depth} compares its dependence on \(\rho\) and \(c\).
In the remaining time-series figures, rows correspond to the displayed
values of \(\rho\), columns to \(c=0.5,1,2\), and the solid curves
represent \(N=10,30,100\), while the dashed curve represents the
mean-field limit. Values at \(t=1\) are understood as left limits.

The quantities considered below are standard in the insider-trading
literature and are, in particular, among the numerical indicators studied
by Back, Cao and Willard~\cite[Section V]{Back2000}.

\paragraph{Market depth.}
Following Kyle~\cite{Kyle1985}, we define market depth
as the reciprocal of the instantaneous price-impact
coefficient. For the finite-population candidate, \eqref{eq:PN*} allows us to obtain
\[
    P_t^{N,*}
    =
    \rho\int_0^t K(t,s)d\overline X_s^{N,*},
    \qquad t<1.
\]
Thus the instantaneous impact of aggregate order flow on the quoted price
is
\[
    \lambda(t)=\rho K(t,t),
\]
and market depth is
\[
    \frac{1}{\lambda(t)}
    =
    \frac{1}{\rho K(t,t)}.
\]
Since the pricing rule \(H^{N,*}=H^*\) and its kernel do not depend on
\(N\), this market depth is the same for every finite-population candidate,
\(N\geq2\), and for the mean-field equilibrium.

Figure~\ref{fig:market-depth} shows that, for the parameter values considered, depth generally increases with time. A higher correlation lowers depth at the beginning of the auction and is associated with a larger overall increase in depth over the trading horizon. The ordering across correlation levels may therefore change later in the auction. Higher trading costs increase depth early in the auction, whereas the ordering is reversed near maturity.

The greater depth at the beginning of the auction is consistent with trading costs slowing the initial revelation of information through order flow.

For $\rho\in \{0.5, 0.9\}$, depth decreases slightly just before maturity, but this behaviour is hard to  distinguish at the scale of the figure. This pattern is observed for all three cost levels considered.

A uniform decrease in $\lambda$ with respect to $c$ is already ruled out by the explicit case $\rho=1$. Indeed, by Corollary~\ref{cor:perfect-correlation}, $\lambda(t;c)=\chi/[\sigma^0(1+(\chi^2-1)t)]$. Therefore, $\lambda(0;c)=1/\sigma^0+1/[c(\sigma^0)^2]$ is strictly decreasing in $c$, whilst
$\lambda(1;c)=c/(1+c\sigma^0)$ is strictly increasing.

\paragraph{Residual uncertainty.}
Residual uncertainty measures the information about the fundamental which
remains unknown to the market maker after observing order flow.
In the mean-field equilibrium, rationality of the price leads to
\[
    \Sigma^\infty(t)
    :=
    \Var\!\left(
        \rho B_1^0
        \mid
        \mathcal F_t^{\overline X^*}
    \right)
    =
    \E\!\left[(\rho B_1^0-P_t^*)^2\right]
    =
    \rho^2q(t).
\]
The conditional variance is deterministic and converges to zero as
\(t\uparrow1\).
For finite \(N\), we write
\[
    \widehat P_t^{N,*}
    :=
    \E\!\left[
        \overline V^N
        \mid
        \mathcal F_t^{\overline X^{N,*}}
    \right].
\]
This is the exact conditional valuation along the candidate order flow.
We measure the information contained in the candidate
order flow by
\[
    \Sigma^N(t)
    :=
    \E\!\left[
        \Var\!\left(
            \overline V^N
            \mid
            \mathcal F_t^{\overline X^{N,*}}
        \right)
    \right]
    =
    \E\!\left[
        (\overline V^N-\widehat P_t^{N,*})^2
    \right].
\]
The filtering calculation in Appendix~\ref{appC:residual} yields $\Sigma^N(t)=w_N^\top Q_N(t)w_N,$ and $\dot\Sigma^N(t)=-R_N\lambda_N(t)^2\leq0,$ with $\Sigma^N(0)=\rho^2+({1-\rho^2})/{N}.$ 
Thus residual uncertainty is non-increasing in time, and its rate of
decrease is determined by the coefficient \(\lambda_N\), computed from
the conditional covariance \(Q_N\) in Appendix~\ref{appC:residual}.

\begin{figure}[H]
    \centering
    \includegraphics[width=1\linewidth]{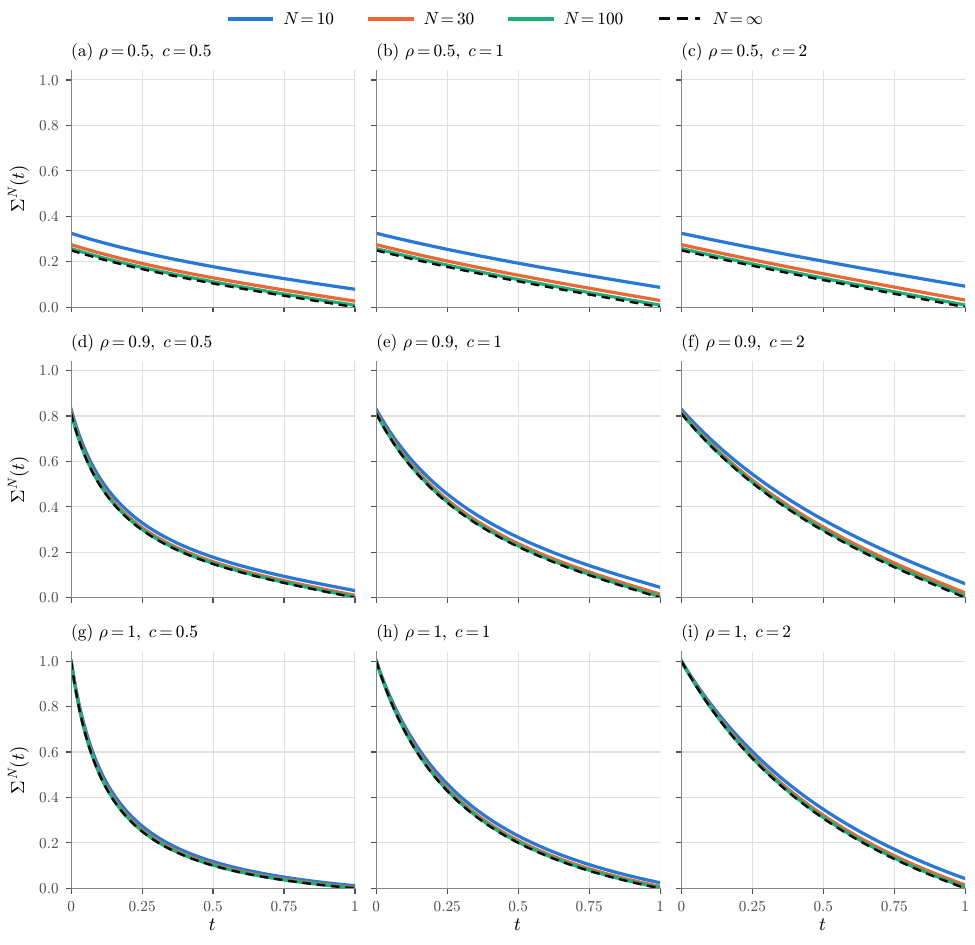}
    \caption{Residual uncertainty for \(N=10,30,100\) and the
    mean-field limit, across different values of \(\rho\) and \(c\).}
    \label{fig:residual-uncertainty}
\end{figure}

Figure~\ref{fig:residual-uncertainty} shows that uncertainty decreases with
time for all the parameter values considered. This is consistent with the earlier literature on the Kyle-Back model where the insider slowly reveals her private information to the market. For fixed \((\rho,c)\),
the finite-population curves approach the mean-field benchmark as \(N\)
grows. When \(\rho<1\), part of the ordering is already present at
\(t=0\), since the variance of the aggregate fundamental depends on \(N\).
Higher trading costs slow down the reduction of uncertainty and therefore
leave more uncertainty for every $t\in(0,1)$. Correlation also affects
the initial level: when \(\rho<1\), the variance of the aggregate
fundamental depends on \(N\), while for \(\rho=1\) all curves start from
one.

These observations differ from those of Back, Cao and Willard~\cite{Back2000}. In their model without trading costs, a substantial amount of private information may remain near maturity and market depth may
vanish. For the parameter values considered here, residual uncertainty is non-increasing in time, whereas market depth generally increases. Thus the loss of liquidity near maturity found by Back, Cao and Willard does not appear in our numerical results.

\paragraph{Trading intensity.}
Trading intensity measures the response of an insider's trading rate to
perceived mispricing. In the mean-field equilibrium,
\[
    \alpha_t^*
    =
    \frac1c\bigl(U_t^*-P_t^*\bigr),
    \qquad
    U_t^*
    :=
    \E\!\left[
        \rho B_1^0
        \mid
        \mathcal F_t^I[P^*]
    \right],
\]
so the mean-field intensity is the constant
\[
    \beta^\infty(t)=\frac1c.
\]
For finite \(N\), the candidate strategy
\[
    \alpha_t^{N,i,*}
    =
    \frac{k^*(t)}c
    \bigl(V^i-P_t^{N,*}\bigr)
\]
is expressed in terms of the insider's private signal rather than their
conditional valuation
\[
    U_t^{N,i,*}
    :=
    \E\left[
        \overline V^N
        \mid
        \mathcal F_t^{N,i,*}
    \right].
\]
Thus, in general, there is no deterministic coefficient which relates
\(\alpha_t^{N,i,*}\) exactly to
\(U_t^{N,i,*}-P_t^{N,*}\). We therefore define trading intensity as the
coefficient of the \(L^2\)-projection of the candidate trading rate onto
perceived mispricing:
\[
    \beta_N^{\mathrm{OLS}}(t)
    :=
    \frac{
        \E\!\left[
            \alpha_t^{N,i,*}
            \bigl(U_t^{N,i,*}-P_t^{N,*}\bigr)
        \right]
    }{
        \E\!\left[
            \bigl(U_t^{N,i,*}-P_t^{N,*}\bigr)^2
        \right]
    }.
\]
This coefficient is a \emph{proxy} and it measures the sensitivity of the candidate trading rate to perceived mispricing. Away from maturity, Lemma~\ref{eps:lem:Gamma-bound} implies that it approaches the mean-field benchmark \(1/c\) as \(N\) grows, in the corresponding weighted \(L^2\) sense.

For computation, set
\[
    \mathcal E^N(t)
    :=
    \E\left[
        (\overline V^N-P_t^{N,*})^2
    \right],
    \qquad
    \mathcal V^N(t)
    :=
    \E\left[
        \Var\left(
            \overline V^N
            \mid
            \mathcal F_t^{N,i,*}
        \right)
    \right].
\]
From the calculations in Appendix~\ref{appC:trading}, we have 
\[
    \beta_N^{\mathrm{OLS}}(t)
    =
    \frac{k^*(t)}{c\chi_N(t)},
    \qquad
    \chi_N(t)
    :=
    \frac{\mathcal E^N(t)-\mathcal V^N(t)}
         {\mathcal E^N(t)}.
\]

\begin{figure}[H]
    \centering
    \includegraphics[width=1\linewidth]{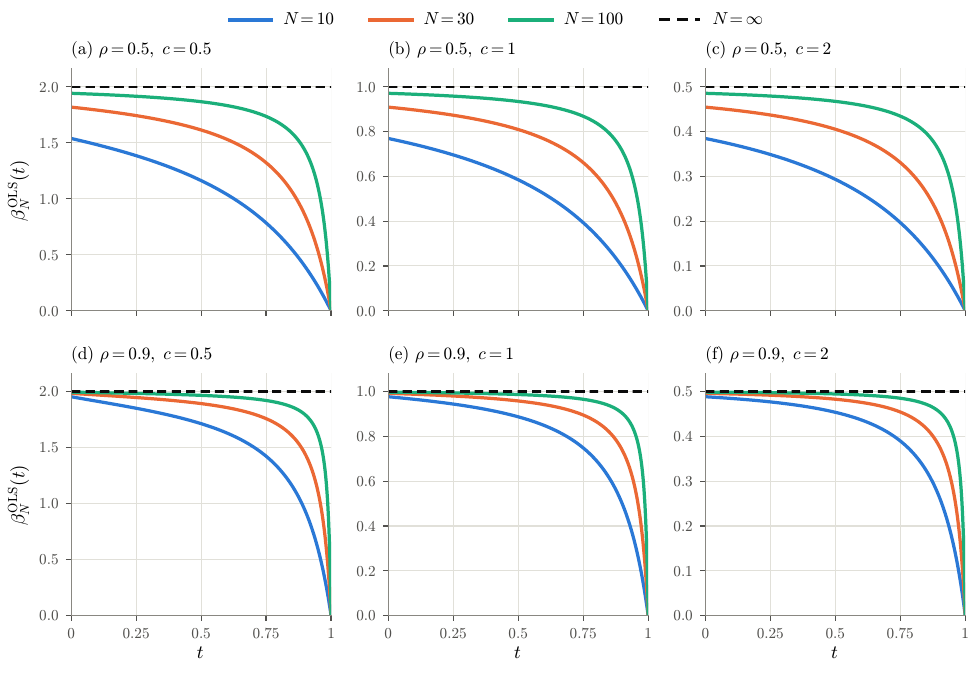}
    \caption{Trading intensity for \(N=10,30,100\) and the mean-field
    limit, across different values of \(\rho\) and \(c\).}
    \label{fig:trading-intensity}
\end{figure}

Figure~\ref{fig:trading-intensity} shows that, when \(\rho<1\), the
finite-population intensity is below the mean-field level \(1/c\) and
decreases with time for the parameter values considered. As \(N\)
increases, the curves approach the mean-field value. The difference is
due to the fact that the finite-population candidate depends on the
private-signal gap \(V^i-P^{N,*}\), whereas intensity is measured
relative to the conditional-valuation gap \(U^{N,i,*}-P^{N,*}\).
When \(\rho=1\), these notions coincide and
\(\beta_N^{\mathrm{OLS}}(t)=1/c\) for every \(N\) and \(t\).
For the parameter values considered, higher trading costs shift the
intensity curves downwards.

For \(\rho<1\), the decrease of trading intensity with time is
qualitatively consistent with the waiting-game effect in Back, Cao and
Willard~\cite{Back2000}, where insiders with imperfectly correlated signals
become more cautious as the auction proceeds. In the present model,
however, intensity is measured relative to conditional mispricing and
trading is also affected by the quadratic costs.

\paragraph{Expected profits.}
 Since populations of different sizes are compared,
we consider the average profit per insider.
For the mean-field equilibrium, by Proposition~\ref{prop:equilibrium-payoff},
we have 
\[
    \overline J^\infty
    =
    \frac1{2c}\int_0^1
    \frac{\rho^4q(t)^2}
         {\rho^2q(t)+1-\rho^2}dt.
\]
For finite \(N\), symmetry yields
\[
    \overline J^N
    :=
    \frac1N\sum_{i=1}^N
    J^{N,i}(H^{N,*},a^{N,*})
    =
    J^{N,i}(H^{N,*},a^{N,*}).
\]
We denote by \(\overline J^\infty(t)\) the corresponding cumulative profit,
obtained by integrating up to time \(t\). Similarly, \(\overline J^N(t)\)
is defined by replacing the upper integration limit \(1\) by \(t\).
The calculation in Appendix~\ref{app:numerical-payoff} then yields
\[
    \overline J^N(t)
    =
    \overline J^\infty(t)
    +
    \frac{\pi^\infty(t)}{N},\qquad
    \pi^\infty(t)
    :=
    \frac1{2c}\int_0^t
    \left[
        k^*(s)\bigl(2-k^*(s)\bigr)e(s)
        +(1-\rho^2)k^*(s)^2
    \right]ds.
\]
In particular, at \(t=1\), we have
\[
    \overline J^N
    =
    \overline J^\infty+\frac{\pi^\infty}{N},
    \qquad
    \pi^\infty:=\pi^\infty(1).
\]
Thus the candidate expected profit converges to the mean-field profit with the
exact rate \(1/N\).

\begin{figure}[H]
    \centering
    \includegraphics[width=1\linewidth]{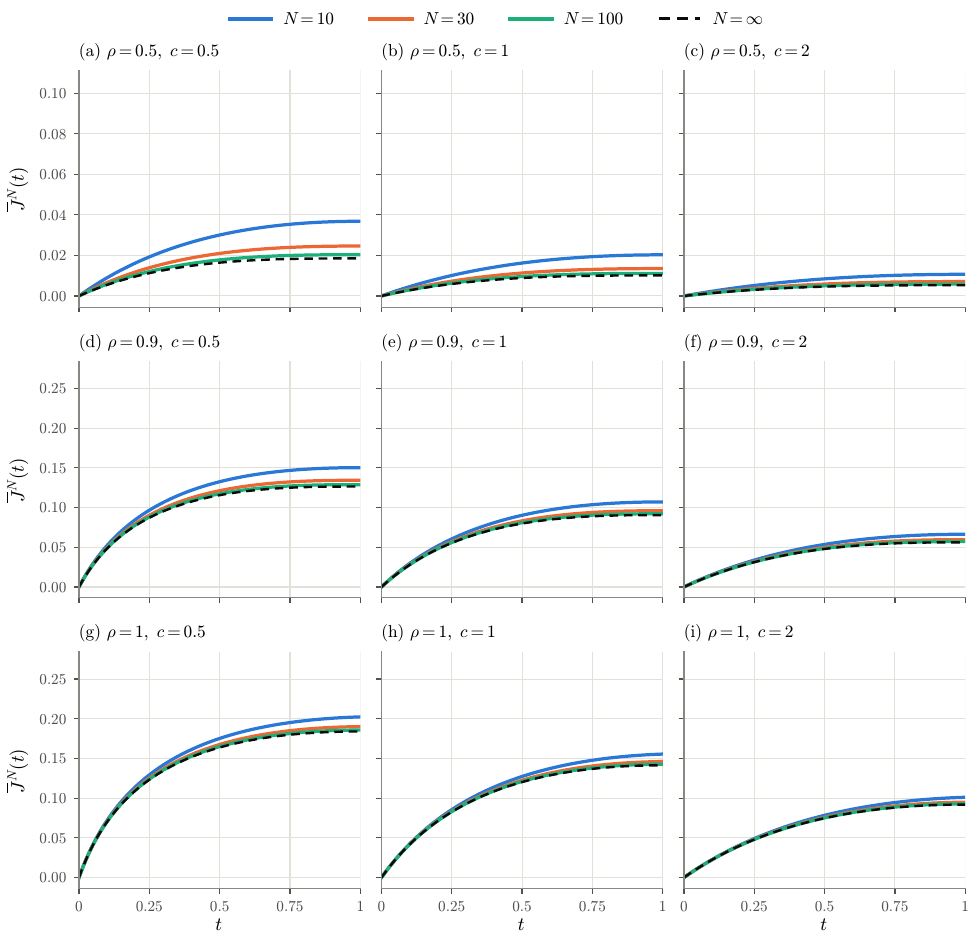}
    \caption{Cumulative expected profit per insider for \(N=10,30,100\)
    and the mean-field limit, across different values of \(\rho\) and
    \(c\).}
    \label{fig:payoff-cumulative}
\end{figure}

Figure~\ref{fig:payoff-cumulative} shows that most of the expected profit
is obtained early in the auction, whereas the marginal gain decreases as
information is incorporated into prices. The exact decomposition above
also explains the ordering across populations: for every \(N\), the
finite-population candidate profit exceeds the mean-field profit by a term
of order \(1/N\).

\begin{figure}[H]
    \centering
    \includegraphics[width=1\linewidth]{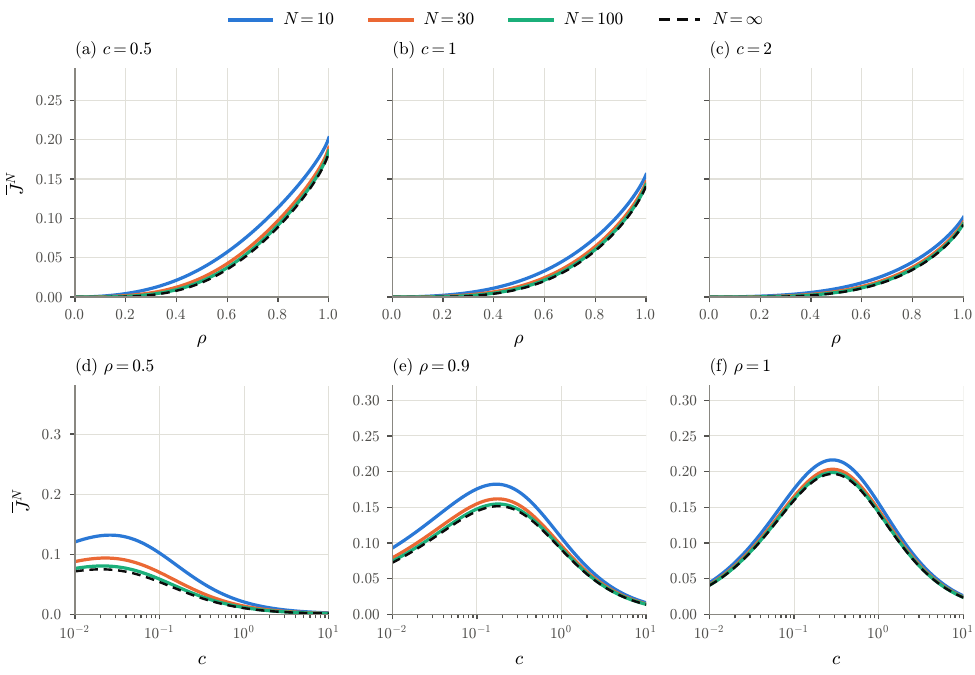}
    \caption{Terminal expected profit per insider as a function of
    \(\rho\) and \(c\), for \(N=10,30,100\) and the mean-field limit.}
    \label{fig:payoff-total}
\end{figure}

Figure~\ref{fig:payoff-total} shows that expected profit increases with
the correlation parameter for the parameter values considered.
Its dependence on the trading cost is non-monotone over the displayed
range, with the largest profits attained at interior cost levels.
Low costs lead to faster information revelation, while high costs directly
reduce the gains from trading. Thus the numerical results display the
trade-off between preserving an informational advantage and the cost of
exploiting it. 

The decrease of expected profit per insider as \(N\) increases is
consistent with the usual competition effect in models with several
insiders: stronger competition reduces the rents generated by private
information; see, in particular, Back, Cao and Willard~\cite{Back2000}. 

\paragraph{Bell-shape interpretation.}
To interpret the bell-shape behaviour between the limiting expected profit and trading costs, we define 
\[\mathcal A(c):=\int_0^1\E\!\left[(U_t^*(c)-P_t^*(c))^2\right]dt.\] Since, in equilibrium, we have $\alpha_t^*=\frac{U_t^*(c)-P_t^*(c)}{c}$, for every fixed correlation in the interval \((0, 1]\), the limiting profit can be written as \[ \overline J^\infty(c) = \frac{\mathcal A(c)}{2c}.\]
The quantity $\mathcal A(c)$ measures the cumulative variance of the perceived mispricing by the insider and can therefore be interpreted as a measure of the informational advantage that remains potentially usable by the insider within the trading time horizon.

This decomposition highlights two opposite effects. On the one hand, the factor $1/c$ captures the direct effect of trading costs. Holding the informational advantage fixed, a larger $c$ reduces the intensity with which the insider can monetize the mispricing. On the other hand, trading costs also affect the endogenous evolution of the informational advantage. A larger $c$ reduces informed trading aggressiveness, slowing down the incorporation of private information into prices and allowing the perceived mispricing to persist for longer. The bell shape can therefore be interpreted as the outcome of a trade-off between the exploitation and the persistence of the informational advantage. To quantify the relative strength of these two effects, we define the relative elasticity of the payoff with respect to the trading costs
\[\mathcal E_J(c):=\frac{c}{\overline J^\infty(c)} \frac{\partial}{\partial c}\overline J^\infty(c).\]
Whenever $\mathcal A$ is differentiable, we can write the relative elasticity of the payoff in terms of the relative elasticity of informational advantage
\[\mathcal E_J(c)=-1+\mathcal E_{\mathcal A}(c),\qquad
\mathcal E_{\mathcal A}(c):=\frac{c}{\mathcal A(c)}\frac{\partial}{\partial c} \mathcal A(c).\]
Hence \[\frac{\partial}{\partial c} \overline J^{\infty}(c)>0 \iff\mathcal E_{\mathcal A}(c)>1,\qquad\frac{\partial}{\partial c} \overline J^{\infty}(c)<0\iff\mathcal E_{\mathcal A}(c)<1,\]
while at an interior maximum $c^*$ one has $\mathcal E_{\mathcal A}(c^*)=1$.

Thus, the relative elasticity provides a simple measure of whether the persistence effect is sufficiently strong to compensate for the direct negative effect of trading costs.

\begin{figure}[H]
    \centering
    \includegraphics[width=0.75\textwidth]{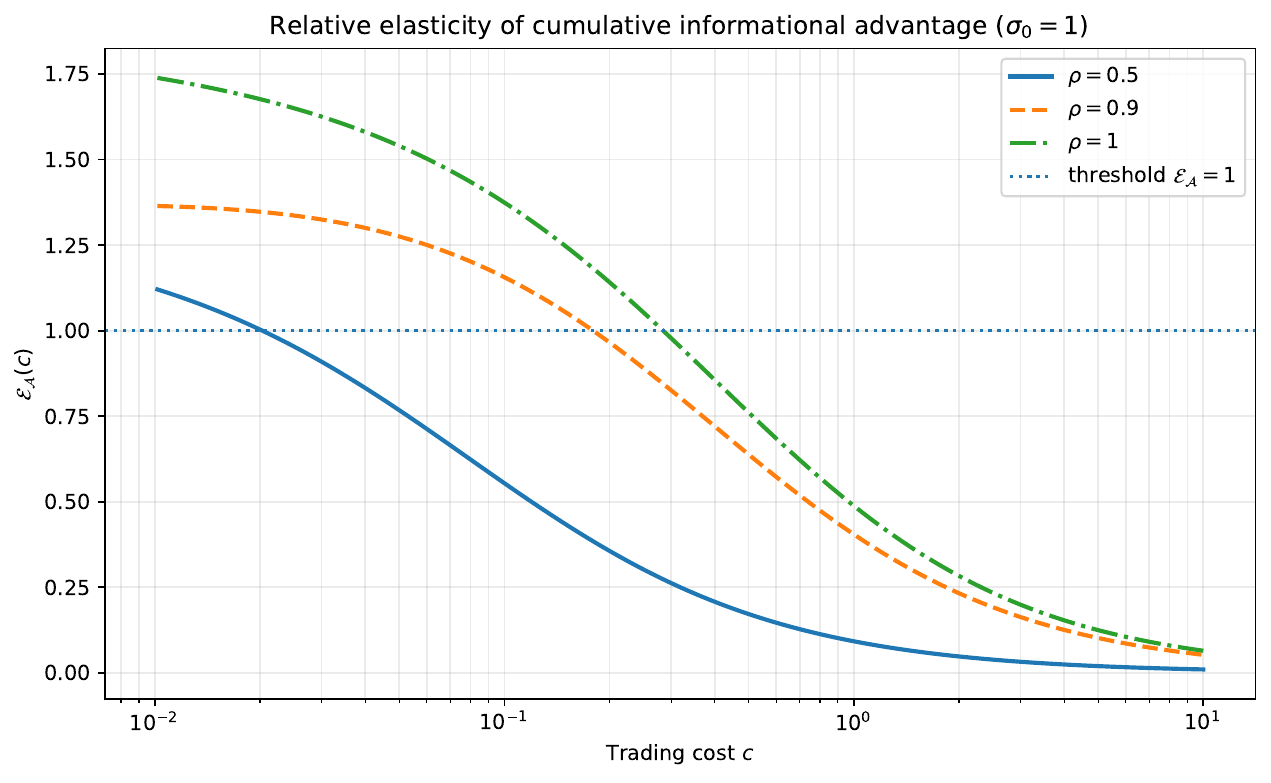}
    \caption{Relative elasticity of cumulative informational advantage.
    The horizontal line marks the threshold $\mathcal E_{\mathcal A}=1$. Above the threshold, the persistence effect more than offsets the direct effect of trading costs, so the
    insider's expected profit increases with $c$; below the threshold,
    the direct cost effect dominates. The crossing shifts towards lower
    trading costs as $\rho$ decreases.}
    \label{fig:elasticity_A}
\end{figure}

Figure~\ref{fig:elasticity_A} illustrates this mechanism numerically. The threshold $\mathcal E_{\mathcal A}=1$ separates the region in which the persistence effect dominates the direct cost effect from the region in which the latter becomes dominant. Moreover, the crossing shifts
towards lower values of $c$ as $\rho$ decreases.

\paragraph{The role of correlation.}
The numerical evidence in Figure~\ref{fig:elasticity_A} suggests that
correlation plays a crucial role in determining the strength of the
persistence effect. This can also be seen analytically in the
small-correlation limit. Indeed, for every fixed $c>0$, the equilibrium
ODEs \eqref{eq:ODE-r-main}-\eqref{eq:ODE-q-main} imply that, as $\rho\downarrow0$, $r(t;c, \rho)\rightarrow0$ and $q(t;c,\rho)\rightarrow1-t$.
Therefore, by dominated convergence, \[ \frac{\mathcal A(c,\rho)}{\rho^4}\rightarrow\int_0^1(1-t)^2dt= \frac13,\] and therefore $\overline J^\infty(c,\rho)\sim\frac{\rho^4}{6c}$ as $\rho\downarrow0$.
Thus, at any fixed positive trading-cost level, the leading-order dependence of the payoff on $c$ becomes purely decreasing as correlation vanishes. In this sense, the mechanism generating the increasing part of the bell shape becomes progressively weaker as $\rho$ decreases, and provides a heuristic explanation for the shift of the peak towards lower trading costs observed in the numerical results.
This behaviour at the limit is consistent with the work of \c{C}etin \cite{Cetin2025}, who studies a Kyle model with a penalty term and a single insider, in which the fundamental value is independent of the demand from traders influenced by noise and, in the Gaussian case, finds that the insider’s profit decreases as the penalty rate increases.

\section{Proofs of the main results}\label{sec:proofmain}
\subsection{Proof of Theorem~\ref{thm:existence}}
\label{subsec:proof-existence}

We first introduce, on every compact interval $[0,T]\subset[0,1)$, a
linear Gaussian filtering system depending on a deterministic coefficient
\(k\). Its conditional covariance is described by two scalar functions
\(q^k\) and \(r^k\). The conditional variance \(q^k\) enters the Gaussian
update of the insider's valuation, whereas \(r^k\) is the covariance term
needed in the filtering equations. The mean-field consistency condition
will determine \(k\) through a fixed-point relation involving \(q^k\).
Substitution of this relation into the covariance equations leads to the ODE
system in Theorem~\ref{thm:existence}. We will then derive the corresponding
pricing rule and extend it to the terminal time.

The auxiliary results needed in the proof are collected in
Appendix~\ref{app:existence}. In the sequel, \(e_1\) and \(e_2\) denote the
canonical basis vectors of \(\mathbb R^2\).

\paragraph{A parametric Gaussian filtering system.}
Let \(T<1\) and fix \(k\in C^0 ([0,T];\mathbb R)\). Under the initially enlarged filtration
\(\bigl(\mathcal F_t^0\vee\sigma(B_1^0)\bigr)_{t<1}\), the Brownian motion \(B^0\) has the decomposition
\begin{equation}\label{eq:bridge-existence-proof}
    dB^0_t
    =
    dW_t+\frac{B^0_1-B^0_t}{1-t}dt,
    \qquad t\in[0,T],
\end{equation}
where \(W\) is a Brownian motion independent of $B_1 ^0$. Set
\[
    Z_t:=\begin{pmatrix}B^0_t\\ B^0_1\end{pmatrix},
    \qquad
    A(t):=
    \begin{pmatrix}
        -\dfrac1{1-t}&\dfrac1{1-t}\\[2mm]
        0&0
    \end{pmatrix},
\]
so that we can write
$    dZ_t=A(t)Z_tdt+e_1dW_t$.
Define
\begin{equation}\label{eq:C-k-main-proof}
    C_k(t)
    :=
    \begin{pmatrix}
        -\dfrac{\sigma^0}{1-t}\\[2mm]
        \dfrac{\rho}{c}k(t)+\dfrac{\sigma^0}{1-t}
    \end{pmatrix}
\end{equation}
and let
\begin{equation}\label{eq:Y-k-main-proof}
    dY^k_t=C_k(t)^\top Z_tdt+\sigma^0dW_t,
    \qquad Y^k_0=x.
\end{equation}
Proposition~\ref{prop:parametric-filter} provides a deterministic covariance matrix $\Sigma^k$ and processes $\widehat Z^k=(\widehat Z^{k,1},\widehat Z^{k,2})^\top$ and
$\overline X^k$ such that
\begin{equation*}
\begin{aligned}
    \widehat Z^k_t
    &=
    \E\left[Z_t\mid\mathcal F_t^{\overline X^k}\right],
    &
    \mathcal F_t^{\overline X^k}
    &=
    \mathcal F_t^{Y^k},\\
    \overline X^k_t
    &=
    Y^k_t-\frac{\rho}{c}\int_0^t
    k(s)\widehat Z^{k,2}_sds,
    &
    \Sigma^k(t)
    &=
    \E\left[
        (Z_t-\widehat Z^k_t)
        (Z_t-\widehat Z^k_t)^\top
    \right].
\end{aligned}
\end{equation*}
Set $P^k_t:=\rho\widehat Z^{k,2}_t$,
 $   q^k(t):=\Sigma^k_{22}(t)$.
Combining the expression for $\overline X^k$ above with \eqref{eq:bridge-existence-proof},
\eqref{eq:C-k-main-proof}, and \eqref{eq:Y-k-main-proof}, we get
\begin{equation*}
    d\overline X^k_t
    =
    \frac{k(t)}{c}
    \bigl(\rho B^0_1-P^k_t\bigr)dt
    +\sigma^0dB^0_t.
\end{equation*}
Moreover, we have
$    P^k_t
    =
    \E[
        \rho B^0_1
        \mid\mathcal F_t^{\overline X^k}
    ]$, $t\in[0,T]$.

\paragraph{Conditional Gaussian update and the equilibrium condition.}
By Proposition~\ref{prop:conditional-update},
\begin{equation*}
    \E[\rho B^0_1\mid\mathcal F_t^I[P^k]]
    =
    P^k_t
    +
    \frac{\rho^2q^k(t)}{\rho^2q^k(t)+1-\rho^2}
    \bigl(V-P^k_t\bigr).
\end{equation*}
For a fixed price \(P^k\), set
   $ U_t^k
    :=
    \E [
        \rho B_1^0
        \mid
        \mathcal F_t^I[P^k]]$ for $t\in[0,T]$,
and denote by \(J_T(\cdot;P^k)\) the representative insider's
objective restricted to \([0,T]\). For every
\(\beta\in\mathbb H^2(\mathbb F^I[P^k])\), the tower property and
completion of the square lead to 
\[
    J_T(\beta;P^k)
    =
    \E \left[\int_0^T
    \left(
        \beta_t(U_t^k-P_t^k)
        -\frac c2|\beta_t|^2
    \right)dt \right]=
    J_T(\alpha^k;P^k)
    -
    \frac c2
    \E \left[\int_0^T
    |\beta_t-\alpha_t^k|^2dt \right],
\]
where   $ \alpha_t^k :=({U_t^k-P_t^k})/{c}$.
Thus \(\alpha^k\) is the unique maximiser, up to
\(\Prob\otimes dt\)-a.e.\ equality on \(\Omega\times[0,T]\). By the
previous conditional Gaussian update,
\[
    \alpha^k_t
    =
    \frac1c
    \frac{\rho^2q^k(t)}
         {\rho^2q^k(t)+1-\rho^2}
    \bigl(V-P^k_t\bigr).
\]
Since \(P^k_t\) is \(\mathcal F^0_1\)-measurable,
\begin{equation*}
    \E[\alpha^k_t\mid\mathcal F^0_1]
    =
    \frac1c
    \frac{\rho^2q^k(t)}{\rho^2q^k(t)+1-\rho^2}
    \bigl(\rho B^0_1-P^k_t\bigr).
\end{equation*}
Comparison with the dynamics of $\overline X^k$ shows that the mean-field
consistency condition in Definition~\ref{def:MFG-equilibrium} requires
\begin{equation*}
    k(t)
    =
    \frac{\rho^2q^k(t)}{\rho^2q^k(t)+1-\rho^2},
    \qquad t\in[0,T].
\end{equation*}

\paragraph{The covariance equation and the ODE system.}
Proposition~\ref{prop:covariance-reduction} shows that
\(q^k>0\) on \([0,T]\) and that there exists a function \(r^k\) such
that
\begin{equation*}
    \Sigma^k(t)
    =
    q^k(t)
    \begin{pmatrix}
        r^k(t)^2&r^k(t)\\
        r^k(t)&1
    \end{pmatrix},
\end{equation*}
and
\begin{equation*}
\begin{aligned}
    \dot r^k(t)
    &=-\frac{\rho}{c\sigma^0}k(t),
    &r^k(0)&=0,\\
    \dot q^k(t)
    &=-q^k(t)^2
      \left(
        \frac{1-r^k(t)}{1-t}
        +\frac{\rho}{c\sigma^0}k(t)
      \right)^2,
    &q^k(0)&=1.
\end{aligned}
\end{equation*}
Substituting the previous expression for $k$ into this system, we obtain
\begin{equation*}
\begin{aligned}
    \dot r(t)
    &=-\frac{1}{c\sigma^0}
      \frac{\rho^3q(t)}{\rho^2q(t)+1-\rho^2},
    &r(0)&=0,\\
    \dot q(t)
    &=-q(t)^2
      \left(
        \frac{1-r(t)}{1-t}-\dot r(t)
      \right)^2,
    &q(0)&=1.
\end{aligned}
\end{equation*}
This is the system \eqref{eq:ODE-r-main}-\eqref{eq:ODE-q-main}. By Proposition~\ref{prop:ODE-existence}, this system has a unique solution
\((q,r)\in C^1([0,1);\mathbb R^2)\), with
\begin{equation*}
    0<q(t)\le 1-t,
    \qquad
    \dot q(t)<0,
    \qquad
    r(t)\le0,
    \qquad t\in[0,1).
\end{equation*}

\paragraph{Kernel representation and pricing rule.}
We now apply the previous construction with \(k=k^*\), where \(k^*\) is
defined by \eqref{eq:k-star}, and write \(\widehat Z^*:=\widehat Z^{k^*}\). By uniqueness of the parametric covariance system in Proposition~\ref{prop:covariance-reduction}, we have
$q^{k^*}=q$ and $r^{k^*}=r$ on every $[0,T]$, $T<1$. By
Lemma~\ref{lem:coupled-well-posedness}, the coupled equations in
Theorem~\ref{thm:existence} admit a unique continuous strong solution
on every compact interval \([0,T]\subset[0,1)\). Moreover,
from Proposition~\ref{prop:kernel-pricing-rule} \emph{(i)-(iii)} we have 
\[
    \widehat Z_t^{*,2}
    =
    \int_0^t K(t,s)d\overline X_s,
    \qquad
    H^*(t,X)
    =
    \rho\int_0^t K(t,s)dX_s,
    \qquad t<1,
\]
for every continuous semimartingale \(X\), and shows that \(H^*\) is
measurable and non-anticipative. Consequently, setting
\begin{equation*}
    P_t^*
:= \rho\widehat Z_t^{*,2} :=
H^*(t,\overline X^*), \quad 
    \alpha^*_t
    :=\frac{k^*(t)}{c}\bigl(V-P^*_t\bigr),\quad
    \overline\alpha^*_t
    :=\frac{k^*(t)}{c}\bigl(\rho B^0_1-P^*_t\bigr),
    \quad t<1,
\end{equation*}
we have
\[
    \overline X^*_t
    =
    x+\int_0^t\overline\alpha^*_sds+\sigma^0B^0_t.
\]
Applying the previous rationality identity and
Proposition~\ref{prop:conditional-update} with \(k=k^*\), and using
\eqref{eq:k-star}, we obtain
\begin{equation*}
    P^*_t
    =\E[\rho B^0_1\mid\mathcal F_t^{\overline X^*}], \qquad
    \E[\rho B^0_1\mid\mathcal F_t^I[P^*]]
    =P^*_t+k^*(t)(V-P^*_t).
\end{equation*}
Set
$    U_t^*  :=    \E[   \rho B^0_1
        \mid\mathcal F_t^I[P^*] ]$.
By the second identity above,  $U_t^*-P_t^*
    =    k^*(t)(V-P_t^*)$,
and hence  $\alpha_t^*
    =    \frac{U_t^*-P_t^*}{c}$.
For every
$\beta\in\mathbb H^2(\mathbb F^I[P^*])$, the tower property gives
\[    J(\beta;P^*)
    =
    \E \left[\int_0^1
    \left(
        \beta_t(U_t^*-P_t^*)
        -\frac c2|\beta_t|^2
    \right)dt \right] =
    J(\alpha^*;P^*)
     -\frac c2
\|\beta-\alpha^*\|_{\mathbb H^2}^2.
\]
Therefore, $\alpha^*$ is the unique maximiser in
$\mathbb H^2(\mathbb F^I[P^*])$, up to
$\Prob\otimes dt$-a.e.\ equality.
Moreover, since $P_t^*$ is $\mathcal F_1^0$-measurable and
 $   \E[V\mid\mathcal F_1^0]=\rho B_1^0$,
we obtain
\[    \E[
        \alpha_t^*
        \mid\mathcal F_1^0]
    =
    \frac{k^*(t)}{c}
    \left(
        \E[V\mid\mathcal F_1^0]-P_t^*
    \right) =
    \frac{k^*(t)}{c}
    \bigl(\rho B_1^0-P_t^*\bigr)
    =    \overline\alpha_t^*,
\qquad
\Prob\otimes dt\text{-a.e.}
\]
Thus the optimality, consistency, and rationality conditions in
Definition~\ref{def:MFG-equilibrium} hold on \([0,1)\). It remains to
verify admissibility. Since \(P^*\) is a conditional expectation, we have
\[
    \|P^*\|_{\mathbb H^2}^2
\leq
\rho^2\E[|B_1^0|^2]
<\infty.\]
The boundedness of \(k^*\), together with \(V,B^0_1\in L^2(\Prob)\), then
implies
\[
    \E \left[ \int_0^1
    \bigl(|\alpha^*_t|^2+|\overline\alpha^*_t|^2\bigr)dt \right]
    <\infty.
\]
The required measurability properties follow from
Proposition~\ref{prop:kernel-pricing-rule}\emph{(ii)} and from the above
definitions of \(P^*\), \(\alpha^*\), and \(\overline\alpha^*\).

\paragraph{Terminal extension and conclusion.}
By Proposition~\ref{prop:terminal-extension}, the limits
\[
    \widehat Z_1^{*,2}
    :=
    \lim_{t\uparrow1}\widehat Z_t^{*,2},
    \qquad
    \overline X_1^*
    :=
    \lim_{t\uparrow1}\overline X_t^*
\]
exist $\Prob$-a.s., with $ \widehat Z_1^{*,2}=B^0_1$. Moreover, \(\widehat Z_t^{*,2}\to B_1^0\) in \(L^2(\Prob)\).
In particular,
   $ P_t^*\to \rho B^0_1$
    $\Prob$-a.s. and in $L^2(\Prob)$.
With the definition of \(H^*\) at terminal time in
Theorem~\ref{thm:existence}, we have
 $H^*(1,\overline X^*)=\rho B^0_1$
   $\Prob$-a.s.
Moreover, since
\(P_1^*:=H^*(1,\overline X^*)=\rho B^0_1\) is
\(\mathcal F_1^{\overline X^*}\)-measurable, we have
\(P_1^*=\E[\rho B^0_1\mid\mathcal F_1^{\overline X^*}]\)
\(\Prob\)-a.s. Thus, price rationality also holds at \(t=1\).

Therefore \((H^*,\alpha^*,\overline\alpha^*)\) is an admissible
mean-field equilibrium, and all the assertions of
Theorem~\ref{thm:existence} follow. \qed

\subsection{Proof of Theorem~\ref{thm:eps_nash}}\label{sec:approximation}

Fix \(N\geq 2\). Recall from the proof of
Theorem~\ref{thm:existence} that, for \(t<1\),
    $P_t^*
    =\rho \widehat Z_t^{*,2}
    =\E [\rho B_1^0 \mid
        \mathcal F_t^{\overline X^*}]$.
Hence
\begin{equation}\label{eq:Pi-Z2-identification}
    \widehat Z_t^{*,2}
    =
    \E\left[
        B_1^0
        \mid
        \mathcal F_t^{\overline X^*}
    \right],
    \qquad t<1.
\end{equation}
Moreover, Proposition~\ref{prop:kernel-pricing-rule}(i) implies $\widehat Z_t^{*,2}
    =    \int_0^t K(t,s)d\overline X_s^*$, for $t<1$.
For the finite-population process, \eqref{eq:PN*} leads us
\begin{equation*}
    \widehat\Pi_t^{N,*}
    :=
    \frac{P_t^{N,*}}{\rho}
    =
    \int_0^t K(t,s)d\overline X_s^{N,*},
    \qquad t<1.
\end{equation*}
Thus, the same kernel is applied to the finite-population order flow
\(\overline X^{N,*}\). Notice, however, that no conditional-expectation
identification analogous to \eqref{eq:Pi-Z2-identification} is being
asserted for \(\widehat\Pi^{N,*}\).

Let
\begin{equation*}
    \widetilde G^N
    :=
    \frac1{\sqrt N}\sum_{j=1}^N G^j,
    \qquad
    \widetilde B_t^N
    :=
    \frac1{\sqrt N}\sum_{j=1}^N B_t^j.
\end{equation*}
Then \(\widetilde G^N\sim\mathcal N(0,1)\),
\(\widetilde B^N\) is a standard Brownian motion, and
\(\widetilde G^N\), \(\widetilde B^N\), and \(B^0\) are mutually
independent. In particular, \eqref{eq:Vbar-N} can be written as
\begin{equation}\label{eq:finite-fundamental}
    \overline V^N
    =
    \rho B_1^0
    +
    \sqrt{\frac{1-\rho^2}{N}}\widetilde G^N.
\end{equation}
We consider the mean-field equilibrium and the finite-population processes
on the original probability space, with the same common noise \(B^0\).
They satisfy, for \(t<1\),
\begin{align}
    \overline X_t^*
    &=
    x
    +
    \int_0^t
    \frac{k^*(s)}{c}
    \bigl(\rho B_1^0-P_s^*\bigr)ds
    +
    \sigma^0 B_t^0,
    &
    P_t^*
    &=
    H^*(t,\overline X^*),
    \notag
    \\
    \overline X_t^{N,*}
    &=
    x
    +
    \int_0^t
    \frac{k^*(s)}{c}
    \bigl(\overline V^N-P_s^{N,*}\bigr)ds
    +
    \sigma^0 B_t^0
    +
    \frac{\sigma}{\sqrt N}\widetilde B_t^N,
    &
    P_t^{N,*}
    &=
    H^*(t,\overline X^{N,*}),
    \label{eq:finite-candidate}
\end{align}
and the corresponding finite-population functionals are
\begin{equation}\label{eq:finite-functionals}
    H^{N,*}:=H^*,
    \qquad
    a^{N,i,*}(t,p,v)
    :=
    \frac{k^*(t)}{c}(v-p_t),
    \qquad i=1,\ldots,N.
\end{equation}
Their admissibility, together with the well-posedness of the
finite-population system on the full interval \([0,1]\), is
established in Proposition~\ref{prop:well-posedness-candidate}.

\subsubsection{Proof of \texorpdfstring{$\eps_N$-}{eps-N-}Nash approximation.}

For \(i\in\{1,\ldots,N\}\) and
\(b^i\in\mathcal D^{N,i}(H^{N,*},a^{N,*})\), set
\[
    \mathcal F_t^{N,i,*}
    :=
    \mathcal F_t^{N,i}[P^{N,*}],
    \qquad
    \mathcal F_t^{N,i,b^i}
    :=
    \mathcal F_t^{N,i}[P^{N,b^i}],
    \qquad
    \mathcal F_t^{I,i,*}
    :=
    \sigma(V^i)\vee\sigma(P_s^*:0\le s\le t).
\]
The corresponding filtrations are denoted by
\(\mathbb F^{N,i,*}\), \(\mathbb F^{N,i,b^i}\), and \(\mathbb F^{I,i,*}\).

To prove the \(\eps_N\)-Nash property, we compare the payoff from an
arbitrary deviation \(b^i\) with that generated by \(a^{N,i,*}\). We decompose this difference into terms that
separate the direct effect of the deviation from the effects induced
through the finite-population price and information structure. The
estimates below show that, after combining these terms, the gain from
any admissible deviation is bounded by a quantity of order
\(\mathcal O(N^{-1})\).

By Proposition~\ref{prop:well-posedness-candidate} and
Remark~\ref{rem:class-nonempty},
\(a^{N,i,*}\in\mathcal D^{N,i}(H^{N,*},a^{N,*})\). Hence, define the error as
\begin{equation}\label{eq:epsilon-N-closed-loop}
    \varepsilon_N
    :=
    \max_{1\le i\le N}\;
    \sup_{b^i\in\mathcal D^{N,i}(H^{N,*},a^{N,*})}
    \Bigl\{
        J^{N,i}\bigl(H^{N,*};b^i,a^{N,-i,*}\bigr)
        -
        J^{N,i}\bigl(H^{N,*},a^{N,*}\bigr)
    \Bigr\}.
\end{equation}
The inclusion \(a^{N,i,*}\in\mathcal D^{N,i}(H^{N,*},a^{N,*})\) implies
\(\varepsilon_N\ge0\). A priori, the supremum in
\eqref{eq:epsilon-N-closed-loop} is understood in the extended-real
sense. The estimates below show that, for all sufficiently large \(N\),
\(\varepsilon_N<\infty\) and
\(\varepsilon_N=\mathcal O(N^{-1})\).

Throughout, $b^i$ is a fixed deviation with
$\bigl(H^{N,*},(a^{N,-i,*},b^i)\bigr)\in\mathcal A^N$ and we set
\begin{equation*}
    \delta P^{N,b^i}:=P^{N,b^i}-P^{N,*},
    \qquad
    \delta\beta^{N,b^i}:=\beta^{N,b^i}-\alpha^{N,i,*},
    \qquad
    \delta\overline X^{N,b^i}:=\overline X^{N,b^i}-\overline X^{N,*}.
\end{equation*}

\paragraph{The impact of the deviation on the finite-\(N\) model.}

Every non-deviating insider \(j\neq i\) continues to use \(a^{N,j,*}\), evaluated at the deviated price
\(P^{N,b^i}\). Since \(a^{N,j,*}(t,p,v)=k^*(t)(v-p_t)/c\), the resulting change in
the trading rate is
\begin{equation}\label{eps:eq:nondeviating}
    \alpha_t^{N,j,b^i}-\alpha_t^{N,j,*}
    =
    -\frac{k^*(t)}{c}\delta P_t^{N,b^i},
    \qquad \Prob\otimes dt\text{-a.e.},
\end{equation}
This difference is the same for all \(j\ne i\), since the private-signal term cancels when subtracting the two trading rates. Consequently, Lemma~\ref{eps:lem:perturbation} shows that the
aggregate order-flow perturbation
\(\delta\overline X^{N,b^i}\) has absolutely continuous paths and,
for \(t<1\),
\begin{equation}\label{eps:eq:perturbation-pair}
\begin{aligned}
    \delta\overline X_t^{N,b^i}
    & =
    \int_0^t\left[\frac{\delta\beta_s^{N,b^i}}{N}
        -\frac{N-1}{N}\frac{k^*(s)}{c}\delta P_s^{N,b^i}\right]ds,\\
    \delta P_t^{N,b^i}
    & =
    \rho\int_0^t K(t,s)\left[\frac{\delta\beta_s^{N,b^i}}{N}
        -\frac{N-1}{N}\frac{k^*(s)}{c}\delta P_s^{N,b^i}\right]ds.
\end{aligned}\end{equation}
We next keep track of the exact quadratic effect of the price
perturbation. For every \(N\geq2\), let
\(
    \mathcal T_N:L^2([0,1])\to L^2([0,1])
\)
be the deterministic linear operator defined by
\begin{equation*}
    (\mathcal T_N f)_t
    :=
    \rho\int_0^t K(t,s)
    \left[
        \frac{f_s}{N}
        -\frac{N-1}{N}\frac{k^*(s)}{c}(\mathcal T_N f)_s
    \right]ds,
    \qquad t<1.
\end{equation*}
The corresponding Volterra equation of second kind has a unique solution. Hence,
by \eqref{eps:eq:perturbation-pair}, for almost every \(\omega\),
\begin{equation}\label{eps:eq:deltaP-operator}
    \delta P^{N,b^i}(\omega)
    =
    \mathcal T_N\bigl(\delta\beta^{N,b^i}(\omega)\bigr)
    \quad\text{in }L^2([0,1]).
\end{equation}
Set
\begin{equation*}
    \tau_N:= \sup_{\|f\|_{L^2}=1}\|\mathcal T_N f\|_{L^2},
    \qquad
    \kappa_N
    :=
    \inf_{\substack{f\in L^2([0,1])\\ \|f\|_{L^2}=1}}
    \left\{
        \frac c2
        +\int_0^1 f_t(\mathcal T_Nf)_tdt
    \right\}.
\end{equation*}
From the proof of Proposition~\ref{eps:prop:price-impact}, we have 
  $  \tau_N\leq\frac{C_P}{N}$ and
   $ \kappa_N
    \geq
    \frac c2-\tau_N
    \geq
    \frac c2-\frac{C_P}{N}$,
so that \(\kappa_N\to c/2\). We may therefore define
\begin{equation}\label{eps:eq:N0-coercivity}
    N_0
    :=
    \min\left\{
        n\geq2:
        \inf_{N\geq n}\kappa_N>0
    \right\},
    \qquad
    \kappa_*:=\inf_{N\geq N_0}\kappa_N>0.
\end{equation}
Thus \(N_0\) is determined by the actual coercivity of the
closed-loop price-impact operator, rather than by the rough
Gronwall constant alone.

We will also use the following consequence of
\eqref{eps:eq:perturbation-pair}, namely the causal reconstruction
property.
Lemma~\ref{eps:lem:causal-reconstruction} implies
\begin{equation}\label{eps:eq:causal-inclusion}
    \mathcal F_t^{N,i,*}\subseteq\mathcal F_t^{N,i,b^i},
    \qquad t\in[0,1].
\end{equation}
We set
\begin{equation*}
    U_t^{N,i,*}:=\E\bigl[\overline V^N\bigm|\mathcal F_t^{N,i,*}\bigr],
    \qquad
    U_t^{N,i,b^i}:=\E\bigl[\overline V^N\bigm|\mathcal F_t^{N,i,b^i}\bigr],
\end{equation*}
and define
\begin{equation*}
    \Theta_t^{N,i,b^i}:=U_t^{N,i,b^i}-U_t^{N,i,*}.
\end{equation*}
By \eqref{eps:eq:causal-inclusion}, $\Theta^{N,i,b^i}$ is an adapted c\`adl\`ag process in $\mathbb F^{N,i,b^i}$ and hence progressively measurable. Since $\overline V^N\in L^2(\Prob)$ and $P^{N,b^i}$ and $\beta^{N,b^i}$ are square-integrable, the Cauchy-Schwarz inequality implies $\E[\int_0^1|\beta_t^{N,b^i}(\overline V^N-P_t^{N,b^i})|dt]<\infty$. Therefore, the payoff of the deviation is also finite. 

Since $\beta^{N,b^i}$ and $P^{N,b^i}$ are
$\mathbb F^{N,i,b^i}$-adapted by admissibility, it follows from the tower property, for a.e.\ $t\in[0,1]$,
\begin{equation*}
    \E\left[
        \beta_t^{N,b^i}\left(\overline V^N-U_t^{N,i,b^i}\right)
    \right]=0 .
\end{equation*}
By adding and subtracting $U^{N,i,*}$ and $U^{N,i,b^i}$ inside the payoff with the deviated profile \eqref{eq:payoff_deviato} and using the orthogonality condition just above, we obtain the following representation:
\begin{equation*}
\begin{aligned}
    J^{N,i}\left(H^{N,*};b^i,a^{N,-i,*}\right)
    =
    \E\left[
        \int_0^1\beta_t^{N,b^i}\left(U_t^{N,i,*}-P_t^{N,b^i}\right)dt
        -\frac c2\int_0^1\left|\beta_t^{N,b^i}\right|^2dt
    \right]
    + \E \left[\int_0^1\beta_t^{N,b^i}\Theta_t^{N,i,b^i}dt\right] .
\end{aligned}
\end{equation*}

 \paragraph{Decomposition of the payoff.}
We now decompose the payoff under an arbitrary admissible deviation
\(b^i\in\mathcal D^{N,i}(H^{N,*},a^{N,*})\). Using the representation above,
\(P^{N,b^i}=P^{N,*}+\delta P^{N,b^i}\), and
Lemma~\ref{eps:lem:first-order-information}, we obtain
\begin{equation}\label{eps:eq:deviating-payoff-decomposition}
\begin{aligned}
J^{N,i}(H^{N,*};b^i,a^{N,-i,*})
&=
J_{\mathrm{fr}}^{N,i}(\beta^{N,b^i})
+R_N^i(b^i)
+ \E\left[
\int_0^1
\delta\beta_t^{N,b^i}\Theta_t^{N,i,b^i} dt
\right]
\\
&=
J_{\mathrm{fr}}^*(\beta^{N,b^i})
+R_N^i(b^i)
+\E\left[
\int_0^1
\beta_t^{N,b^i}\Gamma_t^{N,i}dt
\right]
+\E\left[
\int_0^1
\delta\beta_t^{N,b^i}\Theta_t^{N,i,b^i}dt
\right].
\end{aligned}
\end{equation}
Here, for every \(\gamma\in\mathbb H^2(\mathbb G^N)\),

$$
    J_{\mathrm{fr}}^{N,i}(\gamma)
    :=
    \E \left[
        \int_0^1
        \gamma_t\bigl(U_t^{N,i,*}-P_t^{N,*}\bigr)dt
        -\frac c2\int_0^1|\gamma_t|^2dt
    \right],
$$
and
\begin{equation}\label{eps:eq:remainder-definition}
R_N^i(b^i)
:=
-\E\left[
\int_0^1
\beta_t^{N,b^i}\delta P_t^{N,b^i}dt
\right].
\end{equation}
The first term in the first equality of
\eqref{eps:eq:deviating-payoff-decomposition} is the payoff obtained
by keeping $U^{N,i,*}$ and $P^{N,*}$ fixed while varying the
trading rate; accordingly, the subscript $\mathrm{fr}$ stands for
``frozen''. The second term accounts for the effect of the deviation
on the price, while the last one accounts for the change in the
insider's conditional estimate induced by the deviation.

Set
\begin{equation}\label{eps:eq:Gamma-definition}
\Gamma_t^{N,i}
:=
U_t^{N,i,*}-P_t^{N,*}
-k^*(t)\bigl(V^i-P_t^{N,*}\bigr)
=
U_t^{N,i,*}-P_t^{N,*}
-c \alpha_t^{N,i,*},
\end{equation}
where the second equality follows from the definition of
\(a^{N,i,*}\), and define
\begin{equation*}
J_{\mathrm{fr}}^*(\gamma)
:=
\E\left[
\int_0^1
\gamma_t k^*(t)\bigl(V^i-P_t^{N,*}\bigr) dt
-\frac c2\int_0^1|\gamma_t|^2 dt
\right].
\end{equation*}
Both \(J_{\mathrm{fr}}^{N,i}\) and \(J_{\mathrm{fr}}^*\) are finite on
\(\mathbb H^2(\mathbb G^N)\) by Cauchy-Schwarz and the square
integrability established above. By \eqref{eps:eq:Gamma-definition},
\begin{equation}\label{eps:eq:frozen-comparison}
J_{\mathrm{fr}}^{N,i}(\gamma)
=
J_{\mathrm{fr}}^*(\gamma)
+
\E\left[
\int_0^1\gamma_t\Gamma_t^{N,i}dt
\right].
\end{equation}
This identity does not require \(\gamma\) to be
\(\mathbb F^{N,i,*}\)-adapted and therefore holds for every
\(\gamma\in\mathbb H^2(\mathbb G^N)\).
Taking \(b^i=a^{N,i,*}\), we have
\(\beta^{N,b^i}=\alpha^{N,i,*}\),
\(\delta P^{N,b^i}=0\),
\(R_N^i(a^{N,i,*})=0\), and
\(\Theta^{N,i,a^{N,i,*}}=0\). Hence
\begin{equation}\label{eps:eq:candidate-payoff-frozen}
\begin{aligned}
J^{N,i}(H^{N,*},a^{N,*})
=
J_{\mathrm{fr}}^{N,i}(\alpha^{N,i,*})
=
J_{\mathrm{fr}}^*(\alpha^{N,i,*})
+
\E\left[
\int_0^1
\alpha_t^{N,i,*}\Gamma_t^{N,i}dt
\right].
\end{aligned}
\end{equation}

\paragraph{Conclusion.}
Set
  $  f:=\delta\beta^{N,b^i}$,
   $ x:=\|f\|_{\mathbb H^2}$,
and 
$    A    :=   \sup_{N\geq2}\max_{1\leq i\leq N}
    \|\alpha^{N,i,*}\|_{\mathbb H^2}
    <\infty$,
where finiteness follows from
\eqref{eq:uniform-strategy-bound}. Combining
Proposition~\ref{eps:prop:frozen-gap},
\eqref{eps:eq:remainder-definition},
Lemma~\ref{eps:lem:first-order-information}, and \eqref{eps:eq:deltaP-operator} with
\eqref{eps:eq:deviating-payoff-decomposition} and
\eqref{eps:eq:candidate-payoff-frozen} we have
\begin{equation*}
\begin{aligned}
J^{N,i}\left(H^{N,*};b^i,a^{N,-i,*}\right)
-J^{N,i}\left(H^{N,*},a^{N,*}\right)
& =-\frac c2\|f\|_{\mathbb H^2}^2
-\E\left[\int_0^1f_t(\mathcal T_Nf)_tdt\right]
+\E\left[\int_0^1f_t\Gamma_t^{N,i}dt\right]
\\
&\quad
+\E\left[\int_0^1f_t\Theta_t^{N,i,b^i}dt\right]
-\E\left[\int_0^1
    \alpha_t^{N,i,*}(\mathcal T_Nf)_tdt
\right].
\end{aligned}
\end{equation*}
For almost every \(\omega\), $f(\omega,\cdot)$ belongs to
\(L^2([0,1])\). Thus, by the definition of \(\kappa_N\),
$$
    \frac c2\|f(\omega,\cdot)\|_{L^2}^2
    +
    \int_0^1
        f_t(\omega)
        (\mathcal T_N f(\omega,\cdot))_t
    dt
    \geq
    \kappa_N
    \|f(\omega,\cdot)\|_{L^2}^2 .
$$
Taking expectations we get
$
    \frac c2\|f\|_{\mathbb H^2}^2
    + \E\left[ \int_0^1
            f_t(\mathcal T_N f)_tdt
    \right]
    \geq
    \kappa_N\|f\|_{\mathbb H^2}^2
    =    \kappa_N x^2
$.
Hence Lemmas~\ref{eps:lem:Gamma-bound} and
\ref{eps:lem:information-gain}, Cauchy-Schwarz, and the definition of
\(\tau_N\) imply
\begin{equation}\label{eps:eq:coercive-deviation-bound}
\begin{aligned}
J^{N,i}\left(H^{N,*};b^i,a^{N,-i,*}\right)
-J^{N,i}\left(H^{N,*},a^{N,*}\right)
\leq
-\kappa_Nx^2
+\left(
    \sqrt{\frac{C_\Gamma}{N-1}}
    +\sqrt{\frac{C_\Theta}{N}}
    +A\tau_N
\right)x.
\end{aligned}
\end{equation}
For \(N\geq N_0\), maximising the right-hand side over \(x\geq0\) we obtain
\begin{equation*}
    J^{N,i}\left(H^{N,*};b^i,a^{N,-i,*}\right)
    -J^{N,i}\left(H^{N,*},a^{N,*}\right)
    \leq
    \frac{1}{4\kappa_N}
    \left(
        \sqrt{\frac{C_\Gamma}{N-1}}
        +\sqrt{\frac{C_\Theta}{N}}
        +A\tau_N
    \right)^2.
\end{equation*}
Notice that the bound is uniform in \(i\) and in the admissible
deviations. Since
\(\tau_N\leq C_P/N\), \(\kappa_N\geq\kappa_*\) for
\(N\geq N_0\), and \((N-1)^{-1}\leq2/N\) for \(N\geq2\), we have
  $  0\leq\varepsilon_N
    \leq
    \frac{C_\varepsilon}{N}$,
    for $N\geq N_0$,
where one may take
\begin{equation*}
    C_\varepsilon
    :=
    \frac{1}{4\kappa_*}
    \left(
        \sqrt{2C_\Gamma}
        +\sqrt{C_\Theta}
        +AC_P
    \right)^2.
\end{equation*}
Therefore \(\varepsilon_N=\mathcal O(N^{-1})\).

\paragraph{The perfect correlation case.}
We finally consider the case \(\rho=1\). Then \(k^*\equiv1\), and since
\(V^i=B_1^0\), we have
\(U_t^{N,i,*}=U_t^{N,i,b^i}=B_1^0\). Hence
\(\Gamma^{N,i}=0\) and \(\Theta^{N,i,b^i}=0\). Thus
\eqref{eps:eq:coercive-deviation-bound} reduces, for \(N\geq N_0\),
to
\[
    J^{N,i}\left(H^{N,*};b^i,a^{N,-i,*}\right)
    -J^{N,i}\left(H^{N,*},a^{N,*}\right)
    \leq
    -\kappa_Nx^2+A\tau_Nx
    \leq
    \frac{A^2\tau_N^2}{4\kappa_N}.
\]
Using \(\tau_N\leq C_P/N\) and \(\kappa_N\geq\kappa_*\), we obtain
 $   0\leq\varepsilon_N
    \leq
    \frac{A^2C_P^2}{4\kappa_*N^2}$,
    for $N\geq N_0$.
Hence \(\varepsilon_N=\mathcal O(N^{-2})\).

\begin{remark}
\label{eps:rem:role-of-compatibility}
In the proof of Theorem~\ref{thm:eps_nash}, compatibility is used only
in Lemma~\ref{eps:lem:information-gain}, where it yields
$
    \|\Theta^{N,i,b^i}\|_{\mathbb H^2}^2
    =
    \mathcal O(N^{-1})$.
All the other estimates for
$$
    J^{N,i}\left(H^{N,*};b^i,a^{N,-i,*}\right)
    -
    J^{N,i}\left(H^{N,*},a^{N,*}\right)
$$
remain valid without compatibility. Without imposing compatibility,
\eqref{eps:eq:causal-inclusion} still holds, and the nesting of the
two filtrations implies, by joint Gaussianity of $(\overline V^N,V^i)$,
$$
    \left\|\Theta_t^{N,i,b^i}\right\|_{L^2}^2
    \le
    \Var\left(\overline V^N\mid V^i\right)
    =
    v^N(1-v^N),
    \qquad
    v^N
    :=
    \rho^2+\frac{1-\rho^2}{N}.
$$
For \(\rho\in(0,1)\), the bound above is only of order one as \(N\to\infty\), so without compatibility it does not imply that \(\|\Theta^{N,i,b^i}\|_{\mathbb H^2}\) vanishes. When \(\rho=1\), the upper bound is zero.
\end{remark}

\begin{remark}
\label{rem:N0-small-N}
The approximation error $\eps_N$ may be infinite for small $N$. Indeed,
the proof above applies to every \(N\) such that \(\kappa_N>0\). Hence one may take $N_0$ as in \eqref{eps:eq:N0-coercivity}, and for all $N\geq N_0$ one has $\eps_N < +\infty$. 
If instead \(\kappa_N<0\), then \(\varepsilon_N=+\infty\). Indeed, choose a deterministic \(f\in L^2([0,1])\) such that
\(\mathcal Q_N(f):=\frac c2\|f\|_{L^2}^2+\langle f,\mathcal T_Nf\rangle_{L^2}<0\).
Writing \(y=\mathcal T_Nf\) and \(h_f=f+(k^*/c)y\), the admissible deviations
\(b_\lambda^i(t,p,v)=(k^*(t)/c)(v-p_t)+\lambda h_f(t)\) satisfy
\(\delta\beta^{N,b_\lambda^i}=\lambda f\) and
\(\delta P^{N,b_\lambda^i}=\lambda y\), so that
$$
    J^{N,i}(H^{N,*};b_\lambda^i,a^{N,-i,*})
    -
    J^{N,i}(H^{N,*},a^{N,*})
    =
    \lambda L_f-\lambda^2\mathcal Q_N(f)
$$
for some finite \(L_f\). Since \(\mathcal Q_N(f)<0\), the right-hand side tends to \(+\infty\) as \(|\lambda|\to\infty\).

A numerical example shows that when \(\rho=0.7\), \(c=10^{-3}\), and \(\sigma^0=1\), one has \(\kappa_N<0\) for \(2\leq N\leq6\) and \(\kappa_N>0\) for \(N\geq7\). Thus one may take \(N_0=7\), while \(\varepsilon_N=+\infty\) for \(2\leq N\leq6\).
\end{remark}

\subsubsection{Proof of \texorpdfstring{\(\delta_N\)}{deltaN}-rationality condition.}
\label{delta_Nsec}

Fix \(t<1\). Recall that
$  \widehat Z_t^{*,2}
    =
    \E [        B_1^0
        \mid \mathcal F_t^{\overline X^*}],
$
and set
$$
    \Delta\overline X_t^N
    :=
    \overline X_t^{N,*}-\overline X_t^*,
    \qquad
    \Delta\widehat\Pi_t^N
    :=
    \widehat\Pi_t^{N,*}-\widehat Z_t^{*,2}.
$$
Let $u\in(t,1)$. Since $\overline X^{N,*}=\overline X^*+\Delta\overline X^N$, usual augmentation gives $\mathcal F_t^{\overline X^{N,*}}\subseteq\mathcal F_u^{\overline X^*}\vee\mathcal F_u^{\Delta\overline X^N}.$ 
By Proposition~\ref{prop:delta-system} and \eqref{eq:limiting-common-measurability}, $\sigma(B_1^0)\vee\mathcal F_u^{\overline X^*}$ is independent of $\mathcal F_u^{\Delta\overline X^N}$, hence
\[\E[B_1^0\mid\mathcal F_u^{\overline X^*}\vee\mathcal F_u^{\Delta\overline X^N}]=\E[B_1^0\mid\mathcal F_u^{\overline X^*}]=\widehat Z_u^{*,2}.\]
Conditioning further on $\mathcal F_t^{\overline X^{N,*}}$ gives
$\E[B_1^0\mid\mathcal F_t^{\overline X^{N,*}}]=\E[\widehat Z_u^{*,2}\mid\mathcal F_t^{\overline X^{N,*}}].$ Since $\widehat Z^{*,2}=P^*/\rho$ is continuous in $L^2$, letting $u\downarrow t$ and using $L^2$-contraction yields $\E[B_1^0\mid\mathcal F_t^{\overline X^{N,*}}]=\E[\widehat Z_t^{*,2}\mid\mathcal F_t^{\overline X^{N,*}}].$ 

Since \(P_t^{N,*}=H^*(t,\overline X^{N,*})\) and \(H^*\) is
non-anticipative, \(\widehat\Pi^{N,*}=P^{N,*}/\rho\) is
\(\mathbb F^{\overline X^{N,*}}\)-adapted. Therefore,
$$
    \widehat\Pi_t^{N,*}
    -
    \E\left[
        B_1^0
        \mid
        \mathcal F_t^{\overline X^{N,*}}
    \right]
    =
    \E\left[
        \Delta\widehat\Pi_t^N
        \mid
        \mathcal F_t^{\overline X^{N,*}}
    \right].
$$
Moreover,
$
    \overline V^N
    =
    \rho B_1^0
    +
    \sqrt{\frac{1-\rho^2}{N}}
    \widetilde G^N$,
$    P^{N,*}
    =
    \rho\widehat\Pi^{N,*}$.
It follows that
$$
\begin{aligned}
    P_t^{N,*}
    -
    \E\left[
        \overline V^N
        \mid
        \mathcal F_t^{\overline X^{N,*}}
    \right]
    &=
    \E\left[
        \rho\Delta\widehat\Pi_t^N
        -
        \sqrt{\frac{1-\rho^2}{N}}
        \widetilde G^N
        \mid
        \mathcal F_t^{\overline X^{N,*}}
    \right].
\end{aligned}
$$
Using the \(L^2\)-contraction property of conditional expectation, integrating over time, and applying Minkowski's inequality, we obtain
$$
\begin{aligned}
\left(
    \E\left[
        \int_0^1
        \left|
            P_t^{N,*}
            -
            \E\left[
                \overline V^N
                \mid
                \mathcal F_t^{\overline X^{N,*}}
            \right]
        \right|^2dt
    \right]
\right)^{1/2} \leq
\rho
\left(
    \E\left[
        \int_0^1
        |\Delta\widehat\Pi_t^N|^2dt
    \right]
\right)^{1/2}
+
\sqrt{\frac{1-\rho^2}{N}}
\left(
    \E\left[
        |\widetilde G^N|^2
    \right]
\right)^{1/2}.
\end{aligned}
$$
By Proposition~\ref{prop:price-difference},
$    \E [
        \int_0^1
        |\Delta\widehat\Pi_t^N|^2 dt]   \leq
    {C_\Delta}/{N}$.
Since \(\E[|\widetilde G^N|^2]=1\), the right-hand side is bounded by
$\delta_N:= (\rho\sqrt{C_\Delta}+\sqrt{1-\rho^2})/\sqrt N$.
Squaring we have the \(\delta_N\)-rationality condition in
Definition~\ref{def:equilibrium}. Since this condition is integrated
over time, the value at the single endpoint \(t=1\) is irrelevant.

\appendix

\section{Auxiliary results for the proof of Theorem~\ref{thm:existence}}
\label{app:existence}

For the reader's convenience, this appendix collects the filtering,
covariance, ODE, and kernel results used in
Subsection~\ref{subsec:proof-existence}. They are stated in the order in which
they are invoked there. Throughout this appendix, $\rho\in(0,1]$, $c>0$, and
$\sigma^0>0$. We write $\mathbb S_+^2$ for the cone of symmetric positive
semidefinite $2\times2$ real matrices.

\subsection{The parametric filtering system}
\label{app:parametric-filter}

Fix \(T<1\) and \(k\in C^0 ([0,T];\mathbb R)\). Let \(Z\), \(A\),
\(e_1,e_2\), \(C_k\), and \(Y^k\) be defined by
\eqref{eq:bridge-existence-proof}-\eqref{eq:Y-k-main-proof}. Set
\[
    Q:=e_1e_1^\top,
    \qquad
    R:=(\sigma^0)^2,
    \qquad
    S:=\sigma^0e_1.
\]

\begin{prop}[Filtering and filtration identity]
\label{prop:parametric-filter}
Let   $ \widehat Z^k_t
    =
    \bigl(
        \widehat Z^{k,1}_t,
        \widehat Z^{k,2}_t
    \bigr)^\top
    :=
    \E[Z_t\mid\mathcal F_t^{Y^k}]$.
Then the conditional covariance
\begin{equation*}
    \Sigma^k(t)
    :=
    \E\left[
        (Z_t-\widehat Z^k_t)(Z_t-\widehat Z^k_t)^\top
    \right]
\end{equation*}
is deterministic and is the unique solution in
\(C^1([0,T];\mathbb S_+^2)\) of
\begin{equation}\label{eq:Riccati-k-appendix}
    \dot\Sigma^k(t)
    =
    A(t)\Sigma^k(t)
    +\Sigma^k(t)A(t)^\top
    +Q
    -L^k(t)R L^k(t)^\top,\qquad
    \Sigma^k(0)
    =
    \begin{pmatrix}0&0\\0&1\end{pmatrix},
\end{equation}
where
\begin{equation}\label{eq:L-k-appendix}
    L^k(t)
    :=
    \bigl(\Sigma^k(t)C_k(t)+S\bigr)R^{-1}.
\end{equation}
Moreover,
\begin{equation}\label{eq:KB-filter-appendix}
    d\widehat Z^k_t
    =
    A(t)\widehat Z^k_tdt
    +L^k(t)
      \bigl(dY^k_t-C_k(t)^\top\widehat Z^k_tdt\bigr),
    \qquad
    \widehat Z^k_0=0,
\end{equation}
and
\begin{equation*}
    \E\left[
        (Z_t-\widehat Z^k_t)(Z_t-\widehat Z^k_t)^\top
        \mid\mathcal F_t^{Y^k}
    \right]
    =\Sigma^k(t)
    \quad\Prob\text{-a.s.}
\end{equation*}
Define
\begin{equation*}
    \overline X^k_t
    :=
    Y^k_t
    -\frac{\rho}{c}\int_0^t
      k(s)\widehat Z^{k,2}_sds, \qquad t\in [0,T].
\end{equation*}
Then, for every \(t\in[0,T]\),
\begin{equation*}
    \mathcal F_t^{\overline X^k}
    =
    \mathcal F_t^{Y^k},
    \qquad
    \widehat Z^k_t
    =
    \E[Z_t\mid\mathcal F_t^{\overline X^k}]  \quad\Prob\text{-a.s.}
\end{equation*}
In particular, one has
\begin{equation*}
    P^k_t :=\rho\widehat Z^{k,2}_t
    =
    \E[
        \rho B^0_1
        \mid
        \mathcal F_t^{\overline X^k}
    ]  \quad\Prob\text{-a.s.}
\end{equation*}
The processes $\widehat Z^k$, $\overline X^k$, and $P^k$ are
$\mathcal F^0_1$-measurable at every time $t\in [0,T]$.
\end{prop}

\begin{proof}
On \([0,T]\), the coefficients \(A\) and \(C_k\) are deterministic and
bounded. The pair \((Z,Y^k)\) is therefore a linear Gaussian system. Its signal
and observation noises are driven by the same Brownian motion, with covariance
matrices \(Q,R,S\) as above. Since \(R>0\), the Kalman-Bucy theorem for correlated signal and observation noise, see
\cite[Ch.~10, \S10.3, Thm.~10.3]{LiptserShiryaev2001}, we get 
\eqref{eq:Riccati-k-appendix}, \eqref{eq:L-k-appendix},
\eqref{eq:KB-filter-appendix}. Moreover, the conditional Gaussianity and the conditional covariance identity follow from the Gaussian structure of the system;
see also \cite[Ch.~9, Theorem~9.4 and Lemma~9.5]{Xiong}.
The continuity of \(\Sigma^k\) and \eqref{eq:L-k-appendix} imply that
\(L^k\) is continuous and bounded on \([0,T]\).

By the definition of $\overline X^k$, we have
\(\mathcal F_t^{\overline X^k}\subseteq\mathcal F_t^{Y^k}\). Substituting
\[
    dY^k_t
    =
    d\overline X^k_t
    +\frac{\rho}{c}k(t) \widehat Z^{k,2}_t dt
\]
into \eqref{eq:KB-filter-appendix} yields
\begin{equation}\label{eq:filter-driven-X-appendix}
    d\widehat Z^k_t
    =
    M^k(t)\widehat Z^k_tdt
    +L^k(t)d\overline X^k_t,
\end{equation}
where
\begin{equation}\label{eq:M-k-appendix}
    M^k(t)
    :=
    A(t)
    +L^k(t)
      \left(
        \frac{\rho}{c}k(t)e_2^\top-C_k(t)^\top
      \right).
\end{equation}
Let \(\Phi^k\) be the fundamental matrix solving
\(
    \dot\Phi^k=M^k\Phi^k,
    \ \Phi^k(0)=I_2.
\)
Standard linear ODE theory implies that \(\Phi^k(t)\) is invertible for all
\(t\in[0,T]\). The variation-of-constants formula applied to \eqref{eq:filter-driven-X-appendix} leads to 
\begin{equation}\label{eq:filter-variation-constants-appendix}
    \widehat Z^k_t
    =
    \Phi^k(t)
    \int_0^t
    \Phi^k(s)^{-1}L^k(s)d\overline X^k_s.
\end{equation}
Since the integrand is deterministic and continuous, the stochastic integral is measurable with respect to the completed order-flow history by approximation with deterministic step functions; see \cite[Ch.~II, \S5, Theorem~21]{Protter2005}.
Hence \(\widehat Z^k\) has a continuous \(\mathbb F^{\overline X^k}\)-adapted version. From
\[
    Y^k_t
    =
    \overline X^k_t
    +\frac{\rho}{c}\int_0^t
      k(s) \widehat Z^{k,2}_s ds
\]
we then obtain
\(\mathcal F_t^{Y^k}\subseteq\mathcal F_t^{\overline X^k}\), proving the filtration identity. The rationality identity follows by taking
the second component of $Z$.
Finally, all the processes in the construction are measurable functions of the
path of \(B^0\) and of \(B^0_1\), so they are \(\mathcal F^0_1\)-measurable.
\end{proof}

\subsection{Conditional Gaussian update}
\label{app:conditional-update}

\begin{prop}[Conditional update with the private signal]
\label{prop:conditional-update}
Let
$    q^k(t):=\Sigma^k_{22}(t)$,
   $ P^k_t:=\rho\widehat Z^{k,2}_t$.
Then, for every $t\in[0,T]$,
\begin{equation}\label{eq:conditional-update-appendix}
    \E[
        \rho B^0_1
        \mid
        \mathcal F_t^I[P^k]
    ]
    =
    P^k_t
    +
    \frac{\rho^2q^k(t)}
         {\rho^2q^k(t)+1-\rho^2}
    \bigl(V-P^k_t\bigr).
\end{equation}
\end{prop}
\begin{proof}
By Proposition~\ref{prop:parametric-filter}, conditionally on
\(\mathcal F_t^{\overline X^k}\), the variable \(B^0_1\) is Gaussian with
mean $\widehat Z^{k,2}_t$ and variance \(q^k(t)\). Moreover, we recall that
$    V=\rho B^0_1+\sqrt{1-\rho^2}G^1$,
and \(G^1\) is centred and independent of
\(\sigma(B^0_1)\vee\mathcal F_t^{\overline X^k}\). Therefore,
conditionally on \(\mathcal F_t^{\overline X^k}\), the vector
\((\rho B^0_1,V)^\top\) is Gaussian with conditional mean
$(P^k_t, P^k_t)^\top$
and conditional covariance
\[
    \begin{pmatrix}
        \rho^2q^k(t)&\rho^2q^k(t)\\
        \rho^2q^k(t)&\rho^2q^k(t)+1-\rho^2
    \end{pmatrix}.
\]
By the Normal Correlation Theorem
\cite[Ch.~13, Thm.~13.1]{LiptserShiryaev2001_2}, we obtain
\begin{equation}\label{eq:update-given-X-appendix}
    \E[\rho B^0_1\mid V,\mathcal F_t^{\overline X^k}]
    =
    P^k_t
    +
    \frac{\rho^2q^k(t)}{\rho^2q^k(t)+1-\rho^2}
    (V-P^k_t).
\end{equation}
Observe that the denominator is strictly positive by
Proposition~\ref{prop:covariance-reduction}; this also covers the case $\rho=1$. 
Denote the right-hand side of\eqref{eq:update-given-X-appendix} at time \(s\)
by \(R_s\). For \(t<u\leq T\), we have
\(\mathcal F_t^I[P^k]\subseteq
\sigma(V)\vee\mathcal F_u^{\overline X^k}\).
Conditioning \eqref{eq:update-given-X-appendix}
at time \(u\) on \(\mathcal F_t^I[P^k]\) gives
\(\E[\rho B_1^0\mid\mathcal F_t^I[P^k]]
=\E[R_u\mid\mathcal F_t^I[P^k]]\).
By Proposition~\ref{prop:parametric-filter},
\(\|P_u^k-P_t^k\|_2^2
=\rho^2(q^k(t)-q^k(u))\).
Thus \(R_u\to R_t\) in \(L^2\) as
\(u\downarrow t\).
Since \(R_t\) is \(\sigma(V,P_t^k)\)-measurable,
this proves \eqref{eq:conditional-update-appendix}.
At \(t=T\) the same conclusion follows directly
by conditioning on the completed terminal history.
\end{proof}

\subsection{The covariance equation}
\label{app:covariance-reduction}

\begin{prop}[Rank-one covariance reduction]
\label{prop:covariance-reduction}
Write
\[
    \Sigma^k(t)
    =
    \begin{pmatrix}
        a^k(t)&b^k(t)\\
        b^k(t)&q^k(t)
    \end{pmatrix}.
\]
Then
\begin{equation}\label{eq:det-Sigma-zero-appendix}
    \det\Sigma^k(t)=0,
    \qquad t\in[0,T].
\end{equation}
On every interval on which \(q^k>0\), define
$    r^k(t):=\frac{b^k(t)}{q^k(t)}$.
Then
\begin{equation}\label{eq:Sigma-rank-one-appendix}
    \Sigma^k(t)
    =
    q^k(t)
    \begin{pmatrix}
        r^k(t)^2&r^k(t)\\
        r^k(t)&1
    \end{pmatrix},
\end{equation}
and
\begin{equation}\label{eq:q-r-parametric-appendix}
\begin{aligned}
    \dot r^k(t)
    &=-\frac{\rho}{c\sigma^0}k(t),
    &r^k(0)&=0,\\
    \dot q^k(t)
    &=-q^k(t)^2
      \left(
        \frac{1-r^k(t)}{1-t}
        +\frac{\rho}{c\sigma^0}k(t)
      \right)^2,
    &q^k(0)&=1.
\end{aligned}
\end{equation}
In particular,  $q^k(t)>0$, $t\in[0,T]$.
\end{prop}

\begin{proof}
To ease the notation, suppress the superscript \(k\) and set
\[
    \ell(t):=\frac1{1-t},
    \qquad
    c_1(t):=-\sigma^0\ell(t),
    \qquad
    c_2(t):=\frac{\rho}{c}k(t)+\sigma^0\ell(t).
\]
Thus \(C_k=(c_1,c_2)^\top\). Let  $v:=\Sigma C_k+\sigma^0e_1
      = (v_1, v_2)^\top$.
The componentwise form of \eqref{eq:Riccati-k-appendix} is
\begin{equation}\label{eq:Riccati-components-appendix}
\begin{aligned}
    \dot a
    &=-2\ell a+2\ell b+1-\frac{v_1^2}{(\sigma^0)^2},\\
    \dot b
    &=-\ell b+\ell q-\frac{v_1v_2}{(\sigma^0)^2},\\
    \dot q
    &=-\frac{v_2^2}{(\sigma^0)^2},
\end{aligned}
\end{equation}
with \(a(0)=b(0)=0\) and \(q(0)=1\).
Set \(D:=  \det\Sigma (t) = aq-b^2\). Using \eqref{eq:Riccati-components-appendix},
\begin{equation}\label{eq:det-ODE-appendix}
    \dot D(t)
    =
    -\frac{D(t)}{(\sigma^0)^2}
    C_k(t)^\top\Sigma(t)C_k(t).
\end{equation}
To verify this identity, note first that differentiating $D$ leads to
\[
    \dot D
     =-2\ell D+q
    -\frac{qv_1^2-2bv_1v_2+av_2^2}{(\sigma^0)^2}
     = -2\ell D+q - \frac{
        v^\top\operatorname{adj}(\Sigma)v
    }{(\sigma^0)^2},\]
where $\operatorname{adj}(\Sigma)$ denotes the adjugate matrix of
$\Sigma$. Moreover, we have
\[
\begin{aligned}
    v^\top\operatorname{adj}(\Sigma)v
    &=DC_k^\top\Sigma C_k
      +2D(\sigma^0e_1)^\top C_k
      +(\sigma^0e_1)^\top\operatorname{adj}(\Sigma)(\sigma^0e_1),\\
    (\sigma^0e_1)^\top C_k
    &=-(\sigma^0)^2\ell,
    \qquad
    (\sigma^0e_1)^\top\operatorname{adj}(\Sigma)(\sigma^0e_1)
    =(\sigma^0)^2q.
\end{aligned}
\]
Substituting these identities into the previous expression for \(\dot D\), the equation \eqref{eq:det-ODE-appendix} follows.
Because \(D(0)=0\), uniqueness for the scalar linear equation \eqref{eq:det-ODE-appendix} implies \(D\equiv0\), proving
\eqref{eq:det-Sigma-zero-appendix}. Since \(\det(\Sigma)=aq-b^2=0\), whenever \(q>0\) we may set
\(r:=b/q\). Then \(b=qr\) and \(a=b^2/q=qr^2\), so
\eqref{eq:Sigma-rank-one-appendix} holds wherever \(q>0\).

Using \(a=q r^2\) and \(b=q r\), one obtains   $ v_1=rv_2+\sigma^0$,
$    \frac{v_2}{q}
    =
    \frac{\rho}{c}k+\sigma^0\ell(1-r)$.
Consequently,
\[
\begin{aligned}
    \dot r
    &=\frac{\dot b-r\dot q}{q}
      =\ell(1-r)
       -\frac{v_2(v_1-rv_2)}{q(\sigma^0)^2}
      =-\frac{\rho}{c\sigma^0}k,\\
    \dot q
    &=-\frac{q^2}{(\sigma^0)^2}
      \left(
        \frac{\rho}{c}k+\frac{\sigma^0(1-r)}{1-t}
      \right)^2.
\end{aligned}
\]
This is \eqref{eq:q-r-parametric-appendix}. Finally, we prove that $q$ remains strictly positive on $[0,T]$.
Set
$    h(t)
    :=
    \frac{1-r (t)}{1-t}
    +
    \frac{\rho}{c\sigma^0}k(t)$.
Suppose, by contradiction, that \(q\) vanishes somewhere on
\([0,T]\), and set
$    \tau
    :=
    \inf\{t\in[0,T]:q(t)=0\}$.
Since \(q(0)=1\) and \(q\) is continuous, one has
\(\tau\in(0,T]\) and \(q(t)>0\) for every \(t<\tau\).
On $[0,\tau)$,
$ \dot q (t)
    =
    -\bigl(q (t)\bigr)^2
    \bigl(h (t)\bigr)^2$,
and therefore
$    \frac{d}{dt}\frac{1}{q (t)}
    =
    \bigl(h (t)\bigr)^2$.
It follows that
\[
    q (t)
    =
    \frac{1}{
        1+\int_0^t
        \bigl(h (s)\bigr)^2ds
    },
    \qquad t<\tau.
\]
Moreover, from the first equation in
\eqref{eq:q-r-parametric-appendix} we get
$    r (t)
    =
    -\frac{\rho}{c\sigma^0}
    \int_0^t k(s)ds$,
    $t<\tau$.
Since $k$ is continuous and $T<1$, the function $h$ is bounded on
$[0,\tau)$. Hence
\[
    \lim_{t\uparrow\tau}q (t)
    =
    \frac{1}{
        1+\int_0^\tau
        \bigl(h (s)\bigr)^2ds
    }
    >0,
\]
which contradicts the continuity of $q$ and the definition of
$\tau$. Thus $q (t)>0$ for every $t\in[0,T]$. Consequently, the representation
\eqref{eq:Sigma-rank-one-appendix} holds on the whole interval
\([0,T]\).
\end{proof}

\subsection{The ODE system}
\label{app:ODE-system}

\begin{prop}[Existence and uniqueness for the ODE system]
\label{prop:ODE-existence}
The system
\begin{equation}\label{eq:q-r-equilibrium-appendix}
\begin{aligned}
    \dot r(t)
    &=-\frac{1}{c\sigma^0}
      \frac{\rho^3q(t)}{\rho^2q(t)+1-\rho^2},
    &r(0)&=0,\\
    \dot q(t)
    &=-q(t)^2
      \left(
        \frac{1-r(t)}{1-t}-\dot r(t)
      \right)^2,
    &q(0)&=1
\end{aligned}
\end{equation}
has a unique solution \((q,r)\in C^1([0,1);\mathbb R^2)\). Moreover,
\begin{enumerate}[label=(\roman*),leftmargin=*]
    \item \(q(t)\in(0,1]\) for every \(t<1\), and \(q\) is strictly
    decreasing;
    \item \(q(t)\le1-t\) for every \(t<1\), hence
    \(\lim_{t\uparrow1}q(t)=0\);
    \item \(r(0)=0\), \(r(t)<0\) for \(t>0\), and
$        -\frac{\rho^3}{c\sigma^0}
        \le r(t)\le0$, $t<1$.
\end{enumerate}
\end{prop}

\begin{proof}
Set
\[
    D_\rho
    :=
    \left(
        -\frac{1-\rho^2}{\rho^2},
        \infty
    \right),
    \qquad
    \kappa(q)
    :=
    \frac{\rho^2q}{\rho^2q+1-\rho^2},
    \quad q\in D_\rho.
\]
Since \(\kappa\) is smooth on \(D_\rho\) and
\(t\mapsto(1-t)^{-1}\) is smooth on \([0,1)\), the vector field
associated with
\[
    \dot r
    =
    -\frac{\rho}{c\sigma^0}\kappa(q),
    \qquad
    \dot q
    =
    -q^2
    \left(
        \frac{1-r}{1-t}
        +
        \frac{\rho}{c\sigma^0}\kappa(q)
    \right)^2
\]
is continuous in \(t<1\) and locally Lipschitz in \((q,r)\) on
\(D_\rho\times\mathbb R\). By the Picard-Lindelöf theorem, there
exist \(\tau\in(0,1]\) and a unique maximal solution
$    (q,r)
    \in
    C^1\left(
        [0,\tau);
        D_\rho\times\mathbb R
    \right)$ such that
$    (q(0),r(0))=(1,0)$.
Define
\[
    h(t)
    :=
    \frac{1-r(t)}{1-t}
    +
    \frac{\rho}{c\sigma^0}\kappa(q(t)).
\]
We first show that \(q>0\) on \([0,\tau)\). Since \(q(0)=1\), this
holds on a nontrivial initial interval. On every interval on which
\(q>0\),  one has $\frac{d}{dt}\frac1{q(t)}
    =    h(t)^2$,
and hence   $ q(t)
    =
    \frac{1}{
        1+\int_0^t h(s)^2ds
    }$.
Suppose that \(q\) first reaches zero at some \(t_0<\tau\). On
\([0,t_0)\), the previous identity gives \(0<q\leq1\), and therefore
\(0<\kappa(q)\leq\rho^2\). It follows that
$    -\frac{\rho^3}{c\sigma^0}
    \leq
    \dot r(t)
    <0$,
so \(r\) is bounded on \([0,t_0)\). Since \(t_0<1\), the function
\(h\) is also bounded on this interval. Arguing as in the proof of
Proposition~\ref{prop:covariance-reduction}, we obtain
\[
    \lim_{t\uparrow t_0}q(t)
    =
    \frac{1}{
        1+\int_0^{t_0}h(s)^2ds
    }
    >0,
\]
contradicting the definition of \(t_0\). Thus \(q(t)>0\) for every
\(t<\tau\).
Consequently, for \(t<\tau\), we have
$  0<q(t)\leq1$ and 
    $   -\frac{\rho^3}{c\sigma^0}t
    \leq
    r(t)
    \leq0$.
In particular, \(h(t)>0\), so \(q\) is strictly decreasing.

We now prove that \(\tau=1\). Suppose, by contradiction, that
\(\tau<1\). The previous bounds on \(q\) and \(r\), together with
\(\tau<1\), imply that \(h\) is bounded on \([0,\tau)\). Therefore,
\[
    q(t)
    =
    \frac{1}{
        1+\int_0^t h(s)^2ds
    }
    \geq
    \frac{1}{
        1+\tau\|h\|_{L^\infty(0,\tau)}^2
    }
    >0,
    \qquad t<\tau.
\]
Hence \(q\) is bounded away from zero, while both \(q\) and \(r\) are
bounded on \([0,\tau)\). Since \(q\) and \(r\) are monotone, they admit
finite limits as \(t\uparrow\tau\), and the limiting point belongs to
\(D_\rho\times\mathbb R\). Applying the Picard-Lindelöf theorem with initial condition
\((q_\tau,r_\tau)\) at time \(\tau\) extends the solution beyond
\(\tau\), contradicting maximality. Therefore \(\tau=1\). The previous estimates also prove \emph{(i)} and \emph{(iii)}.

Finally, since \(r\leq0\) and \(\kappa(q)\geq0\), we have
 $   h(t)\geq\frac1{1-t}$.
It follows that
$    \frac{d}{dt}\frac1{q(t)}
    =
    h(t)^2
    \geq
    \frac1{(1-t)^2}$.
Integrating from \(0\) to \(t\) leads us to 
$    \frac1{q(t)}
    \geq
    \frac1{1-t}$. Thus \(q(t)\leq1-t\) and
\(\lim_{t\uparrow1}q(t)=0\).
This proves \emph{(ii)} as well and completes the proof.
\end{proof}

\subsection{Kernel representation and pricing-rule regularity}
\label{app:kernel-pricing-rule}

Let $(q,r)$ be the solution of
Proposition~\ref{prop:ODE-existence}, and let $k^*$ be defined by
\eqref{eq:k-star}.
For each $T<1$, let $\Sigma$, $L$, $\widehat Z$, and
$\overline X$ denote the objects of
Proposition~\ref{prop:parametric-filter} corresponding to
$k=k^*$ on $[0,T]$. By uniqueness, these objects are consistent as
$T$ varies, and we use the same notation on $[0,1)$. Write
$    \widehat Z
    =
    \bigl(\widehat Z^1,\widehat Z^2\bigr)^\top$,
   $ L=(L_1,L_2)^\top$, and let \(\Delta\) be defined by \eqref{eq:Delta-main}.
For $T<1$, set $ \mathcal T_T
    :=    \{(t,s):0\leq s\leq t\leq T\}$.
\begin{prop}[Kernel representation and pricing rule]
\label{prop:kernel-pricing-rule}
For \(0\leq s\leq t<1\), let
\begin{equation}\label{eq:K-kernel-appendix}
\begin{aligned}
    K(t,s)
    &:=
    \frac{\sqrt{-\dot q(s)}}{\sigma^0}
    +
    \frac{
        1+(r(s)-1)\sqrt{-\dot q(s)}
    }{
        \sigma^0\Delta(s)
    }
    \int_s^t
    \frac{\sqrt{-\dot q(u)}}{1-u}
    \Delta(u)du.
\end{aligned}
\end{equation}
Then the following properties hold.
\begin{enumerate}[label=\textup{\emph{(\roman*)}}]
\item For every \(t<1\),
    \begin{equation}\label{eq:Z2-kernel-appendix}
        \widehat Z_t^2
        =
        \int_0^t K(t,s)d\overline X_s.
    \end{equation}
    The function \(s\mapsto K(t,s)\) belongs to \(C^1([0,t])\), and
    \(\partial_sK\) is continuous on \(\mathcal T_T\) for every \(T<1\). Moreover, the kernel \(K\) admits a unique continuous extension, still denoted by
    \(K\), to
    \[
        \overline{\mathcal T}
        :=
        \{(t,s)\in[0,1]^2:0\leq s\leq t\leq1\},
        \qquad
        K(1,1)
        =
        \frac{1}{\sigma^0(1-r_1)},
        \quad
        r_1:=\lim_{t\uparrow1}r(t).
    \]
    In particular, \(K\) is bounded on \(\overline{\mathcal T}\).
    \item The formula
    \begin{equation}\label{eq:pathwise-H-appendix}
    \begin{aligned}
        H^*(t,\gamma)
        &:=
        \rho\left(
            K(t,t)\gamma_t
            -K(t,0)\gamma_0
            -\int_0^t
            \partial_sK(t,s)\gamma_sds
        \right),
        \qquad t<1,
    \end{aligned}
    \end{equation}
    defines a measurable non-anticipative map on
       $ [0,1)\times C^0 ([0,1];\mathbb R)$.
    For every \(T<1\), its restriction to
       $ [0,T]\times C^0 ([0,1];\mathbb R)$
    is continuous, where the path space is endowed with the uniform
    norm. In particular, \(t\mapsto H^*(t,\gamma)\) is continuous on
    \([0,1)\) for every \(\gamma\in C^0([0,1];\mathbb R)\).

    \item If \(X\) is a continuous semimartingale, then
    \begin{equation}\label{eq:H-stochastic-integral-appendix}
        H^*(t,X)
        =
        \rho\int_0^tK(t,s)dX_s,
        \qquad t<1.
    \end{equation}

    \item For \(\gamma\in C^0([0,1];\mathbb R)\), set
    \begin{equation}\label{eq:H-terminal-definition-appendix}
        H^*(1,\gamma)
        :=
        \begin{cases}
            \displaystyle
            \lim_{t\uparrow1}H^*(t,\gamma),
            &\text{if the finite limit exists},\\[2mm]
            0,
            &\text{otherwise}.
        \end{cases}
    \end{equation}
    Then
$        H^*:
        [0,1]\times C^0 ([0,1];\mathbb R)
        \rightarrow\mathbb R$
    is a measurable non-anticipative pricing rule.
\end{enumerate}
\end{prop}

\begin{proof}
By Proposition~\ref{prop:covariance-reduction},
\[
    \Sigma(t)
    =
    q(t)
    \begin{pmatrix}
        r(t)^2&r(t)\\
        r(t)&1
    \end{pmatrix}.
\]
The gain \(L=(L_1,L_2)^\top\) defined in
\eqref{eq:L-k-appendix} therefore satisfies
\begin{equation}\label{eq:L-components-kernel-proof}
    L_1(t)
    =
    \frac1{\sigma^0}+r(t)L_2(t),
    \qquad
    L_2(t)
    =
    \frac{q(t)}{(\sigma^0)^2}
    \left(
        \frac{\rho}{c}k^*(t)
        +
        \frac{\sigma^0(1-r(t))}{1-t}
    \right)
    =
    \frac{\sqrt{-\dot q(t)}}{\sigma^0}.
\end{equation}
Consequently, the coefficient matrix \(M\) in
\eqref{eq:M-k-appendix} is
\[
    M(t)
    =
    \begin{pmatrix}
        r(t)\beta(t)&-r(t)\beta(t)\\
        \beta(t)&-\beta(t)
    \end{pmatrix},
    \qquad
    \beta(t):=\frac{\sqrt{-\dot q(t)}}{1-t}.
\]
To construct an explicit fundamental matrix solution of the linear
system \(\dot z(t)=M(t)z(t)\), set
\(
    \eta(t):=\int_0^t\beta(u)\Delta(u)du
\).
A direct calculation using
\eqref{eq:q-r-equilibrium-appendix} shows that
\(
    \dot\Delta/\Delta=-(1-r)\beta
\)
and
\(
    \dot\eta=\beta\Delta
\).
It follows that
\[
    \Phi(t)
    :=
    \begin{pmatrix}
        \Delta(t)+\eta(t)
        &
        1-\Delta(t)-\eta(t)\\
        \eta(t)
        &
        1-\eta(t)
    \end{pmatrix}
\]
satisfies
\(
    \dot\Phi(t)=M(t)\Phi(t)
\)
and
\(
    \Phi(0)=I_2
\).
Moreover,
\(
    \det\Phi(t)=\Delta(t)>0
\),
so \(\Phi(t)\) is invertible for every \(t<1\).
By \eqref{eq:filter-variation-constants-appendix},
\[
    \widehat Z^2_t
    =
    e_2^\top\Phi(t)
    \int_0^t
    \Phi(s)^{-1}L(s)d\overline X_s.
\]
From a direct computation we have
\[
    \Phi(s)^{-1}L(s)
    =
    \begin{pmatrix}
        \displaystyle
        L_2(s)
        +(1-\eta(s))
        \frac{L_1(s)-L_2(s)}{\Delta(s)}
        \\[3mm]
        \displaystyle
        L_2(s)
        -\eta(s)
        \frac{L_1(s)-L_2(s)}{\Delta(s)}
    \end{pmatrix},
\]
and hence
\begin{equation}\label{eq:K-gain-form-appendix}
    K(t,s)
    =
    L_2(s)
    +
    \bigl(\eta(t)-\eta(s)\bigr)
    \frac{L_1(s)-L_2(s)}{\Delta(s)}.
\end{equation}
Since
\(
    \eta(t)-\eta(s)
    =
    \int_s^t
    \frac{\sqrt{-\dot q(u)}}{1-u}\Delta(u)du
\),
substitution of \eqref{eq:L-components-kernel-proof} into \eqref{eq:K-gain-form-appendix} leads to \eqref{eq:K-kernel-appendix}, and therefore \eqref{eq:Z2-kernel-appendix}.

Fix \(T<1\). By Proposition~\ref{prop:ODE-existence}, the solution
\((q,r)\) is defined on \([0,1)\), with \(q>0\) and \(\dot q<0\).
Its graph over \([0,T]\) is contained in the domain on which the
vector field in \eqref{eq:q-r-equilibrium-appendix} is smooth.
The regularity theorem for ODEs
\cite[Theorem~2.10]{Teschl2012} therefore yields
$    q,r\in C^\infty([0,T])$. Since \(-\dot q>0\) on \([0,T]\), the
function \(t\mapsto\sqrt{-\dot q(t)}\) is also smooth there.
Furthermore, the equation
\[
    \frac{\dot\Delta(t)}{\Delta(t)}
    =
    -(1-r(t))
    \frac{\sqrt{-\dot q(t)}}{1-t},
    \qquad
    \Delta(0)=1,
\]
shows that \(\Delta\) is smooth and strictly positive on \([0,T]\).
In particular, \(1/\Delta\) is smooth on that interval.
Write
\[
    K(t,s)
    =
    A(s)+B(s)\int_s^tG(u)du,
\]
where
\[
    A(s):=\frac{\sqrt{-\dot q(s)}}{\sigma^0},
    \qquad
    B(s):=
    \frac{1+(r(s)-1)\sqrt{-\dot q(s)}}
         {\sigma^0\Delta(s)},
    \qquad
    G(s):=
    \frac{\sqrt{-\dot q(s)}}{1-s}\Delta(s).
\]
Then \(A,B,G\in C^1([0,T])\), and by differentiation with respect to
\(s\) we have 
\[
    \partial_sK(t,s)
    =
    A'(s)
    +
    B'(s)\int_s^tG(u)du
    -
    B(s)G(s).
\]
Hence \(K\) and \(\partial_sK\) are continuous on
\(\mathcal T_T\), and \(s\mapsto K(t,s)\) belongs to
\(C^1([0,t])\) for every \(t\leq T\). 
This proves the local regularity properties in \emph{(i)}.

We now extend \(K\) to \(\overline{\mathcal T}\). By
Proposition~\ref{prop:ODE-existence}, \(r\) is non-increasing and
bounded, so \(r_1:=\lim_{t\uparrow1}r(t)\) exists and is finite.
Moreover, the first equation in
\eqref{eq:q-r-equilibrium-appendix} shows that \(\dot r\) is bounded;
hence \((1-t)\dot r(t)\to0\) as \(t\uparrow1\).
Set \(y(t):=(1-t)/q(t)\) and
\(g(t):=1-r(t)-(1-t)\dot r(t)\). The second equation in \eqref{eq:q-r-equilibrium-appendix} implies \((1-t)\dot y(t)=g(t)^2-y(t)\). With
\(\tau:=-\log(1-t)\),
\(Y(\tau):=y(1-e^{-\tau})\), and
\(G(\tau):=g(1-e^{-\tau})\), this becomes
\(Y'+Y=G^2\), while \(G(\tau)\to1-r_1\) as
\(\tau\to\infty\). The variation-of-constants formula reads
\[
    Y(\tau)
    =
    e^{-\tau}Y(0)
    +
    \int_0^\tau e^{-(\tau-u)}G(u)^2du.
\]
Since \(G\) is bounded, the change of variables \(v=\tau-u\),
followed by dominated convergence, provides us
\(Y(\tau)\to(1-r_1)^2\) as \(\tau\to\infty\). Recalling that
\(Y(\tau)=(1-t)/q(t)\), where \(t=1-e^{-\tau}\), we obtain
\(q(t)/(1-t)\to1/(1-r_1)^2\) as \(t\uparrow1\).
Consequently, \eqref{eq:L-components-kernel-proof}, the boundedness
of \(k^*\), and \(q(t)\to0\) imply
\(L_2(t)\to1/[\sigma^0(1-r_1)]\) and
\(L_1(t)-L_2(t)\to0\).

The identities
\(\dot\Delta/\Delta=-(1-r)\beta\) and
\(\dot\eta=\beta\Delta\), together with \(r\leq0\), imply
\(0\leq\dot\eta\leq-\dot\Delta\). Hence
\(0\leq[\eta(t)-\eta(s)]/\Delta(s)\leq1\) whenever
\(0\leq s\leq t<1\). In particular, \(\eta\) is increasing and
bounded, so \(\eta_1:=\lim_{t\uparrow1}\eta(t)\) exists. Define
\[
    K(1,s)
    :=
    L_2(s)
    +
    \frac{\eta_1-\eta(s)}{\Delta(s)}
    \bigl(L_1(s)-L_2(s)\bigr),
    \quad s<1,
    \qquad
    K(1,1):=\frac{1}{\sigma^0(1-r_1)}.
\]
By \eqref{eq:K-gain-form-appendix}, this extension is continuous at
every point \((1,s_0)\) with \(s_0<1\).

Letting \(t\uparrow1\) in the previous ratio bound gives
\(0\leq[\eta_1-\eta(s)]/\Delta(s)\leq1\) for \(s<1\). Therefore,
whenever \(0\leq s<1\) and \(s\leq t\leq1\),
\[
    \left|K(t,s)-K(1,1)\right|
    \leq
    \left|L_2(s)-K(1,1)\right|
    +
    \left|L_1(s)-L_2(s)\right|.
\]
The right-hand side tends to zero as \(s\uparrow1\), proving
continuity at \((1,1)\). Together with the local continuity already
established and continuity along the terminal edge, this provides a
continuous extension of \(K\) to \(\overline{\mathcal T}\). The
extension is unique because the original domain of \(K\) is dense in
\(\overline{\mathcal T}\), and it is bounded because
\(\overline{\mathcal T}\) is compact.
This completes the proof of (i).

We next prove (ii). The formula
\eqref{eq:pathwise-H-appendix} is well defined for every continuous
path. The continuity of \(K\) and \(\partial_sK\) on the compact triangle
\(\mathcal T_T\) implies that
   $ (t,\gamma)\mapsto H^*(t,\gamma)$
is continuous on
\([0,T]\times C^0([0,1];\mathbb R)\).
It is also non-anticipative, since its value at time $t$ depends only
on $(\gamma_s)_{0\le s\le t}$. This proves \emph{(ii)}. If \(X\) is a continuous semimartingale,
integration by parts gives
\eqref{eq:H-stochastic-integral-appendix}, proving \emph{(iii)}.

It remains to prove \emph{(iv)}. Let
$\mathbb Q_1:=\mathbb Q\cap[0,1)$ and define
\[    \overline H(\gamma)
    :=
    \limsup_{\substack{t\uparrow1\\ t\in\mathbb Q_1}}
    H^*(t,\gamma), \qquad
    \underline H(\gamma) :=
    \liminf_{\substack{t\uparrow1\\t\in\mathbb Q_1}}
    H^*(t,\gamma).
\]
Both maps are measurable, since they are obtained from countably many
measurable maps. By continuity of $t\mapsto H^*(t,\gamma)$ on
$[0,1)$, the finite limit in
\eqref{eq:H-terminal-definition-appendix} exists if and only if  $\overline H(\gamma)
    =    \underline H(\gamma)
    \in\mathbb R$. The set $A:= \{\gamma : \overline H(\gamma)
    =    \underline H(\gamma)
    \in\mathbb R\}$ is measurable. Hence the terminal extension can be written as
$    H^*(1,\gamma)
    =
    \mathbbm 1_A(\gamma)
    \limsup_{t\uparrow1}H^*(t,\gamma)$ with the convention $0\cdot \infty = 0$,
and is therefore measurable. Non-anticipativity is immediate at
$t=1$, completing the proof.
\end{proof}

\begin{lemma}[Well-posedness of the coupled equations]
\label{lem:coupled-well-posedness}
For every $T<1$, the equation
\begin{equation}\label{eq:coupled-unique-appendix}
    X_t
    =
    x+\int_0^t
    \frac{k^*(s)}{c}
    \bigl(\rho B^0_1-P_s\bigr)ds
    +\sigma^0B^0_t,\qquad
    P_t
    =
    H^*(t,X),
    \qquad t\in[0,T],
\end{equation}
admits a unique continuous strong solution for the enlarged filtration $(\mathcal F_t ^0 \vee \sigma(B_1 ^0))_{t\in [0,1]}$.
\end{lemma}

\begin{proof}
The processes constructed in
Proposition~\ref{prop:parametric-filter} provide a strong solution of
\eqref{eq:coupled-unique-appendix}. Its continuity follows directly
from the first equation in
\eqref{eq:coupled-unique-appendix}.

We now prove uniqueness. Let
\(X^1\) and \(X^2\) be two strong solutions of
\eqref{eq:coupled-unique-appendix} with $P^i _t = H^*(t, X^i)$ for $t\in [0,T]$ and $i=1,2$, defined on the same filtered
probability space and driven by the same \(B^0\) and \(B_1^0\).
For \(i=1,2\), let \(\widehat Z^{i}\) be the solution of
\[
    d\widehat Z^{i}_t
    =
    M(t)\widehat Z^{i}_tdt
    +
    L(t)dX^i_t,
    \qquad
    \widehat Z^{i}_0=0.
\]
Since \(X^i\) is a continuous semimartingale,
Proposition~\ref{prop:kernel-pricing-rule} implies
\[
    P^i_t
    =
    H^*(t,X^i)
    =
    \rho\widehat Z^{i,2}_t
    =
    \rho e_2^\top\widehat Z^{i}_t.
\]
Substituting the equation for \(X^i\) into the equation for
\(\widehat Z^{i}\), we obtain
\[
    d\widehat Z^{i}_t
    =
    \left(
        M(t)
        -
        \frac{\rho k^*(t)}{c}
        L(t)e_2^\top
    \right)
    \widehat Z^{i}_tdt  
    +
    \frac{\rho k^*(t)}{c}
    L(t)B_1^0dt
    +
    \sigma^0L(t)dB^0_t .
\]
Thus \(\widehat Z^{1}\) and \(\widehat Z^{2}\) satisfy the same
linear stochastic equation with the same initial condition and the
same driving processes. Therefore, $\widehat Z^1 = \widehat Z^2$ a.s., and so
\[
    P^1_t
    =
    \rho e_2^\top\widehat Z^{1}_t
    =
    \rho e_2^\top\widehat Z^{2}_t
    =
    P^2_t,
    \qquad t\in[0,T].
\]
Finally, subtracting the two equations for \(X^1\) and \(X^2\) gives
\[
    X^1_t-X^2_t
    =
    -\int_0^t
    \frac{k^*(s)}{c}
    \bigl(P^1_s-P^2_s\bigr)ds
    =
    0.
\]
Hence \(X^1=X^2\) and \(P^1=P^2\) on \([0,T]\), which proves
uniqueness.
\end{proof}

\subsection{Extension to the terminal time}
\label{app:terminal-extension}

\begin{prop}[Extension to the terminal time]
\label{prop:terminal-extension}
Let
\(
(\widehat Z^{*,2},\overline X^*,P^*)
\)
be the processes corresponding to $k=k^*$. 
As \(t\uparrow1\),
\begin{equation}\label{eq:terminal-P-appendix}
    P_t^*
    =
    \rho\widehat Z_t^{*,2}
    \rightarrow
    \rho B_1^0 \qquad \Prob\text{-a.s. and in }L^2(\Prob).
\end{equation}
Moreover, $\overline X^*$ extends continuously to $t=1$, with
\begin{equation}\label{eq:terminal-X-appendix}
    \overline X^*_1
    :=
    x+
    \int_0^1
    \frac{k^*(s)}{c}
    \bigl(\rho B^0_1-P^*_s\bigr)ds
    +\sigma^0B^0_1.
\end{equation}
With the terminal definition
\eqref{eq:H-terminal-definition-appendix}, one has
\begin{equation}\label{eq:terminal-H-appendix}
    H^*(1,\overline X^*)
    =
    \rho B^0_1
    \quad\Prob\text{-a.s.}
\end{equation}
\end{prop}

\begin{proof}
By Proposition~\ref{prop:parametric-filter},
\(
\widehat Z^{*,2}_t
=
\E[B^0_1\mid\mathcal F_t^{\overline X^*}]
\).
Thus, \(\widehat Z^{*,2}\) is an \(L^2\)-bounded martingale and
converges almost surely and in \(L^2(\Prob)\) to a random variable
\(\widehat Z^{*,2}_1\). Moreover,
$    \E [ | B^0_1-\widehat Z^{*,2}_t |^2]  =
    q(t)    \rightarrow0$
by Proposition~\ref{prop:ODE-existence} \emph{(ii)}. Hence
\(\widehat Z^{*,2}_t\to B^0_1\) in \(L^2(\Prob)\), and uniqueness of
the \(L^2\)-limit implies
\(\widehat Z^{*,2}_1=B^0_1\) \(\Prob\)-a.s. Therefore,
\(P_t^*=\rho\widehat Z^{*,2}_t\) yields
\eqref{eq:terminal-P-appendix}.

The order flow satisfies
\(
\overline X^*_t
=
x+\int_0^t
\frac{k^*(s)}{c}
(\rho B^0_1-P^*_s)ds
+\sigma^0B^0_t
\).
Since $0\leq k^*\leq1$ and
\(P_s^*=\rho\widehat Z^{*,2}_s\), Tonelli's theorem and Cauchy-Schwarz yield
\begin{align*}
    \E\left[
        \int_0^1
        \left|
            \frac{k^*(s)}{c}
            \bigl(\rho B^0_1-P^*_s\bigr)
        \right|ds
    \right]
    \leq
    \frac{\rho}{c}
    \int_0^1
    \E\left[
        \left|
            B^0_1-\widehat Z^{*,2}_s
        \right|
    \right]ds
    \leq
    \frac{\rho}{c}
    \int_0^1\sqrt{q(s)}ds
    <\infty,
\end{align*}
where the finiteness of the last integral follows from Proposition \ref{prop:ODE-existence}(ii).
Hence the drift integral converges absolutely almost surely as
$t\uparrow1$. Together with the continuity of $B^0$, this proves that
$\overline X^*$ extends continuously to the value in
\eqref{eq:terminal-X-appendix}.

Finally, Proposition~\ref{prop:kernel-pricing-rule} gives
\(H^*(t,\overline X^*)=P_t^*\) for every $t<1$. By
\eqref{eq:terminal-P-appendix},
\(
H^*(t,\overline X^*)\to\rho B^0_1
\)
$\Prob$-a.s. as $t\uparrow1$. The finite terminal limit therefore
exists along $\overline X^*$, and
\eqref{eq:H-terminal-definition-appendix} yields
\eqref{eq:terminal-H-appendix}.
\end{proof}

\section{Auxiliary results for the proof of Theorem~\ref{thm:eps_nash}}\label{sec:approximations}

For the reader's convenience, this appendix collects the auxiliary results
used in the proof of Theorem~\ref{thm:eps_nash}, in essentially the same
order as in the proof.

\subsection{State-space systems}

Set
\begin{equation}\label{eq:gamma-N}
\eta(t)
:=
\int_0^t
\frac{\sqrt{-\dot q(u)}}{1-u}\Delta(u)du,
\qquad
\gamma_N(t)
:=
\frac{k^*(t)}{c}
\sqrt{\frac{1-\rho^2}{N}},
\end{equation}
where \(\Delta\) is defined in \eqref{eq:Delta-main}. Define
\begin{equation*}
C_{\widehat Z}(t)
:=
\frac{\sqrt{-\dot q(t)}}{\sigma^0},
\qquad
C_M(t)
:=
\frac{
1-(1-r(t))\sqrt{-\dot q(t)}
}{
\sigma^0\Delta(t)
}.
\end{equation*}
The kernel formula \eqref{eq:H-kernel} can be written as
\begin{equation}\label{eq:repr-kernel}
    K(t,s)
    =
    C_{\widehat Z}(s)
    +
    \bigl(\eta(t)-\eta(s)\bigr)C_M(s),
    \qquad
    0\le s\le t<1.\end{equation}
For any continuous semimartingale \(X\), set
\begin{equation}\label{eq:state-definitions}
M_t^X
:=
\int_0^t C_M(s)dX_s,
\qquad
\widehat Z_t^X
:=
\int_0^t K(t,s)dX_s.
\end{equation}
The representation \eqref{eq:repr-kernel} gives
$$
    \widehat Z_t^X
    =
    \int_0^t C_{\widehat Z}(s)dX_s
    +
    \eta(t)M_t^X
    -
    \int_0^t\eta(s)C_M(s) dX_s.
$$
Applying the integration-by-parts formula to \(\eta(t)M_t^X\) leads to 
\begin{equation}\label{eq:state-differentials}
dM_t^X
= C_M(t) dX_t ,
\qquad
d\widehat Z_t^X
=
\dot\eta(t)M_t^X dt
+
C_{\widehat Z}(t) dX_t,
\qquad
M_0^X=\widehat Z_0^X=0.
\end{equation}
Conversely, integrating \eqref{eq:state-differentials} with zero
initial conditions recovers \eqref{eq:state-definitions}. By the
definition of \(\widehat\Pi^{N,*}\),
\(\widehat\Pi^{N,*}=\widehat Z^{\overline X^{N,*}}\), while the kernel
representation of the limiting price gives
\(\widehat Z^{*,2}=\widehat Z^{\overline X^*}\). We write
\(M^*:=M^{\overline X^*}\) and
\(M^{N,*}:=M^{\overline X^{N,*}}\).

\begin{prop}
\label{prop:limiting-state-space}
Fix \(T<1\).

\emph{(i)} The process
$
    \mathcal S_t^*
    :=
    \bigl(
        \overline X_t^*,
        M_t^*,
        \widehat Z_t^{*,2},
        B_t^0,
        B_1^0
    \bigr)^\top
$
is the unique strong solution on \([0,T]\) of
$$
\begin{aligned}
    d\overline X_t^*
    &=
    \left[
        \frac{\rho}{c}k^*(t)
        \bigl(B_1^0-\widehat Z_t^{*,2}\bigr)
        +
        \sigma^0\frac{B_1^0-B_t^0}{1-t}
    \right]dt
    +
    \sigma^0dW_t,
    \\
    dM_t^*
    &=
    C_M(t)d\overline X_t^*,
    \\
    d\widehat Z_t^{*,2}
    &=
    \dot\eta(t)M_t^*dt
    +
    C_{\widehat Z}(t)d\overline X_t^*,
    \\
    dB_t^0
    &=
    \frac{B_1^0-B_t^0}{1-t}dt
    +
    dW_t,
    \qquad
    dB_1^0=0,
\end{aligned}
$$

with initial state \((x,0,0,0,B_1^0)\). The solution is a Gaussian
process. Moreover,
\begin{equation}\label{eq:limiting-common-measurability}
\mathcal F_t^{\overline X^*}
\subseteq
\sigma(B_1^0,W_s:0\le s\le t),
\quad t\in[0,T].
\end{equation}

\emph{(ii)} Fix \(N\ge2\). The process
$
    \mathcal S_t^{N,*}
    :=
    \bigl(
        \overline X_t^{N,*},
        M_t^{N,*},
        \widehat\Pi_t^{N,*},
        B_t^0,
        B_1^0,
        \widetilde G^N
    \bigr)^\top
$
is the unique strong solution on \([0,T]\) of the system
\begin{equation}\label{eq:finite-state-system}
\begin{aligned}
d\overline X_t^{N,*}
&=
\left[
    \frac{\rho}{c}k^*(t)
    \bigl(B_1^0-\widehat\Pi_t^{N,*}\bigr)
    +
    \sigma^0\frac{B_1^0-B_t^0}{1-t}
    +
    \gamma_N(t)\widetilde G^N
\right]dt
+\sigma^0dW_t
+\frac{\sigma}{\sqrt N}d\widetilde B_t^N,
\\
dM_t^{N,*}
&=
C_M(t)d\overline X_t^{N,*},
\\
d\widehat\Pi_t^{N,*}
&=
\dot\eta(t)M_t^{N,*}dt
+
C_{\widehat Z}(t)d\overline X_t^{N,*},
\\
dB_t^0
&=
\frac{B_1^0-B_t^0}{1-t}dt
+
dW_t,\qquad
dB_1^0=0,\qquad d\widetilde G^N=0.
\end{aligned}
\end{equation}
The initial state is
\((x,0,0,0,B_1^0,\widetilde G^N)\). Solutions on nested compact
intervals agree and therefore define the solution on \([0,1)\).
\end{prop}

\begin{proof}
(i) Equation \eqref{eq:state-differentials} and
\(P^*=\rho\widehat Z^{*,2}\) yield the stated system. Its coefficients are deterministic and bounded on \([0,T]\), so the
standard theory of linear SDEs ensures existence and uniqueness of a
strong solution. 
Moreover, since the initial state is Gaussian and independent of the Brownian driver, and the noise is additive with deterministic coefficients, the solution is Gaussian as well (see, e.g., \cite[Chapter~5, Sections~5.2 and~5.6.A]{KaratzasShreve}). Since the strong solution is adapted with respect to
the filtration generated by \(B_1^0\) and \(W\),
\eqref{eq:limiting-common-measurability} follows.

(ii) Using
\(\overline V^N
=\rho B_1^0+\sqrt{(1-\rho^2)/N}\widetilde G^N\) and
\(P^{N,*}=\rho\widehat\Pi^{N,*}\), the drift of
\(\overline X^{N,*}\) is \(\rho k^*(t)(B_1^0-\widehat\Pi_t^{N,*})/c
+\gamma_N(t)\widetilde G^N\). Together with \eqref{eq:state-differentials} and
\eqref{eq:bridge-existence-proof}, this provides us to
\eqref{eq:finite-state-system}. After adding
\(dB_1^0=d\widetilde G^N=0\), this is a linear SDE with bounded
deterministic coefficients. Its initial state is Gaussian and
independent of the two-dimensional Brownian motion
\((W,\widetilde B^N)\). The standard theory of linear SDEs therefore ensures a unique strong solution on \([0,T]\) as in, e.g.,
\cite[Chapter~5, Section~5.2]{KaratzasShreve}. Pathwise uniqueness implies that
solutions on nested compact intervals agree.
\end{proof}

Define
\begin{equation*}
\Delta\overline X_t^N
:=
\overline X_t^{N,*}-\overline X_t^*,
\qquad
\Delta M_t^N
:=
M_t^{N,*}-M_t^*,
\qquad
\Delta\widehat\Pi_t^N
:=
\widehat\Pi_t^{N,*}-\widehat Z_t^{*,2}.
\end{equation*}

\begin{prop}
\label{prop:delta-system}
For \(t<1\), the difference variables defined above satisfy
\begin{equation}\label{eq:Delta-system}
\begin{aligned}
d\Delta\overline X_t^N
&=
\left[
-\frac{\rho}{c}k^*(t)\Delta\widehat\Pi_t^N
+
\gamma_N(t)\widetilde G^N
\right]dt
+
\frac{\sigma}{\sqrt N}d\widetilde B_t^N,
\\
d\Delta M_t^N
&=
C_M(t)d\Delta\overline X_t^N,
\\
d\Delta\widehat\Pi_t^N
&=
\dot\eta(t)\Delta M_t^Ndt
+
C_{\widehat Z}(t)d\Delta\overline X_t^N,
\end{aligned}
\end{equation}
with zero initial values. For every \(T<1\), the processes
$(  \Delta\overline X_t^N,
        \Delta M_t^N,
        \Delta\widehat\Pi_t^N)_{t\in [0,T]}$
are independent of $(B_1^0,W_t)_{t\in [0,T]}$.
\end{prop}

\begin{proof}
Subtracting the limiting equations from
\eqref{eq:finite-state-system} we get \eqref{eq:Delta-system}.
For every \(T<1\), this is a linear SDE with deterministic
coefficients, with \(\widetilde G^N\) entering through the drift and
\(\widetilde B^N\) as the Brownian motion. Since \eqref{eq:Delta-system} has a unique strong solution, that
solution is adapted to the filtration generated by
\(\widetilde G^N\) and \(\widetilde B^N\).
The asserted independence then follows from the independence
assumptions of the model.
\end{proof}

\subsection{Boundedness of coefficients}

Set
\(I(t):=\int_0^t\dot r(s)\sqrt{-\dot q(s)}ds\), so that
\(\Delta(t)=q(t)e^{-I(t)}\).

\begin{lemma}\label{lem:all-coefficients-bounded}
The functions \(k^*\), \(C_{\widehat Z}\), \(C_M\), and \(\dot\eta\)
are continuous and bounded on \([0,1)\).
\end{lemma}

\begin{proof}
Continuity of \(k^*\), \(C_{\widehat Z}\), \(C_M\), and \(\dot\eta\) on \([0,1)\) follows directly from the definitions and the regularity of \(q\) and \(r\). It remains to prove boundedness. Since \(0\le k^*\le1\), \(k^*\) is bounded. We first consider
\(C_M\). Set
\[
    \bar h(t)
    :=
    \frac1{q(t)}
    -
    \frac{(1-r(t))^2}{1-t}.
\]
By \eqref{eq:ODE-q-main},
\[
    \sqrt{-\dot q(t)}
    =
    q(t)
    \left(
        \frac{1-r(t)}{1-t}-\dot r(t)
    \right),
\]
where the factor in parentheses is positive because \(r(t)\le0\) and \(\dot r(t)\le0\). Differentiating \(\bar h\) and
using \eqref{eq:ODE-q-main} leads us to 
\(\dot{\bar h}(t)=\dot r(t)^2\).
Moreover, \eqref{eq:ODE-r-main} and \eqref{eq:k-star} imply
\(\dot r(t)=-(\rho/(c\sigma^0))k^*(t)\). Hence \(\dot r\), \(r\),
and \(\bar h\) are bounded on \([0,1)\).
Using the previous identity for \(\sqrt{-\dot q}\), we obtain
\[
    \frac{1-(1-r(t))\sqrt{-\dot q(t)}}{\sigma^0q(t)}
    =
    \frac1{\sigma^0}
    \bigl(\bar h(t)+(1-r(t))\dot r(t)\bigr),
\]
where the right-hand side is bounded. Since
\(\Delta(t)=q(t)e^{-I(t)}\),
\[
    C_M(t)
    =
    \frac{1-(1-r(t))\sqrt{-\dot q(t)}}{\sigma^0q(t)}
    e^{I(t)}.
\]
Furthermore, \(I(t)\le0\) since
\(\dot r(t)\le0\) and \(\sqrt{-\dot q(t)}\ge0\). Thus
\(e^{I(t)}\le1\), and \(C_M\) is bounded.

By Proposition~\ref{prop:ODE-existence}\emph{(ii)}, \(q(t)/(1-t)\leq1\). Moreover, the identity above can be written as \(\sqrt{-\dot q(t)}=[q(t)/(1-t)](1-r(t))-q(t)\dot r(t)\), which is bounded because \(q/(1-t)\), \(q\), \(r\), and \(\dot r\) are bounded. Hence \(C_{\widehat Z}(t)=\sqrt{-\dot q(t)}/\sigma^0\) is bounded.
Since \(\dot r\) and \(\sqrt{-\dot q}\) are bounded, \(I\) has a
finite limit as \(t\uparrow1\). Finally, from
\[
    \dot\eta(t)
    =
    \sqrt{-\dot q(t)}
    \frac{q(t)}{1-t}
    e^{-I(t)},
\]
we can conclude that \(\dot\eta\) is bounded as well.
\end{proof}

\subsection{Uniform estimates for the difference process}

Set
\[
    \Delta x_t^N
    :=
    \begin{pmatrix}
        \Delta M_t^N\\
        \Delta\widehat\Pi_t^N
    \end{pmatrix},
    \qquad
    \mathcal V(t)
    :=
    \begin{pmatrix}
        C_M(t)\\
        C_{\widehat Z}(t)
    \end{pmatrix},
    \qquad
    \Lambda(t)
    :=
    \begin{pmatrix}
        0
        &
        -C_M(t)(\rho/c)k^*(t)
        \\
        \dot\eta(t)
        &
        -C_{\widehat Z}(t)(\rho/c)k^*(t)
    \end{pmatrix}.
\]

\begin{prop}
\label{prop:price-difference}
For \(t<1\),
\begin{equation}\label{eq:Delta-variation-constants}
\begin{aligned}
    \Delta x_t^N
    =
    \sqrt{\frac{1-\rho^2}{N}}
    \widetilde G^N
    \int_0^t
    \Phi_\Lambda(t,s)\mathcal V(s)
    \frac{k^*(s)}{c}ds
    +
    \frac{\sigma}{\sqrt N}
    \int_0^t
    \Phi_\Lambda(t,s)\mathcal V(s)
    d\widetilde B_s^N,
\end{aligned}
\end{equation}
where \(\Phi_\Lambda\) is the fundamental matrix generated by
\(\Lambda\). Moreover, there exists a constant
\(C_\Delta<\infty\), independent of \(N\), such that
\begin{equation}
\label{eq:Delta-x-Pi-P-bound}
    \sup_{0\leq t<1}
    \E\left[\|\Delta x_t^N\|^2\right]
    +
    \|\Delta\widehat\Pi^N\|_{\mathbb H^2}^2
    +
    \|P^{N,*}-P^*\|_{\mathbb H^2}^2
    \leq
    \frac{C_\Delta}{N}.
\end{equation}
\end{prop}

\begin{proof}
In terms of \(\Delta x^N\), the difference system
\eqref{eq:Delta-system} becomes
\[
\begin{aligned}
    d\Delta x_t^N
    =
    \Lambda(t)\Delta x_t^Ndt
    +
    \mathcal V(t)\frac{k^*(t)}{c}
    \sqrt{\frac{1-\rho^2}{N}}
    \widetilde G^Ndt
    +
    \mathcal V(t)\frac{\sigma}{\sqrt N}
    d\widetilde B_t^N,
    \quad
    \Delta x_0^N=0.
\end{aligned}
\]
Applying It\^o's product rule to $\Phi_\Lambda(t,0)^{-1}\Delta x_t^N$,
we obtain \eqref{eq:Delta-variation-constants}.

The two terms in \eqref{eq:Delta-variation-constants} are orthogonal in
\(L^2(\Omega;\mathbb R^2)\), since \(\widetilde G^N\) is centred and
independent of \(\widetilde B^N\). From the It\^o's isometry we have 
\[
\begin{aligned}
    \E\left[\|\Delta x_t^N\|^2\right]
    =
    \frac{1-\rho^2}{Nc^2}
    \left\|
        \int_0^t
        \Phi_\Lambda(t,s)\mathcal V(s)k^*(s)ds
    \right\|^2 +
    \frac{\sigma^2}{N}
    \int_0^t
    \left\|
        \Phi_\Lambda(t,s)\mathcal V(s)
    \right\|^2ds.
\end{aligned}
\]
By Lemma~\ref{lem:all-coefficients-bounded}, \(\Lambda\) and
\(\mathcal V\) are bounded on \([0,1)\). Hence
\[
    \|\Phi_\Lambda(t,s)\|
    \leq
    \exp\left(
        \int_s^t\|\Lambda(u)\|du
    \right)
    \leq
    e^{\|\Lambda\|_\infty},
    \qquad
    0\leq s\leq t<1.
\]
Together with \(\|k^*\|_\infty\leq1\), we obtain
\(\sup_{0\leq t<1}
\E[\|\Delta x_t^N\|^2]\leq C/N\), for a constant \(C\) independent of
\(N\).

Since \(\Delta\widehat\Pi^N\) is the second component of
\(\Delta x^N\), it follows that \(\|\Delta\widehat\Pi^N\|_{\mathbb H^2}^2\leq C/N\).
Moreover,
\(P^{N,*}-P^*=\rho\Delta\widehat\Pi^N\), so
\(\|P^{N,*}-P^*\|_{\mathbb H^2}^2\leq C/N\).
Enlarging the constant \(C\) proves the stated estimate with
\(C_\Delta\).
\end{proof}

\subsection{Well-posedness and admissibility}

\begin{prop}\label{prop:well-posedness-candidate}
For every \(N\geq2\), the functionals
\((H^{N,*},a^{N,*})\) in \eqref{eq:finite-functionals} form an
admissible price-strategy pair. Moreover,
\begin{equation}\label{eq:uniform-strategy-bound}
  \sup_{N\geq2}
\max_{1\leq i\leq N}
\|\alpha^{N,i,*}\|_{\mathbb H^2}^2
<\infty.\end{equation}
\end{prop}

\begin{proof}
Measurability and non-anticipativity of \(H^{N,*}=H^*\) follow from
Proposition~\ref{prop:kernel-pricing-rule}(iv). Moreover,
\(k^*\) is continuous on \([0,1]\), and the evaluation map
\((t,p)\mapsto p_t\) is continuous on
\([0,1]\times C^0([0,1];\mathbb R)\). Hence each \(a^{N,i,*}\) is
continuous, and therefore measurable. It is non-anticipative because
it depends on the price path only through its current value.

We next prove strong well-posedness on \([0,1]\) of
\eqref{eq:Xbar-N-admissible}. By
Lemma~\ref{lem:all-coefficients-bounded}, \(C_M\),
\(C_{\widehat Z}\), and \(\dot\eta\) are bounded on \([0,1)\).
Extend these coefficients to \([0,1]\) by assigning arbitrary finite
values at \(t=1\), and consider
\begin{equation}\label{eq:global-candidate-system}
\begin{aligned}
    d\overline X_t^{N,*}
    &=
    \left[
        \frac{\rho}{c}k^*(t)
        \bigl(B_1^0-\widehat\Pi_t^{N,*}\bigr)
        +
        \gamma_N(t)\widetilde G^N
    \right]dt
    +
    \sigma^0dB_t^0
    +
    \frac{\sigma}{\sqrt N}d\widetilde B_t^N,
    \\
    dM_t^{N,*}
    &=
    C_M(t)d\overline X_t^{N,*},
    \\
    d\widehat\Pi_t^{N,*}
    &=
    \dot\eta(t)M_t^{N,*}dt
    +
    C_{\widehat Z}(t)d\overline X_t^{N,*},
    \\
    \bigl(
        \overline X_0^{N,*},
        M_0^{N,*},
        \widehat\Pi_0^{N,*}
    \bigr)
    &=
    (x,0,0).
\end{aligned}
\end{equation}
Changing the values of the coefficients at the single point \(t=1\)
does not affect any Lebesgue or It\^o integral. 
By \cite[Ch.~VI, \S2, Theorem~3]{Protter2005} and independence
of the idiosyncratic inputs, \eqref{eq:bridge-existence-proof}
holds in $\mathbb G^N$ on every $[0,T]$ with $T<1$. Since
\[
    \E\left[\int_0^1\frac{|B_1^0-B_s^0|}{1-s}\,ds\right]
    =
    \sqrt{\frac{2}{\pi}}\int_0^1\frac{ds}{\sqrt{1-s}}
    =
    2\sqrt{\frac{2}{\pi}}<\infty,
\]
the drift has finite total variation almost surely up to time one.
Thus the decomposition extends by continuity to $[0,1]$, and
$B^0$ is a continuous $\mathbb G^N$-semimartingale on $[0,1]$.
After substituting the first equation into the last two, one obtains a linear integral system with bounded deterministic coefficients. From variation of constants we have a unique continuous, \(\mathbb G^N\)-adapted strong solution on \([0,1]\).

Fix \(T<1\). Using \eqref{eq:bridge-existence-proof}, the restriction
of \eqref{eq:global-candidate-system} to \([0,T]\) coincides with the
finite-population state-space system \eqref{eq:finite-state-system}.
Hence uniqueness in Proposition~\ref{prop:limiting-state-space}(ii)
identifies their solutions. In particular,
\begin{equation*}
    \widehat\Pi_t^{N,*}
    =
    \int_0^t K(t,s)d\overline X_s^{N,*},
    \qquad
    P_t^{N,*}
    :=
    \rho\widehat\Pi_t^{N,*}
    =
    H^*(t,\overline X^{N,*}),
    \qquad t<1.
\end{equation*}
Since \(\widehat\Pi^{N,*}\) is continuous on \([0,1]\), so is
\(P^{N,*}\). The preceding identity implies that
\(H^*(t,\overline X^{N,*})\to P_1^{N,*}\) as \(t\uparrow1\).
By the terminal definition in
Proposition~\ref{prop:kernel-pricing-rule}(iv),
\(H^*(1,\overline X^{N,*})=P_1^{N,*}\).

The average trading rate is
\(k^*(t)(\overline V^N-P_t^{N,*})/c\). By
\eqref{eq:finite-fundamental}, \eqref{eq:gamma-N}, and
\(P^{N,*}=\rho\widehat\Pi^{N,*}\), the first equation of
\eqref{eq:global-candidate-system} therefore coincides with
\eqref{eq:Xbar-N-admissible}. Thus
\((\overline X^{N,*},P^{N,*})\) is a strong solution of
\eqref{eq:Xbar-N-admissible}.

To prove uniqueness, let \((\overline X^N,P^N)\) be any other strong
solution of \eqref{eq:Xbar-N-admissible}. Fix \(T<1\). Since
\(P_t^N=H^*(t,\overline X^N)\),
Proposition~\ref{prop:kernel-pricing-rule}(iii) shows that
\(P_t^N/\rho=\int_0^tK(t,s)d\overline X_s^N\) for \(t\leq T\).
By \eqref{eq:state-definitions} and \eqref{eq:state-differentials},
the associated state
\((\overline X^N,M^{\overline X^N},P^N/\rho)\) then satisfies
\eqref{eq:global-candidate-system} on \([0,T]\). From the uniqueness of the
latter we have 
\(\overline X^N=\overline X^{N,*}\) and \(P^N=P^{N,*}\) on
\([0,T]\). Since \(T<1\) is arbitrary and the order-flow paths are
continuous, the order flows coincide on \([0,1]\). The identity \(P_1^N=H^*(1,\overline X^N)\) then also gives
\(P_1^N=P_1^{N,*}\). Hence \eqref{eq:Xbar-N-admissible} is strongly
well posed on \([0,1]\).

It remains to verify square integrability and progressive
measurability. Since \(H^*\) is non-anticipative,
\(P^{N,*}=H^*(\cdot,\overline X^{N,*})\) is
\(\mathbb F^{\overline X^{N,*}}\)-adapted. Its paths are continuous,
so it is progressively measurable. From Theorem~\ref{thm:existence},
\(P_t^*=\E[\rho B_1^0\mid\mathcal F_t^{\overline X^*}]\), and the
\(L^2\)-contraction of conditional expectation we have \(\E[|P_t^*|^2]\leq\rho^2\) for \(t<1\). Together with
\eqref{eq:Delta-x-Pi-P-bound}, this implies
\(\sup_{N\geq2}\|P^{N,*}\|_{\mathbb H^2}^2<\infty\). Thus
\(P^{N,*}\in\mathbb H^2(\mathbb F^{\overline X^{N,*}})\).

Finally, \(V^i\) is
\(\mathcal F_0^{N,i}[P^{N,*}]\)-measurable and \(P^{N,*}\) is
\(\mathbb F^{N,i}[P^{N,*}]\)-adapted. Hence
\(\alpha^{N,i,*}=k^*(V^i-P^{N,*})/c\) is adapted and has continuous
paths, so it is progressively measurable. Since
\(\|k^*\|_\infty\leq1\),
\[
   \|\alpha^{N,i,*}\|_{\mathbb H^2}^2
\leq
\frac{2}{c^2}
\left(
    \E[|V^i|^2]
    +
    \|P^{N,*}\|_{\mathbb H^2}^2
\right).
\]
Since \(\E[|V^i|^2]=1\), the right-hand side is bounded uniformly in
\(i\) and \(N\). This proves admissibility and
\eqref{eq:uniform-strategy-bound}.
\end{proof}

\subsection{Deviation estimates}

\begin{lemma}
\label{eps:lem:perturbation}
Let \(b^i\) be such that
\(\bigl(H^{N,*},(a^{N,-i,*},b^i)\bigr)\in\mathcal A^N\). Then
\begin{equation}\label{eps:eq:flow-perturbation}
    \delta\overline X_t^{N,b^i}
    =
    \int_0^t
    \left[
        \frac{1}{N}\delta\beta_s^{N,b^i}
        -
        \frac{N-1}{N}\frac{k^*(s)}{c}\delta P_s^{N,b^i}
    \right]ds,
    \qquad t\in[0,1],
\end{equation}
\(\Prob\)-a.s. Moreover,
\begin{equation}\label{eps:eq:price-perturbation}
    \delta P_t^{N,b^i}
    =
    \frac{\rho}{N}
    \int_0^t K(t,s)\delta\beta_s^{N,b^i}ds
    -
    \rho\frac{N-1}{N}
    \int_0^t
    K(t,s)\frac{k^*(s)}{c}\delta P_s^{N,b^i}ds,
    \qquad t\in[0,1).
\end{equation}
\end{lemma}
\begin{proof}
Subtracting the equation for \(\overline X^{N,*}\) in
\eqref{eq:finite-candidate} from the equation for
\(\overline X^{N,b^i}\) in \eqref{eq:deviation-system}, and using
\eqref{eps:eq:nondeviating}, we obtain
\eqref{eps:eq:flow-perturbation}. 
Since \(\overline X^{N,b^i}\) and \(\overline X^{N,*}\) are continuous
semimartingales, Proposition~\ref{prop:kernel-pricing-rule}(iii) and
the linearity of the stochastic integral imply, for \(t<1\),
\[
    \delta P_t^{N,b^i}
    =
    \rho\int_0^t
    K(t,s)d\delta\overline X_s^{N,b^i}.
\]
Substituting the density in \eqref{eps:eq:flow-perturbation} yields
\eqref{eps:eq:price-perturbation}.
\end{proof}

\begin{prop}
\label{eps:prop:price-impact}
There exists a constant \(C_P<\infty\) such that, for every
\(N\geq2\), \(i\in\{1,\ldots,N\}\), and \(b^i\) satisfying
\(\bigl(H^{N,*},(a^{N,-i,*},b^i)\bigr)\in\mathcal A^N\),
\[
    \|\delta P^{N,b^i}\|_{\mathbb H^2}
    \leq
    \frac{C_P}{N}
    \|\delta\beta^{N,b^i}\|_{\mathbb H^2}.
\]
\end{prop}

\begin{proof}
Recall that
\(\overline{\mathcal T}:=\{(t,s):0\leq s\leq t\leq1\}\). Let \(M_K:=\sup_{(t,s)\in\overline{\mathcal T}}|K(t,s)|<\infty\) and
\(M_k:=\|k^*\|_\infty/c\).
By \eqref{eps:eq:price-perturbation}, for \(t<1\), we have
\[
    |\delta P_t^{N,b^i}|
    \leq
    \frac{\rho M_K}{N}
    \int_0^t|\delta\beta_s^{N,b^i}|ds
    +
    \rho M_KM_k
    \int_0^t|\delta P_s^{N,b^i}|ds.
\]
Gronwall's inequality therefore gives
\[
    |\delta P_t^{N,b^i}|
    \leq
    \frac{\rho M_K e^{\rho M_KM_k}}{N}
    \int_0^t|\delta\beta_s^{N,b^i}|ds.
\]
Squaring, integrating over \(t\in[0,1]\), and applying
the Cauchy-Schwarz inequality yields
\[
    \|\delta P^{N,b^i}\|_{\mathbb H^2}^2
    \leq
    \frac{C_P^2}{N^2}
    \E\left[
        \int_0^1
        \left(
            \int_0^t
            |\delta\beta_s^{N,b^i}|ds
        \right)^2dt
    \right]
    \leq
    \frac{C_P^2}{N^2}
    \|\delta\beta^{N,b^i}\|_{\mathbb H^2}^2,
\]
where \(C_P:=\rho M_K e^{\rho M_KM_k}\). Taking square roots proves the claim.
\end{proof}

\begin{lemma}
\label{eps:lem:causal-reconstruction}
Let \(b^i\) be such that
\(\bigl(H^{N,*},(a^{N,-i,*},b^i)\bigr)\in\mathcal A^N\). Then, for
every \(t\in[0,1]\),
\begin{equation}\label{eps:eq:causal-reconstruction}
    \mathcal F_t^{N,i,*}
    \subseteq
    \mathcal F_t^{N,i,b^i}.
\end{equation}
\end{lemma}

\begin{proof}
Substituting
   $ \delta\beta_s^{N,b^i}
    =
    b^i(s,P^{N,b^i},V^i)
    -
    \frac{k^*(s)}{c} (V^i-P_s^{N,*})$
and
\(\delta P_s^{N,b^i}=P_s^{N,b^i}-P_s^{N,*}\)
into \eqref{eps:eq:price-perturbation} and rearranging gives
\[
    P_t^{N,*}
    +
    \int_0^t
    A(t,s)P_s^{N,*}ds
    =
    \Xi_t, \quad t<1,
\]
where
  $  A(t,s)
    :=
    \rho K(t,s) k^*(s)/ c$,
and
\[
\begin{aligned}
    \Xi_t
    :={}&
    P_t^{N,b^i}
    +
    \rho\frac{N-1}{N}
    \int_0^t
    K(t,s)\frac{k^*(s)}{c}P_s^{N,b^i}ds
    \\
    &-
    \frac{\rho}{N}
    \int_0^t
    K(t,s)b^i(s,P^{N,b^i},V^i)ds
    +
    \frac{\rho}{N}
    \int_0^t
    K(t,s)\frac{k^*(s)}{c}V^ids.
\end{aligned}
\]
Fix \(T<1\). Since \(K\) and \(k^*\) are continuous and bounded on
the relevant compact sets, \(A\) is continuous on
\(\{(t,s):0\leq s\leq t\leq T\}\).
Moreover, \(\Xi\) is continuous and
\(\mathbb F^{N,i,b^i}\)-adapted on \([0,T]\). Indeed,
\(V^i\) is \(\mathcal F_0^{N,i,b^i}\)-measurable,
\(P^{N,b^i}\) is continuous and
\(\mathbb F^{N,i,b^i}\)-adapted, and
\(b^i(\cdot,P^{N,b^i},V^i)\in
\mathbb H^2(\mathbb F^{N,i,b^i})\).

The previous equation is therefore a linear Volterra equation of
the second kind. Let \(A_{\mathrm{res}}\) denote the resolvent kernel
associated with \(A\), characterised on
\(0\leq s\leq t\leq T\) by
\[
    A_{\mathrm{res}}(t,s)
    =
    A(t,s)
    -
    \int_s^t
    A(t,u)A_{\mathrm{res}}(u,s)du.
\]
Since \(A\) is continuous, \(A_{\mathrm{res}}\) is continuous, and
the resolvent formula reads
\[
    P_t^{N,*}
    =
    \Xi_t
    -
    \int_0^t
    A_{\mathrm{res}}(t,s)\Xi_sds,
    \qquad 0\leq t\leq T;
\]
see, e.g., \cite[Ch.~3, Theorem~3.3]{Linz1985}.
It follows that \(P_t^{N,*}\) is
\(\mathcal F_t^{N,i,b^i}\)-measurable for every \(t<1\).
Since \(P^{N,*}\) is continuous on \([0,1]\), the same conclusion
holds at \(t=1\) by taking \(t_n\uparrow1\). Finally,
\(V^i\in\mathcal F_0^{N,i,b^i}\), and hence
  $  \mathcal F_t^{N,i,*}
    \subseteq
    \mathcal F_t^{N,i,b^i}$,
   $t\in[0,1]$.
\end{proof}

\begin{lemma}
\label{eps:lem:first-order-information}
Let \(b^i\) be such that
\(\bigl(H^{N,*},(a^{N,-i,*},b^i)\bigr)\in\mathcal A^N\). Then
\[
    \E\left[
        \int_0^1
        \beta_t^{N,b^i}
        \Theta_t^{N,i,b^i}dt
    \right]
    =
    \E\left[
        \int_0^1
        \delta\beta_t^{N,b^i}
        \Theta_t^{N,i,b^i}dt
    \right],
\]
and
\begin{equation}\label{eps:eq:first-order-information-bound}
    \left|
    \E\left[
        \int_0^1
        \delta\beta_t^{N,b^i}
        \Theta_t^{N,i,b^i}dt
    \right]
    \right|
    \leq
    \|\delta\beta^{N,b^i}\|_{\mathbb H^2}
    \|\Theta^{N,i,b^i}\|_{\mathbb H^2}.
\end{equation}
\end{lemma}
\begin{proof}
Recall that
\(
    \Theta_t^{N,i,b^i}
    =
    \E[\overline V^N\mid\mathcal F_t^{N,i,b^i}]
    -
    \E[\overline V^N\mid\mathcal F_t^{N,i,*}].
\)
Since \(\overline V^N\in L^2(\Prob)\), the \(L^2\)-contraction of
conditional expectation ensures
\(\Theta^{N,i,b^i}\in\mathbb H^2(\mathbb F^{N,i,b^i})\). By
Lemma~\ref{eps:lem:causal-reconstruction} and the tower property,
\[
    \E\left[
        \Theta_t^{N,i,b^i}
        \mid
        \mathcal F_t^{N,i,*}
    \right]
    =0,
    \qquad t\in[0,1].
\]
Since \(\alpha^{N,i,*}\) is
\(\mathbb F^{N,i,*}\)-progressively measurable and belongs to
\(\mathbb H^2(\mathbb F^{N,i,*})\), Cauchy-Schwarz justifies
integration over time and interchange of expectation and the Lebesgue
integral. Therefore,
\[
    \E\left[
        \int_0^1
        \alpha_t^{N,i,*}\Theta_t^{N,i,b^i}dt
    \right]
    =0.
\]
Using
\(\beta^{N,b^i}=\alpha^{N,i,*}+\delta\beta^{N,b^i}\)
proves the equality in the statement. The bound
\eqref{eps:eq:first-order-information-bound} follows directly from
Cauchy-Schwarz.
\end{proof}

\subsection{Payoff estimates}

For \(t<1\), set
\begin{equation}\label{eq:filtroLimite}
    U_t^{i,*}
    :=
    \E\left[
        \rho B_1^0
        \mid
        \mathcal F_t^{I,i,*}
    \right]
    =
    P_t^*
    +
    k^*(t)(V^i-P_t^*),
\end{equation}
and
\begin{equation}\label{eq:estimation_r}
    r_t^{i,*} :=
    \rho B_1^0-U_t^{i,*}.
\end{equation}

\begin{lemma}\label{lem:insider_estimation_error}
For every \(N\geq2\) and \(i\in\{1,\ldots,N\}\),
\begin{equation*}
    \E\left[
        \int_0^1
        \left|
            \E\left[
                r_t^{i,*}
                \mid
                \mathcal F_t^{N,i,*}
            \right]
        \right|^2dt
    \right]
    \leq
    \frac{\rho^2}{N-1}.
\end{equation*}
\end{lemma}

\begin{proof}
Fix \(N\geq2\) and \(i\in\{1,\ldots,N\}\). By \eqref{eq:filtroLimite} and \eqref{eq:estimation_r}, we have \(r_t^{i,*}=\rho B_1^0-k^*(t)V^i-(1-k^*(t))P_t^*\). Since \(P_1^*=\rho B_1^0\) and \(k^*(1)(V^i-\rho B_1^0)=0\), this identity extends continuously to \(t=1\) with \(r_1^{i,*}=0\). As \(k^*\) is bounded, Doob's \(L^2\) inequality for the martingale \(P^*\) gives \(\E[\sup_{0\leq s\leq1}|r_s^{i,*}|^2]<\infty\). In particular, \(r_\tau^{i,*}\) is integrable for every \(\mathbb F^{N,i,*}\)-stopping time \(\tau\leq1\). By the optional projection theorem \cite[Theorem~5.1]{HeWangYan1992}, the process \((\E[r_t^{i,*}\mid\mathcal F_t^{N,i,*}])_{0\leq t\leq1}\) admits an \(\mathbb F^{N,i,*}\)-optional, hence progressively measurable, version, which we use throughout.

Fix \(t<1\). Set \(\xi^i:=(G^i,B^i)\) and \(\xi^{-i,N}:=(G^{-i,N},B^{-i,N})\), where \(G^{-i,N}:=(N-1)^{-1/2}\sum_{j\neq i}G^j\) and \(B^{-i,N}:=(N-1)^{-1/2}\sum_{j\neq i}B^j\), with both sums over \(1\leq j\leq N\). Then \(\xi^{-i,N}\stackrel{\mathcal D}{=}\xi^i\), and \(\xi^{-i,N}\) is independent of \((B_1^0,W,\xi^i)\).

For \(\xi=(G,B)\) and \(s<1\), define
\begin{equation*}
    \mathcal L_s(\xi):=\rho e_2^\top
    \left[
        \sqrt{1-\rho^2}\,G\int_0^s
        \Phi_\Lambda(s,u)\mathcal V(u)\frac{k^*(u)}{c}\,du
        +\sigma\int_0^s\Phi_\Lambda(s,u)\mathcal V(u)\,dB_u
    \right].
\end{equation*}
By \eqref{eq:Delta-variation-constants},
\begin{equation*}
    P_s^{N,*}=P_s^*+\frac1N\mathcal L_s(\xi^i)
    +\frac{\sqrt{N-1}}{N}\mathcal L_s(\xi^{-i,N}),
    \qquad s<1.
\end{equation*}
By Proposition~\ref{prop:limiting-state-space}(i), \((B_1^0,(P_s^*)_{s\leq t})\) is jointly Gaussian and depends only on the common inputs \((B_1^0,W)\). These are independent of \((\xi^i,\xi^{-i,N})\). Since the It\^o integrals above have deterministic integrands and \(V^i=\rho B_1^0+\sqrt{1-\rho^2}G^i\), every finite vector formed from \(r_t^{i,*}\), \(V^i\) and \((P_s^{N,*})_{s\leq t}\) is centred Gaussian.

Let \(\mathcal N\) denote the collection of null sets of the underlying probability space. For \(s<1\), write \(\mathcal D_s:=\sigma(V^i,P_v^{N,*}:0\leq v\leq s)\vee\mathcal N\) for the completed observation history. By the definition of the usual augmentation, \(\mathcal F_t^{N,i,*}\subseteq\mathcal D_u\) for every \(u\in(t,1)\). We first estimate the conditional expectation given \(\mathcal D_t\).

Let \(\widehat r_t^{N,i}\) be the orthogonal projection of \(r_t^{i,*}\) onto \[\mathcal H_t^{N,i}:=\overline{\operatorname{span}}^{L^2}\{V^i,P_s^{N,*}:0\leq s\leq t\}.\] Choose finite linear combinations \(H_n=a_nV^i+\sum_{\ell=1}^{m_n}b_{n,\ell}P_{s_{n,\ell}}^{N,*}\), with deterministic real coefficients and \(s_{n,\ell}\in[0,t]\), such that \(H_n\to\widehat r_t^{N,i}\) in \(L^2\). In particular, \(\widehat r_t^{N,i}\) has a \(\mathcal D_t\)-measurable version.

For any finite family of generators of \(\mathcal H_t^{N,i}\), the vector consisting of \(r_t^{i,*}-H_n\) and this family is centred Gaussian. Passing to the \(L^2\) limit, the same holds with \(\widehat r_t^{N,i}\) in place of \(H_n\). The residual \(r_t^{i,*}-\widehat r_t^{N,i}\) is orthogonal to each generator and is therefore independent of every such family, even in the degenerate Gaussian case (see \cite[Ch.~13, Sec.~13.1.4]{LiptserShiryaev2001_2}). A monotone class argument followed by completion gives independence from \(\mathcal D_t\). Since the residual is centred, we have \(\widehat r_t^{N,i}=\E[r_t^{i,*}\mid\mathcal D_t]\) almost surely.

Using the preceding decomposition of \(P^{N,*}\), we can write \[H_n=S_n+N^{-1}L_n^i+N^{-1}\sqrt{N-1}\,L_n^{-i,N},\] where
\begin{equation*}
    S_n:=a_nV^i+\sum_{\ell=1}^{m_n}b_{n,\ell}P_{s_{n,\ell}}^*,
    \qquad
    L_n^i:=\sum_{\ell=1}^{m_n}b_{n,\ell}\mathcal L_{s_{n,\ell}}(\xi^i),
\end{equation*}
and \(L_n^{-i,N}\) is defined analogously with \(\xi^{-i,N}\) in place of \(\xi^i\). By independence of \((B_1^0,W,\xi^i)\) and \(\xi^{-i,N}\), and since \(L_n^{-i,N}\) is centred,
\begin{equation*}
    \|H_n-H_m\|_2^2
    =\|(S_n-S_m)+\frac1N(L_n^i-L_m^i)\|_2^2
    +\frac{N-1}{N^2}\|L_n^{-i,N}-L_m^{-i,N}\|_2^2.
\end{equation*}
Since \((H_n)\) is Cauchy in \(L^2\), so are \((L_n^{-i,N})\) and \((S_n+N^{-1}L_n^i)\). Moreover, \(\|L_n^i-L_m^i\|_2=\|L_n^{-i,N}-L_m^{-i,N}\|_2\) by equality in law of the two idiosyncratic inputs. Thus \((L_n^i)\) and hence \((S_n)\) are also Cauchy in \(L^2\). Denoting the respective limits of \(S_n,L_n^i,L_n^{-i,N}\) by \(S,L^i,L^{-i,N}\), we obtain
\begin{equation*}
    \widehat r_t^{N,i}=S+\frac1N L^i+\frac{\sqrt{N-1}}N L^{-i,N},
    \qquad \|L^i\|_2=\|L^{-i,N}\|_2.
\end{equation*}
Since the corresponding \(L^2\) spaces are closed, \((S,L^i,r_t^{i,*})\) and \(L^{-i,N}\) are measurable with respect to the completions of \(\sigma(B_1^0,W,\xi^i)\) and \(\sigma(\xi^{-i,N})\), respectively. They are therefore independent, and \(L^{-i,N}\) is centred by \(L^2\) convergence. It follows that
\begin{equation}\label{eq:orthogonality}
    \|\widehat r_t^{N,i}\|_2^2
    =\|S+\frac1N L^i\|_2^2
    +\frac{N-1}{N^2}\|L^{-i,N}\|_2^2.
\end{equation}

Since each \(S_n\) belongs to \(L^2(\mathcal F_t^{I,i,*})\), so does \(S\). Thus \eqref{eq:filtroLimite} and \eqref{eq:estimation_r} give \(\E[r_t^{i,*}S]=0\) and \(\|r_t^{i,*}\|_2\leq\rho\). By the projection identity and the Cauchy--Schwarz inequality,
\begin{equation*}
    \|\widehat r_t^{N,i}\|_2^2
    =\E[r_t^{i,*}\widehat r_t^{N,i}]
      =\frac1N\E[r_t^{i,*}L^i]
    \leq\frac1N\|r_t^{i,*}\|_2\|L^i\|_2
      \leq\frac{\|r_t^{i,*}\|_2}{\sqrt{N-1}}\|\widehat r_t^{N,i}\|_2,
\end{equation*}
where the last inequality follows from \eqref{eq:orthogonality} and \(\|L^i\|_2=\|L^{-i,N}\|_2\). Dividing by \(\|\widehat r_t^{N,i}\|_2\) when it is positive, we obtain
\begin{equation*}
    \|\widehat r_t^{N,i}\|_2^2
    \leq\frac{1}{N-1}\|r_t^{i,*}\|_2^2
    \leq\frac{\rho^2}{N-1},\qquad t<1.
\end{equation*}
The bound also holds if \(\|\widehat r_t^{N,i}\|_2=0\).

Finally, let \(t<u<1\). Since \(\mathcal F_t^{N,i,*}\subseteq\mathcal D_u\), the tower property yields \(\E[r_u^{i,*}\mid\mathcal F_t^{N,i,*}]=\E[\widehat r_u^{N,i}\mid\mathcal F_t^{N,i,*}]\). By the triangle inequality and \(L^2\)-contraction,
\begin{equation*}
    \|\E[r_t^{i,*}\mid\mathcal F_t^{N,i,*}]\|_2
    \leq \|r_t^{i,*}-r_u^{i,*}\|_2+\frac{\rho}{\sqrt{N-1}}.
\end{equation*}
Since \(P^*\) is a square-integrable martingale, \eqref{eq:equilibrium-filtering-identities} gives \(\|P_u^*-P_t^*\|_2^2=\rho^2(q(t)-q(u))\). Continuity of \(q\) and \(k^*\) therefore implies \(r_u^{i,*}\to r_t^{i,*}\) in \(L^2\) as \(u\downarrow t\). Letting \(u\downarrow t\), squaring the resulting bound and integrating over \(t\in[0,1)\) proves the claim by Fubini-Tonelli's theorem.
\end{proof}

\begin{lemma}
\label{eps:lem:Gamma-bound}
There exists a constant \(C_\Gamma<\infty\), independent of \(N\) and
\(i\), such that
\begin{equation*}
    \max_{1\leq i\leq N}
\|\Gamma^{N,i}\|_{\mathbb H^2}^2
\leq
\frac{C_\Gamma}{N-1}.
\end{equation*}
If \(\rho=1\), then
\(\Gamma^{N,i}=0\) in \(\mathbb H^2\) for every \(N\) and \(i\).
\end{lemma}

\begin{proof}
Since \(V^i\), \(P_t^{N,*}\), and \(k^*(t)\) are
\(\mathcal F_t^{N,i,*}\)-measurable,
\eqref{eps:eq:Gamma-definition} gives
\[
    \Gamma_t^{N,i}
    =
    \E\left[
        \overline V^N
        -
        P_t^{N,*}
        -
        k^*(t)(V^i-P_t^{N,*})
        \mid
        \mathcal F_t^{N,i,*}
    \right].
\]
Set
\(\Delta P^N:=P^{N,*}-P^*\). Using
\eqref{eq:finite-fundamental},
\eqref{eq:filtroLimite}, and \eqref{eq:estimation_r}, we obtain
\begin{equation}\label{eps:eq:Gamma-decomposition}
\begin{aligned}
    \Gamma_t^{N,i}
    =
    \E\left[
        r_t^{i,*}
        \mid
        \mathcal F_t^{N,i,*}
    \right]
    +
    \sqrt{\frac{1-\rho^2}{N}}
    \E\left[
        \widetilde G^N
        \mid
        \mathcal F_t^{N,i,*}
    \right]
    +
    (k^*(t)-1)
    \E\left[
        \Delta P_t^N
        \mid
        \mathcal F_t^{N,i,*}
    \right].
\end{aligned}
\end{equation}
The result now follows from
Lemma~\ref{lem:insider_estimation_error}, the \(L^2\)-contraction of conditional
expectation,
\(\E[|\widetilde G^N|^2]=1\), the boundedness of \(k^*\), and
\eqref{eq:Delta-x-Pi-P-bound}.

If \(\rho=1\), then \(V^i=B_1^0\), \(k^*\equiv1\), and
\(U_t^{i,*}=B_1^0\). Hence \(r^{i,*}=0\), while the second and third
terms in \eqref{eps:eq:Gamma-decomposition} vanish.
\end{proof}

\begin{prop}
\label{eps:prop:frozen-gap}
For every \(\gamma\in\mathbb H^2(\mathbb G^N)\),
\begin{equation}\label{eps:eq:frozen-gap}
\begin{aligned}
    J_{\mathrm{fr}}^{N,i}(\gamma)
    -J_{\mathrm{fr}}^{N,i}(\alpha^{N,i,*})
    =
    -\frac c2
    \|\gamma-\alpha^{N,i,*}\|_{\mathbb H^2}^2
    +
    \E\left[
        \int_0^1
        (\gamma_t-\alpha_t^{N,i,*})
        \Gamma_t^{N,i}dt
    \right].
\end{aligned}
\end{equation}
If \(\rho=1\), then
\begin{equation}\label{eps:eq:frozen-gap-rho-one}
    J_{\mathrm{fr}}^{N,i}(\gamma)
    -J_{\mathrm{fr}}^{N,i}(\alpha^{N,i,*})
    =
    -\frac{c}{2}
    \|\gamma-\alpha^{N,i,*}\|_{\mathbb H^2}^2.
\end{equation}
\end{prop}

\begin{proof}
Since
\(
    \alpha_t^{N,i,*}
    =
    \frac{k^*(t)}{c}(V^i-P_t^{N,*}),
\)
completion of the square shows that, for every
\(\gamma\in\mathbb H^2(\mathbb G^N)\),
\[
    J_{\mathrm{fr}}^*(\gamma)
    -J_{\mathrm{fr}}^*(\alpha^{N,i,*})
    =
    -\frac{c}{2}
    \|\gamma-\alpha^{N,i,*}\|_{\mathbb H^2}^2.
\]
Combining this identity with
\eqref{eps:eq:frozen-comparison} proves
\eqref{eps:eq:frozen-gap}. If \(\rho=1\),
Lemma~\ref{eps:lem:Gamma-bound} gives \(\Gamma^{N,i}=0\), yielding
\eqref{eps:eq:frozen-gap-rho-one}.
\end{proof}

\begin{lemma}\label{eps:lem:information-gain}
For every
\(b^i\in\mathcal D^{N,i}(H^{N,*},a^{N,*})\),
\[
    \|\Theta^{N,i,b^i}\|_{\mathbb H^2}^2
    \leq
    \frac{C_\Theta}{N},
    \qquad
    C_\Theta
    :=
    \left(
        \rho\sqrt{C_\Delta}
        +
        \sqrt{1-\rho^2}
    \right)^2.
\]
If \(\rho=1\), then
\(\Theta^{N,i,b^i}=0\) identically.
\end{lemma}

\begin{proof}
Set
$    M_1^{N,i}
    :=
    \E [
        B_1^0 \mid
        \mathcal F_1^{N,i,*}]$ $\mathbb P$-a.s.,
  $  \mathcal R^{N,i}
    :=
    B_1^0-M_1^{N,i}$.
Since \(\widehat\Pi^{N,*}\) is continuous on \([0,1]\) and
\(\widehat Z_t^{*,2}\to B_1^0\) as \(t\uparrow1\), we have
  $  \Delta\widehat\Pi_t^N
    \rightarrow
    \widehat\Pi_1^{N,*}-B_1^0$,
   $\Prob$-a.s. By Proposition~\ref{prop:price-difference},
$\sup_{0\leq t<1}
    \E [
        \|\Delta x_t^N\|^2
    ]
    \leq
    \frac{C_\Delta}{N}$. Hence Fatou's lemma gives
  $  \E [
        |\widehat\Pi_1^{N,*}-B_1^0|^2]
    \leq
    \frac{C_\Delta}{N}$. Moreover, since
\(P_1^{N,*}=\rho\widehat\Pi_1^{N,*}\) and \(\rho>0\),
we have
\(\widehat\Pi_1^{N,*}\in L^2(\mathcal F_1^{N,i,*})\).
Since \(M_1^{N,i}\) is the orthogonal projection of \(B_1^0\) onto
\(L^2(\mathcal F_1^{N,i,*})\),
\[
    \E\left[
        |\mathcal R^{N,i}|^2
    \right]
    \leq
    \E\left[
        |B_1^0-\widehat\Pi_1^{N,*}|^2
    \right]
    \leq
    \frac{C_\Delta}{N}.
\]
Using \eqref{eq:finite-fundamental},
\[
    \overline V^N
    =
    \rho M_1^{N,i}
    +
    \rho\mathcal R^{N,i}
    +
    \sqrt{\frac{1-\rho^2}{N}}
    \widetilde G^N.
\]
Applying
  $  \E[\cdot\mid\mathcal F_t^{N,i,b^i}]
    -
    \E[\cdot\mid\mathcal F_t^{N,i,*}]$ to $\overline V^N$ yields
\[
\begin{aligned}
    \Theta_t^{N,i,b^i}
    &=
    \rho
    \left(
        \E\left[
            M_1^{N,i}
            \mid
            \mathcal F_t^{N,i,b^i}
        \right]
        -
        \E\left[
            M_1^{N,i}
            \mid
            \mathcal F_t^{N,i,*}
        \right]
    \right)
    +
    \rho
    \left(
        \E\left[
            \mathcal R^{N,i}
            \mid
            \mathcal F_t^{N,i,b^i}
        \right]
        -
        \E\left[
            \mathcal R^{N,i}
            \mid
            \mathcal F_t^{N,i,*}
        \right]
    \right)
    \\
    &\quad +
    \sqrt{\frac{1-\rho^2}{N}}
    \left(
        \E\left[
            \widetilde G^N
            \mid
            \mathcal F_t^{N,i,b^i}
        \right]
        -
        \E\left[
            \widetilde G^N
            \mid
            \mathcal F_t^{N,i,*}
        \right]
    \right).
\end{aligned}
\]
The first summand vanishes. Indeed,
\(M_1^{N,i}\in L^1(\mathcal F_1^{N,i,*})\), so by the
Doob-Dynkin lemma there is a Borel function
\(h:\mathbb R\times C^0([0,1];\mathbb R)\to\mathbb R\) such that
  $  M_1^{N,i}=h(V^i,P^{N,*})$.
Let \(h_m:=(-m)\vee(h\wedge m)\). Compatibility
\eqref{eq:temporal-compatibility-general}, together with
Lemma~\ref{eps:lem:causal-reconstruction}, gives
  $  \E [
        h_m(V^i,P^{N,*})
        \mid
        \mathcal F_t^{N,i,b^i}]
    =
    \E [       h_m(V^i,P^{N,*})
        \mid
        \mathcal F_t^{N,i,*}]$.
Since
\(h_m(V^i,P^{N,*})\to M_1^{N,i}\) in \(L^1\), passing to the limit
we have 
\[
    \E\left[
        M_1^{N,i}
        \mid
        \mathcal F_t^{N,i,b^i}
    \right]
    =
    \E\left[
        M_1^{N,i}
        \mid
        \mathcal F_t^{N,i,*}
    \right].
\]
Next,
$    \E[
        \mathcal R^{N,i}
        \mid
        \mathcal F_t^{N,i,*}]
    =
    0$
by the tower property, while \(L^2\)-contractivity gives
  $  \|
        \E [
            \mathcal R^{N,i}
            \mid
            \mathcal F_t^{N,i,b^i}]
    \|_2
    \leq
    \sqrt{\frac{C_\Delta}{N}}$.
Finally, since
\(\mathcal F_t^{N,i,*}\subseteq\mathcal F_t^{N,i,b^i}\), the
difference
  $  \E [
        \widetilde G^N
        \mid
        \mathcal F_t^{N,i,b^i}]
    -
    \E [
        \widetilde G^N
        \mid
        \mathcal F_t^{N,i,*}]$
is an orthogonal projection of \(\widetilde G^N\). Therefore its
\(L^2\)-norm is at most
\(\|\widetilde G^N\|_2=1\).
The triangle inequality consequently yields, uniformly in \(t\),
\[
    \|\Theta_t^{N,i,b^i}\|_2
    \leq
    \rho\sqrt{\frac{C_\Delta}{N}}
    +
    \sqrt{\frac{1-\rho^2}{N}}.
\]
Integrating over \(t\in[0,1]\) and using the definition of \(C_\Theta\) yields the estimate in the statement.

If \(\rho=1\), then
\(\overline V^N=B_1^0=V^i\), which is already
\(\mathcal F_0^{N,i,*}\)-measurable and
\(\mathcal F_0^{N,i,b^i}\)-measurable. Thus both conditional
expectations defining \(\Theta^{N,i,b^i}\) equal \(V^i\).
\end{proof}

\section{Derivations for the numerical indicators}
\label{app:numerical-formulas}

For the reader's convenience, this appendix collects the calculations used for
the numerical indicators in Section~\ref{sec:numerical}. All
finite-population quantities are evaluated along the candidate
\((H^{N,*},a^{N,*})\).

\subsection{Residual uncertainty}\label{appC:residual}
We next compute the finite-population residual uncertainty along the
candidate order flow.
Fix \(T<1\) and introduce the de-feedback observation
\[
    dY_t^{N,*}
    :=
    d\overline X_t^{N,*}
    +\frac{k^*(t)}{c}P_t^{N,*}dt,
    \qquad Y_0^{N,*}=x.
\]
The transformation between \(Y^{N,*}\) and \(\overline X^{N,*}\) is
invertible on \([0,T]\). Indeed, one inclusion of filtrations follows from
\(P^{N,*}=H^*(\overline X^{N,*})\), whereas the converse follows from the
uniqueness of the solution to the resulting linear Volterra equation for
\(P^{N,*}\) driven by \(Y^{N,*}\). Thus
\(\mathcal F_t^{Y^{N,*}}
    =
    \mathcal F_t^{\overline X^{N,*}},
    \) for every \( t\leq T.\)

By Proposition~\ref{prop:limiting-state-space}(ii), cancellation of the
price-feedback term leads to the linear Gaussian system
\[
\begin{aligned}
    dZ_t^N
    &=A(t)Z_t^Ndt+e_1dW_t,
    \qquad
    Z_t^N=(B_t^0,B_1^0,\widetilde G^N)^\top,\\
    dY_t^{N,*}
    &=C_N(t)^\top Z_t^Ndt
      +\sigma^0dW_t
      +\frac{\sigma}{\sqrt N}d\widetilde B_t^N,
\end{aligned}
\]
where
\[
    A(t)=
    \begin{pmatrix}
        -(1-t)^{-1}&(1-t)^{-1}&0\\
        0&0&0\\
        0&0&0
    \end{pmatrix},
    \qquad
    C_N(t)=
    \begin{pmatrix}
        -\sigma^0/(1-t)\\[1mm]
        (\rho/c)k^*(t)+\sigma^0/(1-t)\\[1mm]
        \gamma_N(t)
    \end{pmatrix},
\]
and \(\gamma_N\) is defined in \eqref{eq:gamma-N}. Set
\[
    R_N:=(\sigma^0)^2+\frac{\sigma^2}{N},
    \qquad
    S_N:=\sigma^0e_1,
    \qquad
    w_N:=
    \begin{pmatrix}
        0\\
        \rho\\
        \sqrt{(1-\rho^2)/N}
    \end{pmatrix},
\]
so that \(\overline V^N=w_N^\top Z_t^N\).
Let
\(\widehat Z_t^N
    :=
    \E[Z_t^N\mid\mathcal F_t^{Y^{N,*}}],\)
and let \(Q_N(t)\) denote its conditional error covariance.
The Kalman-Bucy covariance for correlated signal and observation noises, as in Proposition~\ref{prop:parametric-filter}, gives
\[
    \dot Q_N
    =
    AQ_N+Q_NA^\top+e_1e_1^\top
    -\frac{(Q_NC_N+S_N)(Q_NC_N+S_N)^\top}{R_N},
    \qquad
    Q_N(0)=\operatorname{diag}(0,1,1).
\]
The covariance \(Q_N\) is deterministic. Define
\[
    \lambda_N(t)
    :=
    \frac{w_N^\top(Q_N(t)C_N(t)+S_N)}{R_N}.
\]
The finite-population residual uncertainty is
\[
    \Sigma^N(t)
    :=
    \E\!\left[
        \Var\!\left(
            \overline V^N
            \mid
            \mathcal F_t^{\overline X^{N,*}}
        \right)
    \right]
    =
    w_N^\top Q_N(t)w_N.
\]
Since \(w_N\) is constant in time,
\(w_N^\top A(t)=0\), and \(w_N^\top e_1=0\), the covariance equation
above implies
\[
    \dot\Sigma^N(t)
    =
    w_N^\top\dot Q_N(t)w_N
    =
    -\frac{
        \bigl(w_N^\top(Q_N(t)C_N(t)+S_N)\bigr)^2
    }{R_N}
    =
    -R_N\lambda_N(t)^2
    \leq0.
\]

\subsection{Trading intensity}
\label{appC:trading}

Recall that
\(U_t^{N,i,*}
    :=
    \E\left[
        \overline V^N
        \mid
        \mathcal F_t^{N,i,*}
    \right],
\)
and define
\[
    \mathcal E^N(t)
    :=
    \E\!\left[
        \bigl(\overline V^N-P_t^{N,*}\bigr)^2
    \right],
    \qquad
    \mathcal V^N(t)
    :=
    \E\!\left[
        \Var\!\left(
            \overline V^N
            \mid
            \mathcal F_t^{N,i,*}
        \right)
    \right].
\]
By the projection property of conditional expectation and exchangeability,
one has
\[
\begin{aligned}
    \E\!\left[
        \bigl(U_t^{N,i,*}-P_t^{N,*}\bigr)^2
    \right]
    &=
    \mathcal E^N(t)-\mathcal V^N(t),\\
    \E\!\left[
        \alpha_t^{N,i,*}
        \bigl(U_t^{N,i,*}-P_t^{N,*}\bigr)
    \right]
    &=
    \frac{k^*(t)}{c}\mathcal E^N(t).
\end{aligned}
\]
Thus the projection coefficient introduced in
Section~\ref{sec:numerical} is
\[
    \beta_N^{\mathrm{OLS}}(t)
    =
    \frac{k^*(t)}{c\chi_N(t)}
    \quad \textrm{with} \quad
    \chi_N(t)
    :=
    \frac{\mathcal E^N(t)-\mathcal V^N(t)}
         {\mathcal E^N(t)}.
\]
We first compute \(\mathcal V^N\). The Gaussian variable
\(V^i-\overline V^N\) has variance
\(d_N
    :=
    (1-\rho^2)\left(1-1/N\right) \)
and is independent of \(\overline V^N\) and of the candidate aggregate
order flow. Since
\(\mathcal F^{P^{N,*}}_t=\mathcal F^{\overline X^{N,*}}_t\)
for every \(t\in[0,1)\) (obtained formally by inverting \eqref{eq:state-differentials} and applying the standard results on linear
Volterra equations) and since
\(V^i=\overline V^N+(V^i-\overline V^N)\), Gaussian conditioning gives
\[
    U_t^{N,i,*}
    =
    \widehat P_t^{N,*}
    +
    \frac{\Sigma^N(t)}
         {\Sigma^N(t)+d_N}
    \bigl(V^i-\widehat P_t^{N,*}\bigr),
\]
and therefore
\(\mathcal V^N(t)
    =
    \frac{\Sigma^N(t)d_N}
         {\Sigma^N(t)+d_N}. \)
When \(\rho=1\), \(d_N=0\) and therefore \(\mathcal V^N(t)=0\). 

Since the quoted price is measurable with respect to the flow history,
the projection property gives $\mathcal E^N(t)\ge\Sigma^N(t)$. Thus
\[
 \mathcal E^N(t)-\mathcal V^N(t)
 \ge \frac{\Sigma^N(t)^2}{\Sigma^N(t)+d_N}>0.
\]
To prove the last inequality we show that $\Sigma^N(1)>0$. Indeed, since $\Sigma^N$ is non-increasing, we have $\Sigma^N(t)\ge\Sigma^N(1)>0$, for all $t\in[0,1]$. By contradiction,  suppose that $\Sigma^N(1)=0$, then $\overline V^N$ would be
$\mathcal F_1^{Y^{N,*}}$-measurable by the filtration identity in Appendix~\ref{appC:residual}, extended to maturity by continuity.
Therefore, we set  $\zeta:=B_1^0-{\sqrt N}{\sigma^{-1}}
 \int_0^1\left(\sigma^0+{\rho k^*(s)}{c^{-1}}\right)d\widetilde B_s^N.$
For every $t\in[0,1]$, we have $ \Cov(\zeta,Y_t^{N,*})
 =\sigma^0t+{\rho}{c}^{-1}\int_0^t k^*(s)\,ds
 -\int_0^t\left(\sigma^0+{\rho k^*(s)}{c}^{-1}\right)ds=0.$ Joint Gaussianity implies that $\zeta$ is independent of
$\mathcal F_1^{Y^{N,*}}$, contradicting $\Cov(\zeta,\overline V^N)=\rho>0$.

We next compute \(\mathcal E^N\). Set
\[
    \Delta X_t^N
    :=
    \overline X_t^{N,*}-\overline X_t^*,
    \qquad
    \Delta P_t^N
    :=
    P_t^{N,*}-P_t^*,
    \qquad
    \Delta M_t^N
    :=
    M_t^{N,*}-M_t^*.
\]
By Proposition~\ref{prop:delta-system},
\[
\begin{aligned}
    d\Delta X_t^N
    &=
    \frac{k^*(t)}{c}
    \left(
        \sqrt{\frac{1-\rho^2}{N}}\widetilde G^N
        -\Delta P_t^N
    \right)dt
    +
    \frac{\sigma}{\sqrt N}d\widetilde B_t^N,\\
    d\Delta M_t^N
    &=
    C_M(t)d\Delta X_t^N,\\
    d\Delta P_t^N
    &=
    \rho\dot\eta(t)\Delta M_t^Ndt
    +
    \lambda(t)d\Delta X_t^N.
\end{aligned}
\]
We now introduce the rescaled variables
\[
    \xi_t^N
    :=
    \sqrt{1-\rho^2}\widetilde G^N
    -
    \sqrt N\Delta P_t^N,
    \qquad
    \tau_t^N
    :=
    \sqrt N\Delta M_t^N.
\]
Then
\[
\begin{aligned}
    d\xi_t^N
    &=
    -\left(
        \lambda(t)\frac{k^*(t)}{c}\xi_t^N
        +
        \rho\dot\eta(t)\tau_t^N
    \right)dt
    -
    \sigma\lambda(t)d\widetilde B_t^N,\\
    d\tau_t^N
    &=
    C_M(t)\frac{k^*(t)}{c}\xi_t^Ndt
    +
    \sigma C_M(t)d\widetilde B_t^N,
\end{aligned}
\]
with
\[
    \xi_0^N=\sqrt{1-\rho^2}\widetilde G^N,
    \qquad
    \tau_0^N=0.
\]
Set
\[
    e(t):=\E[(\xi_t^N)^2],
    \qquad
    f(t):=\E[\xi_t^N\tau_t^N],
    \qquad
    h(t):=\E[(\tau_t^N)^2].
\]
From the It\^o's formula we have the deterministic system
\begin{equation}\label{eq:moment_system}
\begin{aligned}
    \dot e(t)
    &=
    -2\lambda(t)\frac{k^*(t)}{c}e(t)
    -2\rho\dot\eta(t)f(t)
    +\sigma^2\lambda(t)^2,\\
    \dot f(t)
    &=
    C_M(t)\frac{k^*(t)}{c}e(t)
    -\lambda(t)\frac{k^*(t)}{c}f(t)
    -\rho\dot\eta(t)h(t)
    -\sigma^2\lambda(t)C_M(t),\\
    \dot h(t)
    &=
    2C_M(t)\frac{k^*(t)}{c}f(t)
    +\sigma^2C_M(t)^2,
\end{aligned}
\end{equation}
with \(e(0)=1-\rho^2,\) and \(f(0)=h(0)=0\), which are independent of $N$.
Finally,
\(
    \overline V^N-P_t^{N,*}
    =
    \rho B_1^0-P_t^*
    +
    \frac{\xi_t^N}{\sqrt N}.
\)
The two terms on the right-hand side are centred and independent. Moreover,
\(
    \E[(\rho B_1^0-P_t^*)^2]=\rho^2q(t).
\)
Therefore,
\begin{equation}\label{eq:E_N(t)}
    \mathcal E^N(t)
    =
    \rho^2q(t)+\frac{e(t)}{N}.
\end{equation}
For future reference, the decomposition
\(\alpha_t^{N,i,*}
    =
    \frac1c
    \bigl(U_t^{N,i,*}-P_t^{N,*}\bigr)
    -
    \frac1c\Gamma_t^{N,i}\)
and Lemma~\ref{eps:lem:Gamma-bound} imply
\[
    \int_0^1
    \E\!\left[
        \bigl(U_t^{N,i,*}-P_t^{N,*}\bigr)^2
    \right]
    \left|
        \beta_N^{\mathrm{OLS}}(t)-\frac1c
    \right|^2dt
    \leq
    \frac{C_\Gamma}{c^2(N-1)}.
\]

\subsection{Expected profit}
\label{app:numerical-payoff}

By exchangeability, all insiders have the same expected profit. Hence
\(\overline J^N=J^{N,i}(H^{N,*},a^{N,*})\). Recall that
\(d_N:=(1-\rho^2)(1-N^{-1})\) and
\(\mathcal E^N(t):=\E[(\overline V^N-P_t^{N,*})^2]\).
Since \(V^i-\overline V^N\) is centred and independent of
\((\overline V^N,P^{N,*})\), we have
\(\E[(V^i-P_t^{N,*})(\overline V^N-P_t^{N,*})]
    =
    \mathcal E^N(t) \)
and
\(\E[(V^i-P_t^{N,*})^2]
    =
    \mathcal E^N(t)+d_N.
\)

Substitution of
\(\alpha_t^{N,i,*}=k^*(t)(V^i-P_t^{N,*})/c\)
into the payoff functional gives
\[
    \overline J^N
    =
    \frac1{2c}\int_0^1
    \left[
        k^*(t)\bigl(2-k^*(t)\bigr)\mathcal E^N(t)
        -
        k^*(t)^2d_N
    \right]dt.
\]
By \eqref{eq:E_N(t)},
\(\mathcal E^N(t)=\rho^2q(t)+e(t)/N\). Moreover,
\(1-k^*(t)=(1-\rho^2)/(\rho^2q(t)+1-\rho^2)\). It follows that the
order-one term is \(\overline J^\infty\), and therefore
\[
    \overline J^N
    =
    \overline J^\infty+\frac{\pi^\infty}{N},
    \qquad
    \pi^\infty
    :=
    \frac1{2c}\int_0^1
    \left[
        k^*(t)\bigl(2-k^*(t)\bigr)e(t)
        +(1-\rho^2)k^*(t)^2
    \right]dt
    >0.
\]
Indeed, for $\rho<1$ the term $(1-\rho^2)k^*(s)^2$ is positive for $s<1$. If $\rho=1$, then $k^*\equiv1$ and \eqref{eq:moment_system} gives $e(0)=f(0)=0$ and $\dot e(0)=\sigma^2\lambda(0)^2>0$. Thus $e$ is positive on a sufficiently small interval $(0,\eta)$. Since $e\ge0$, we obtain $\pi^\infty(t)>0$ for every $t\in(0,1]$ in both cases.

\section*{Declaration of Generative AI Use}
During the preparation of this manuscript, the authors used ChatGPT (GPT-6.2) and Claude (Opus 5.5) to assist in checking some of the proofs, editing the text, and reviewing the code used to produce the numerical figures. All mathematical results and exposition were independently verified by the authors, who take full responsibility for the content of the publication.

\end{document}